\pdfoutput=1
\documentclass[final,3p]{elsarticle}
\biboptions{sort&compress}
\usepackage{amsmath}
\usepackage{amssymb}
\usepackage{amsfonts}
\usepackage{amsthm}
\usepackage{color}
\usepackage[T1]{fontenc}
\usepackage{bm}
\usepackage{tikz}
\usepackage{adjustbox}
\usetikzlibrary{matrix,calc,arrows.meta,positioning,shapes.geometric}
\usepackage{tabulary}
\usepackage{tabularx}
\usepackage{booktabs}%
\usepackage{multirow}%
\usepackage{siunitx}%
\usepackage{array}
\usepackage{graphicx}
\usepackage{subcaption}
\usepackage{pgfplots}
\pgfplotsset{compat=1.18}
\pgfplotsset{colormap={coolwarmC}{rgb=(0.2298,0.2987,0.7537) rgb=(0.3042,0.4069,0.8453) rgb=(0.3837,0.5102,0.9178) rgb=(0.4677,0.6056,0.9685) rgb=(0.5543,0.6901,0.9955) rgb=(0.6408,0.7608,0.9978) rgb=(0.7240,0.8149,0.9757) rgb=(0.8006,0.8504,0.9300) rgb=(0.8674,0.8644,0.8626) rgb=(0.9256,0.8255,0.7711) rgb=(0.9595,0.7670,0.6741) rgb=(0.9697,0.6905,0.5751) rgb=(0.9567,0.5980,0.4773) rgb=(0.9214,0.4914,0.3834) rgb=(0.8654,0.3711,0.2958) rgb=(0.7906,0.2314,0.2162) rgb=(0.7057,0.0156,0.1502)}}
\pgfplotsset{colormap={greensRevC}{rgb=(0.0000,0.2667,0.1059) rgb=(0.0000,0.3423,0.1373) rgb=(0.0000,0.4230,0.1707) rgb=(0.0651,0.4833,0.2191) rgb=(0.1340,0.5423,0.2683) rgb=(0.1935,0.6051,0.3156) rgb=(0.2526,0.6681,0.3629) rgb=(0.3514,0.7179,0.4120) rgb=(0.4518,0.7671,0.4612) rgb=(0.5407,0.8087,0.5333) rgb=(0.6293,0.8500,0.6061) rgb=(0.7044,0.8817,0.6790) rgb=(0.7792,0.9132,0.7518) rgb=(0.8385,0.9370,0.8149) rgb=(0.8976,0.9606,0.8779) rgb=(0.9332,0.9745,0.9194) rgb=(0.9686,0.9882,0.9608)}}
\pgfplotsset{colormap={plasmaC}{rgb=(0.0504,0.0298,0.5280) rgb=(0.1934,0.0184,0.5903) rgb=(0.2999,0.0096,0.6316) rgb=(0.3994,0.0009,0.6561) rgb=(0.4949,0.0120,0.6579) rgb=(0.5844,0.0686,0.6328) rgb=(0.6651,0.1386,0.5856) rgb=(0.7360,0.2094,0.5279) rgb=(0.7982,0.2802,0.4695) rgb=(0.8533,0.3516,0.4137) rgb=(0.9018,0.4251,0.3597) rgb=(0.9426,0.5026,0.3058) rgb=(0.9734,0.5858,0.2515) rgb=(0.9914,0.6754,0.1985) rgb=(0.9930,0.7717,0.1548) rgb=(0.9744,0.8746,0.1441) rgb=(0.9400,0.9752,0.1313)}}
\usepackage{placeins}
\usepackage{float}%
\usepackage{xfrac}
\usepgfplotslibrary{groupplots}
\usepackage{tcolorbox}
\usepackage{algorithm}
\usepackage[noend]{algpseudocode}
\usepackage{standalone}
\usepackage{hyperref}
\usepackage[capitalise]{cleveref}
\crefformat{appendix}{#2#1#3}
\Crefformat{appendix}{#2#1#3}
\crefrangeformat{appendix}{#3#1#4 to #5#2#6}
\crefmultiformat{appendix}{#2#1#3}{ and #2#1#3}{, #2#1#3}{ and #2#1#3}
\usepackage{parskip}
\makeatletter
\renewcommand{\paragraph}{%
  \@startsection{paragraph}{4}{\z@}%
  {3.25ex \@plus1ex \@minus.2ex}%
  {-0.6em}%
  {\normalfont\normalsize\bfseries\paragraphdot}%
}
\newcommand{\paragraphdot}[1]{#1\ }
\makeatother
\definecolor{clr1}{RGB}{0,84,159}%
\definecolor{clr2}{RGB}{161,16,53}%
\definecolor{clr3}{RGB}{0,97,101}%
\definecolor{clr4}{RGB}{246,168,0}%
\definecolor{clr5}{RGB}{87,171,39}%
\definecolor{clr6}{RGB}{156,158,159}%
\definecolor{clr7}{RGB}{100,101,103}%
\definecolor{clr8}{RGB}{122,111,172}%
\definecolor{clr9}{RGB}{0,152,161}%
\definecolor{clr10}{RGB}{227,0,102}%
\definecolor{rwth1}{RGB}{0,84,159}%
\definecolor{rwth2}{RGB}{142,186,229}%
\definecolor{rwth3}{RGB}{0,97,101}%
\definecolor{rwth4}{RGB}{0,152,161}%
\definecolor{rwth5}{RGB}{87,171,39}%
\definecolor{rwth6}{RGB}{189,205,0}%
\definecolor{rwth7}{RGB}{255,237,0}%
\definecolor{rwth8}{RGB}{246,168,0}%
\definecolor{rwth9}{RGB}{227,0,102}%
\definecolor{rwth10}{RGB}{204,7,30}%
\definecolor{rwth11}{RGB}{161,16,53}%
\definecolor{rwth12}{RGB}{97,33,88}%
\definecolor{rwth13}{RGB}{122,111,172}%
\definecolor{loss1}{RGB}{0,114,178}%
\definecolor{loss2}{RGB}{213,94,0}%
\definecolor{loss3}{RGB}{0,158,115}%
\definecolor{loss4}{RGB}{204,121,167}%
\definecolor{loss5}{RGB}{230,159,0}%
\definecolor{ekA}{RGB}{5,48,97}%
\definecolor{ekB}{RGB}{67,147,195}%
\definecolor{ekC}{RGB}{161,230,242}
\definecolor{ekD}{RGB}{244,165,130}%
\definecolor{ekE}{RGB}{178,24,43}%
\newcommand{\cv}[1]{\underline{#1}}%
\newcommand{\RN}[1]{\uppercase\expandafter{\romannumeral#1}}
\usepackage{lineno}
\modulolinenumbers[100]
\journal{}

\definecolor{matrixfill}{gray}{0.90}
\definecolor{phasefill}{HTML}{8FD19E}
\definecolor{phaseline}{HTML}{8FD19E}

\newcommand{\beq}{\begin{equation}}
\newcommand{\eeq}{\end{equation}}

\graphicspath{{figures/}}
\theoremstyle{remark}

\makeatletter
\@ifundefined{affiliation}{%
  \RequirePackage{keyval}%
  \define@key{elsaff}{organization}{\def\elsaff@org{#1}}%
  \define@key{elsaff}{addressline}{\def\elsaff@line{#1}}%
  \define@key{elsaff}{postcode}{\def\elsaff@pc{#1}}%
  \define@key{elsaff}{city}{\def\elsaff@city{#1}}%
  \define@key{elsaff}{state}{\def\elsaff@state{#1}}%
  \define@key{elsaff}{country}{\def\elsaff@country{#1}}%
  \newcount\elsaff@count
  \newcommand\affiliation[2][]{%
    \global\advance\elsaff@count\@ne
    \expandafter\xdef\csname X@#1\endcsname{\@alph{\number\elsaff@count}}%
    \let\elsaff@org\@empty\let\elsaff@line\@empty\let\elsaff@pc\@empty
    \let\elsaff@city\@empty\let\elsaff@state\@empty\let\elsaff@country\@empty
    \setkeys{elsaff}{#2}%
    \ifx\elsaff@pc\@empty
      \let\elsaff@place\elsaff@city
    \else
      \edef\elsaff@first{\expandafter\@car\elsaff@pc\@nil}%
      \ifnum\expandafter`\elsaff@first<`A
        \edef\elsaff@place{\elsaff@pc\ifx\elsaff@city\@empty\else\space\elsaff@city\fi}%
      \else
        \edef\elsaff@place{\ifx\elsaff@city\@empty\else\elsaff@city, \fi\elsaff@pc}%
      \fi
    \fi
    \edef\elsaff@all{\unexpanded\expandafter{\elsaff@org}%
      \ifx\elsaff@line\@empty\else, \unexpanded\expandafter{\elsaff@line}\fi
      \ifx\elsaff@place\@empty\else, \unexpanded\expandafter{\elsaff@place}\fi
      \ifx\elsaff@state\@empty\else, \unexpanded\expandafter{\elsaff@state}\fi
      \ifx\elsaff@country\@empty\else, \unexpanded\expandafter{\elsaff@country}\fi}%
    \def\elsaff@do{\address[#1]}%
    \expandafter\elsaff@do\expandafter{\elsaff@all}}%
}{}
\makeatother
\begin{document} 
\begin{frontmatter}
\title{Discovering conditioned inelastic neural materials by finite element model updating: Designing hydrogels with desired mechanical functions}
\author[ame]{Hagen Holthusen\corref{cor1}}%
\ead{holthusen@ame.rwth-aachen.de}
\author[ltm]{Lieselotte Daub}
\author[ltm]{Gunnar Possart}
\author[ame]{Kevin Linka}
\author[ltm,stanford]{Ellen Kuhl}

\cortext[cor1]{Corresponding author}
\affiliation[ame]{organization={Computational Mechanics in Medicine, Institute of Applied Medical Engineering, RWTH Aachen University},
            addressline={Pauwelsstraße 20},
            postcode={52074},
            city={Aachen},
            country={Germany}}

\affiliation[ltm]{organization={Institute of Applied Mechanics, Friedrich-Alexander-Universität Erlangen-Nürnberg},
            addressline={Egerlandstraße 5},
            postcode={91058},
            city={Erlangen},
            country={Germany}}

\affiliation[stanford]{organization={Department of Mechanical Engineering, Stanford University},
            city={Stanford},
            postcode={CA 94305},
            country={United States}}
\begin{abstract}
An inelastic material carries its past in an internal state that changes with every deformation, governs every stress that follows, and is observed by no experiment.
Hydrogels are exactly such materials: they exhibit nonlinear viscoelasticity at finite strains, and their response additionally changes with their composition.
Inelastic neural materials can represent such behavior: they describe the energetic and the dissipation potential by neural networks whose architecture satisfies the second law of thermodynamics by construction.
To discover the networks from structural forces, Finite Element Model Updating simulates the entire experiment and thereby reconstructs the hidden state, yet inelastic neural materials have almost exclusively been trained on stresses.
This raises the question: Can a single inelastic neural material, conditioned on the composition, be discovered from structural forces alone and inverted to design hydrogels with desired mechanical functions?

Here, we embed conditioned Input Convex Neural Networks for both potentials into Finite Element Model Updating, integrate the evolution equation implicitly, and obtain the gradient through the coupled problems by an adjoint method.
We compare Feature-wise Linear Modulation of one network with a Mixture of Experts of several networks, both of which preserve convexity and monotonicity, and hence thermodynamic consistency, by construction.

We perform uniaxial tension tests on agarose hydrogels with contents between 1.9 and \SI{10.3}{\%}.
From the grip force of one protocol alone, we discover one constitutive model for the family of gels, with mean coefficients of determination of 0.959 and 0.968 for the two architectures.
Without refit, the model predicts an unseen cyclic protocol, including the progressive softening from cycle to cycle at intermediate contents.
More importantly, we invert the discovered model to identify the composition for a desired response.
Feature-wise Linear Modulation recovers all six contents omitted from training within 0.66 percentage points, whereas the Mixture of Experts misses the two stiffest gels by up to 1.92 percentage points.
Our results establish a bidirectional link between composition and mechanics.
Prototyped here for a single design parameter, the agarose content, the approach opens the way to the inverse design of hydrogels with several design parameters, for applications from drug delivery to soft robotics and tissue replacement.
\end{abstract}
\end{frontmatter}
\section{Introduction}
\label{sec:intro}

Hydrogels offer unique opportunities to engineer soft materials with tailored mechanical functions, from controlled drug release \citep{li2016hydrogels} and soft robotic actuation \citep{lee2020hydrogel} to the replacement of biological tissues \citep{zhang2017hydrogels}.
Their design space emerges from the interplay between chemical composition, network architecture, and water content \citep{zhang2017hydrogels}.
Agarose gels reduce this space to a single number: the agarose content.
This number sets the stiffness of the gel over a wide range, which makes agarose a common tissue mimic whose properties are tunable by concentration alone \citep{upadhyay2020,mishra2024}.
In our tension tests, raising the content from 1.9 to \SI{10.3}{\percent} increases the peak force by a factor of about eight, and every gel dissipates between 16 and \SI{34}{\percent} of the work of the last loading cycle.
The response is nonlinear, viscoelastic, and different for every composition, and each new composition would require its own experiments and calibration.
This raises the question: Can one constitutive model, learned from the forces measured on a few specimens, describe a whole family of gels?

\paragraph{Neural inelasticity.}
Inelastic neural material models, or inelastic neural materials in short, are inelastic constitutive models whose energetic and dissipation potentials are represented by physics-constrained neural networks, such that the second law of thermodynamics holds by their architecture.
Most of these models build on generalized standard materials, in which one network represents the free energy and a second one a dissipation potential, whose convexity ensures a non-negative dissipation \citep{rosenkranz2024,flaschel2025convex,kalina2026}.
Inelastic Constitutive Artificial Neural Networks (iCANNs) follow this route at finite strains with sparsely connected, interpretable networks and have been applied to viscoelasticity \citep{holthusen2024,holthusen2026generalized}, plasticity \citep{boes2026,vandervelden2026}, and growth towards tensional homeostasis, with a potential formulated in principal stresses \citep{holthusen2025homeostasis}.
Their Kolmogorov--Arnold counterparts return the discovered laws in symbolic form \citep{ji2026}.
For rate-independent elastoplasticity, adding a trained term to a convex flow potential admits non-associative flow and keeps the model thermodynamically consistent by construction, while an eigenvalue representation enforces isotropy and convexity \citep{vijayakumaran2026}.
Physics-Augmented Neural Networks (PANNs) instead represent the potentials by densely connected input convex networks and have been formulated for finite incompressible viscoelasticity \citep{kalina2026}, finite elastoplasticity \citep{jadoon2025finite}, and temperature- and rate-dependent plasticity \citep{jones2025thermo}, while Neural Ordinary Differential Equations infer the internal state instead of prescribing it \citep{tac2023visco,jones2025attention}, and several thermodynamic frameworks have been compared within one architecture \citep{jones2026hierarchy}.
The model in \citep{holthusen2026complement} lies between both lines and combines the stress-based dual potential of iCANNs \citep{holthusen2026generalized} with a PANN-type representation of both potentials.
Moreover, it relaxes the convexity of the dissipation potential to monotonicity and includes anisotropy.
While most of these models derive the evolution of the internal variables from a dissipation potential, a recent framework learns, besides the free energy, a positive semidefinite operator that drives latent internal variables, so far at small strains and for granular media \citep{masi2026}.
A further line embeds networks into classical plasticity models to learn only the unknown evolution laws \citep{meyer2023}, accelerates their time integration \citep{talebi2027}, or learns history dependence by recurrent networks with quantified uncertainty \citep{yi2026}.
Almost all of these models, however, are trained on stresses, obtained from homogeneous tests or from simulations of representative volume elements.
This raises the question: How can we train a neural inelastic model if only the force on a structure is measured?

\paragraph{Discovery from structural data.}
Structural experiments provide reaction forces and, if an optical measurement is available, displacement fields, but no stresses \citep{avril2008}.
To identify a material from such data, we can either evaluate the balance of linear momentum with the measured field or simulate the experiment \citep{roemer2025}.
Residual-based methods take the first route. The Equilibrium Gap Method \citep{claire2004} and the Virtual Fields Method \citep{pierron2012} insert the measured displacements into the discretized equilibrium and minimize its violation.
For inelastic materials, EUCLID (Efficient Unsupervised Constitutive Law Identification and Discovery) has discovered sparse plasticity models, generalized standard materials, and linear viscoelastic laws \citep{flaschel2022plasticity,flaschel2023gsm,marino2023,xu2025euclid}.
The same route has led to the training of input convex potentials through the Modified Constitutive Relation Error \citep{benady2024}, and, most recently, to the calibration of hyperelastic \citep{friedrichs2026} and viscoelastic PANNs \citep{riemer2026} by the Equilibrium Gap Method.
Automatic differentiation has extended this identification to recurrent and hybrid material models \citep{ferreira2026}.
Residual-based methods avoid the forward solve, but they need the displacements at every node, they are sensitive to noise since they differentiate the measured data \citep{ghouli2026}, and all inelastic applications above assume small strains.
Finite Element Model Updating (FEMU) takes the second route and simulates the entire experiment in every iteration and compares the simulated with the measured response \citep{mahnken1996}.
Hence, it accepts sparse data down to the reaction force alone, at the price of one nonlinear solve per load step.
At small strains, networks embedded in the finite element solver have learned a viscoelastic stress update \citep{xu2021} and the hardening of $J_2$ plasticity \citep{zhang2022} from displacements and forces, without thermodynamic consistency by construction.
At finite strains, FEMU has identified the parameters of classical elastoplastic models with adjoint sensitivities \citep{seidl2022} and spline-based viscoelastic functions \citep{wiesheier2026}.
Neural networks have entered it as complete hyperelastic models \citep{wu2025,knipper2026,tan2026,regazzoni2026,holthusen2026hyperreduction} and, for inelasticity, only as single functions of a prescribed model, namely the hardening and damage laws of a ductile coupon with the elastic response given \citep{farsi2025}.
Most recently, FEMU has been combined with the sparse regression of EUCLID to discover hyperelastic laws from full-field displacements and a reaction force \citep{ghouli2026}.
This combination recovered the correct features of synthetic models at noise levels of up to \SI{1}{\percent} of the applied displacement, a hundred times higher than the level at which the Equilibrium Gap formulation of EUCLID failed.
A closely related route replaces the finite element model by a differentiable material point solver and recovers neural yield functions at large deformations from synthetic displacement fields, while the elastic response is assumed to be known \citep{gavris2025}.
This motivates us to ask: Can FEMU discover a neural inelastic model at finite strains from the reaction force alone?

\paragraph{Conditioning on the composition.}
Classical constitutive models account for the material composition by calibrating their parameters at every composition and interpolating between them, as done for agarose in \citep{upadhyay2020}.
A neural model can instead receive the composition as an additional input.
Partially Input Convex Neural Networks keep the energy convex in the deformation, while it depends on further inputs such as process and microstructural parameters \citep{klein2023param,jadoon2025inverse}, the mixing ratio of printed materials \citep{yang2025composition,klein2026monotonic}, or the temperature \citep{fuhg2024}.
Input specific networks impose a separate constraint on each group of inputs \citep{jadoon2026isnn}, and hypernetworks map the material coordinates onto the parameters of a constitutive network to represent heterogeneous specimens \citep{tac2026}.
In \citep{yang2026mixture}, several polyconvex potentials are blended with weights from a conditioning network, and the authors report a better generalization to unseen descriptors than with a single partially convex network.
Conditioned inelastic models are less common.
Existing ones predict a single relaxation coefficient of a quasi-linear viscoelastic law from the composition \citep{yang2025composition}, or include the temperature in a thermo-visco-plastic PANN \citep{jones2025thermo}.
Another approach weights the terms of the energies and of the dissipation potential of an iCANN by a feature network of the water content, trained on the response of separately discovered water-content-based models \citep{boes2026tofu}.
All of these conditioned inelastic models are calibrated for a homogeneous response, at the material point level, i.e., without a finite element model of the experiment.
In machine learning, Feature-wise Linear Modulation (FiLM) \citep{perez2018film} and Mixtures of Experts \citep{jacobs1991} are established ways to let an external variable steer a network.
This raises the question: How can a condition modulate both potentials of a neural inelastic model, such that convexity and monotonicity hold for every value of the condition?

\paragraph{Inverse design.}
A model that depends continuously on the composition can also be run backwards.
For hyperelastic PANNs, evolution strategies find the microstructural parameters that produce a target stress response \citep{jadoon2025inverse}, adjoint-based topology optimization distributes material compositions or lattice parameters within a structure \citep{stollberg2025,jadoon2026topo,luo2026}, and latent variables learned jointly from several materials serve as design variables \citep{han2026}.
For viscoelastic digital materials, a network trained on a physics-based homogenized model proposes voxel compositions for prescribed properties \citep{wirth2025}.
These studies target elastic responses or rely on a prescribed rate-dependent law.
This motivates us to ask: Can a conditioned neural inelastic model, learned from structural data, be inverted to recover the composition behind a measured, history-dependent response, and, ultimately, to design materials with desired functions?

\paragraph{Research gap.}
Thermodynamically consistent neural models of finite inelasticity are available \citep{holthusen2024,kalina2026,jadoon2025finite,holthusen2026complement}, but they are trained on stresses.
Their identification from structural data has relied on residual-based methods at small strains \citep{benady2024,ferreira2026,riemer2026} or, at large deformations, on full displacement fields with only the yield function represented by a network \citep{gavris2025}.
FEMU-based discovery of complete constitutive models, with neural networks or with sparse feature libraries, has been restricted to hyperelasticity \citep{knipper2026,tan2026,holthusen2026hyperreduction,ghouli2026}, and networks embedded in FEMU for inelasticity have represented single functions of a prescribed model \citep{xu2021,zhang2022,farsi2025}.
Conditioning on a composition or process parameter is established for hyperelastic networks \citep{klein2023param,klein2026monotonic,yang2026mixture}, whereas conditioned inelastic networks are limited to single coefficients, the temperature, or term-wise weights, all calibrated at the material point \citep{yang2025composition,jones2025thermo,boes2026tofu}, and inverse design with neural constitutive models has addressed elastic responses \citep{jadoon2025inverse,jadoon2026topo,luo2026} or relied on a prescribed rate-dependent law \citep{wirth2025}.
To the best of our knowledge, an inelastic model whose energetic and dual dissipation potentials are both represented by neural networks has not yet been discovered through FEMU at finite strains, and neither its conditioning on the composition with convexity for every content nor its inversion for the composition has been studied.

\paragraph{Aim of the study.}
We aim to discover a unified inelastic material model that covers agarose gels of different content from the reaction forces of uniaxial tension tests, and to invert this model for the content.
Towards this goal, we combine three ingredients.
First, we discover the model by FEMU, in which an adjoint method provides the gradient of the force misfit with respect to all network parameters through the coupled equilibrium and evolution equations.
Second, we represent the energetic and the dual dissipation potential of a finite-strain neural inelastic model \citep{holthusen2026complement} by Input Convex Neural Networks, into which the content enters through FiLM or a Mixture of Experts, such that thermodynamic consistency holds for every content by construction.
Third, we keep the trained networks fixed and solve the inverse problem for the content, which yields the composition behind a force response that did not enter the training.
We discover the model from incremental amplitude tests on six gels with agarose contents between 1.9 and \SI{10.3}{\percent} and test it on a cyclic protocol that never enters the training.

\paragraph{Outline.}
The remainder of this manuscript is organized as follows.
In \cref{sec:methods}, we describe the experiments, formulate the discovery and the inverse design by FEMU together with their adjoint equations, and introduce the conditioned neural inelastic model.
In \cref{sec:results}, we report the experiments, the discovered material, and the inverse design, while \cref{sec:discussion} discusses our findings.
Finally, we conclude our work in \cref{sec:conclusion}.
The notation is summarized in \cref{app:notation}.

\section{Methods}
\label{sec:methods}

This section presents a framework that learns a unified inelastic material model for a family of agarose gels from the forces measured on clamped strips.
The same framework inverts the learned model to find the composition behind a given response.
\cref{sec:experimental_setup} describes the specimens and experiments that provide the data.
\cref{sec:discovery} formulates the discovery of the material model by Finite Element Model Updating, together with its adjoint equations and the inverse design.
Its constraints involve the stress and the evolution of the internal variables, which \cref{sec:neural_inelasticity} specifies by a thermodynamically consistent model of finite inelasticity with two neural potentials.
Finally, \cref{sec:networks} constructs networks that satisfy the requirements of this model, and lets the composition enter by Feature-wise Linear Modulation or by a Mixture of Experts.
Throughout, tensors are set in bold italic and algebraic arrays in bold upright letters, except for arrays named by Greek letters, see \cref{app:notation}.

\subsection{Experimental setup for agarose}
\label{sec:experimental_setup}

\begin{figure}[tbp]
    \centering
    \begin{subfigure}[b]{0.48\textwidth}
        \centering
        \includegraphics[width=\textwidth]{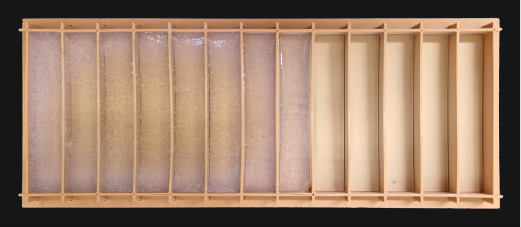}
        \caption{Mold after casting}
        \label{fig:prep_molds}
    \end{subfigure}\hfill
    \begin{subfigure}[b]{0.48\textwidth}
        \centering
        \includegraphics[width=\textwidth]{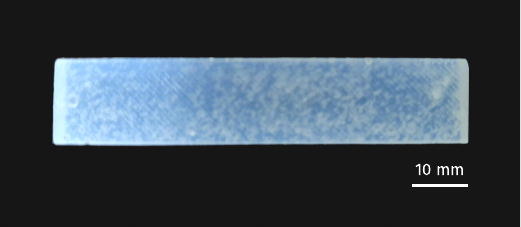}
        \caption{Demolded specimen}
        \label{fig:prep_specimens}
    \end{subfigure}
    \caption{\textbf{Sample preparation.} (a) 3D-printed PLA mold with 13 cavities, eight of which are filled with a hydrogel with an agarose content of $c = \SI{10.3}{\%}$. Every cavity forms one specimen. (b) Demolded specimen with $c = \SI{10.3}{\%}$. The dimensions of all tested specimens are listed in \cref{tab:specimens}.}
    \label{fig:prep}
\end{figure}

\paragraph{Sample preparation.}
We prepare seven agarose hydrogels with agarose contents of
$c \in \{1.9, 2.6, 4.8, 5.7, 7.6, 9.2, 10.3\}\,\%$.
We define the agarose content as the mass of agarose per mass of water, $c = m_\mathrm{a}/m_\mathrm{w}$, which corresponds to the weight-per-volume convention common for agarose gels.
For each hydrogel, we disperse between \SI{1.0}{g} and \SI{16.0}{g} of agarose powder (Universal Agarose, Bio\&SELL, Feucht, Germany, art.\ no.\ BS20.46.100) in between \SI{80}{g} and \SI{200}{g} of cold tap water and bring the mixture to a boil to dissolve the agarose completely.
We pour the hot mixture into 3D-printed molds (PLA, Bambu Lab P1S) that form the specimens individually (\cref{fig:prep}(a)).
Since water evaporates during boiling, we determine the water mass from the weight of the mold before and after pouring, $m_\mathrm{w} = m_\mathrm{filled} - m_\mathrm{empty} - m_\mathrm{a}$.
We let the hydrogels set overnight in a refrigerator and test them on the following day, 12 to \SI{18}{h} after casting.
We measure the dimensions of every specimen with a caliper at a resolution of \SI{0.1}{mm}.
The 36 tested specimens have a mean total length of \SI{67.7}{mm} (\SIrange{67.0}{68.3}{mm}), a mean width of $b = \SI{13.7}{mm}$ (\SIrange{13.2}{14.1}{mm}), and a mean thickness of $h = \SI{7.0}{mm}$ (\SIrange{6.0}{7.6}{mm}) (\cref{fig:prep}(b)); \cref{tab:specimens} lists their individual dimensions.

\paragraph{Mechanical experiments.}
We test the hydrogels in uniaxial tension on a single-spindle testing machine (Inspekt S 5 kN, Hegewald \& Peschke, Nossen, Germany) with a \SI{50}{N} load cell.
We clamp each specimen over \SI{14}{mm} at both ends, resulting in a mean free length between the clamps of $L = \SI{39.7}{mm}$ (\SIrange{39.0}{40.3}{mm}) when mounted.
After clamping, we tare the load cell, such that the clamped, unloaded state defines the reference configuration.
We fix the lower clamp, prescribe the axial displacement $u(t)$ at the upper clamp, and record the axial force $F(t)$ at a sampling frequency of \SI{50}{Hz}.
We perform all experiments in air at room temperature.
In additional tests to failure at \SI{10}{mm/min}, 19 of 21 strips with contents between 1.4 and \SI{9.2}{\%} reached their peak force at nominal strains between 6 and \SI{12}{\%}.
We therefore limit the experiments to nominal strains of about \SI{5}{\%}.
We consider two displacement-controlled protocols, both at a constant displacement rate of \SI{10}{mm/min}, as illustrated in \cref{sec:res_experiments}:
(i) a cyclic protocol with four consecutive loading and unloading cycles between \SI{0}{mm} and \SI{1.75}{mm}, i.e., a nominal strain amplitude of \SI{4.4}{\percent}, with a total duration of \SI{85}{s}, and
(ii) an incremental amplitude protocol with four consecutive cycles at amplitudes of 0.5, 1.0, 1.5, and \SI{2.0}{mm}, each unloaded to \SI{0}{mm}, with a total duration of \SI{61}{s}.

\paragraph{Experimental data.}
We perform each protocol on $n = 3$ specimens per agarose content. \cref{app:data} lists the mean responses at selected instants.
For the incremental amplitude protocol, we consider six agarose contents, $c \in \{1.9, 2.6, 4.8, 5.7, 7.6, 10.3\}\,\%$, which yield 18 force--displacement curves.
For the cyclic protocol, we consider six agarose contents, $c \in \{1.9, 2.6, 4.8, 5.7, 7.6, 9.2\}\,\%$, which yield 18 further curves.
For $c \le \SI{7.6}{\%}$, both protocols use specimens of the same hydrogels, whereas the hydrogels with $c = \SI{9.2}{\%}$ and $\SI{10.3}{\%}$ are separate preparations.
For model training, we use the incremental amplitude protocol of all six contents.
For model testing, we use the cyclic protocol, which enters neither the loss nor the choice of any setting, and assess whether the discovered model generalizes to a load path it has not seen.
For the inverse design, we additionally discover six models on the incremental amplitude protocol, each of which omits one of the six contents, and identify the omitted content from its measured response.
As nominal specimen, we use a strip with the free length $L_0 = \SI{39.68}{mm}$ and the cross-section $A_0 = \SI{13.76}{mm} \times \SI{7.01}{mm}$, i.e., the mean dimensions of the 18 specimens of the incremental amplitude protocol, which deviate from the mean over all 36 specimens by at most \SI{0.5}{\%}.
Before averaging, we map each record onto the nominal specimen at equal nominal strain and stress, $u \mapsto u\,L_0/L$ and $F \mapsto F\,A_0/A$, where $L$ and $A = b\,h$ denote the free length and cross-section of the individual specimen and $L_0$ and $A_0$ those of the nominal specimen.
Rounded to \SI{0.1}{mm}, the nominal specimen measures $\SI{39.7}{mm} \times \SI{13.8}{mm} \times \SI{7.0}{mm}$, as in \cref{fig:res_setup}(b); its width differs from the mean width over all 36 specimens, \SI{13.7}{mm}, only by \SI{0.02}{mm}.
\cref{tab:specimens} lists both factors for every specimen.
They lie between $0.985$ and $1.018$ for the displacement and between $0.939$ and $1.172$ for the force, where the largest factor belongs to the thinnest specimen ($h = \SI{6.0}{mm}$).
For each agarose content and protocol, we report the mean force response and one standard deviation across the three specimens.
These mean responses serve as the targets of the inverse problems formulated next.

\subsection{Inverse discovery via Finite Element Model Updating}
\label{sec:discovery}

The tension tests of \cref{sec:experimental_setup} record the force at the grip while the grip follows a prescribed displacement history.
Neither the stress nor the internal state of the gel is observed.
Moreover, the force at a given instant depends on the whole loading history.
We therefore compare the measured force with that of a finite element model of the entire experiment, an approach known as Finite Element Model Updating (FEMU) \citep{mahnken1996,avril2008}.
This is a reduced approach, since each evaluation of the loss removes the state through a finite element solve \citep{roemer2025}.
In the following, we first introduce the conditions that distinguish the gels and state the optimization problem, then the inner problem with its discretization and solution, then the loss function and its gradient, and conclude with the inverse design.

\paragraph{Conditions.}
One material model shall describe a whole family of gels.
Its members differ in their composition, e.g., in the agarose content and possibly the contents of further constituents.
We collect these quantities in a vector of $N_{\mathrm{c}}$ conditions, $\mathbf{c} = [c_1, \dots, c_{N_{\mathrm{c}}}]^T$.
Since the conditions may differ in units and magnitude, we normalize every entry by its range in the training data,
\begin{equation}
\bar{c}_j := 2\, \frac{c_j - c_{j,\min}}{c_{j,\max} - c_{j,\min}} - 1, \qquad j = 1, \dots, N_{\mathrm{c}},
\label{eq:content_normalization}
\end{equation}
where $c_{j,\min}$ and $c_{j,\max}$ denote the smallest and the largest value of the $j$-th condition among all experiments considered.
Hence, every entry of $\bar{\mathbf{c}} = [\bar{c}_1, \dots, \bar{c}_{N_{\mathrm{c}}}]^T$ lies in $[-1, 1]$ within this range, and values outside this interval indicate an extrapolation.
We keep the range fixed when experiments are omitted from the training, such that a given gel has the same normalized conditions in every model.
An omitted gel at the end of the range is then an extrapolation, although its normalized condition lies on the boundary of $[-1, 1]$.
In the present work, the only condition is the agarose content, i.e., $N_{\mathrm{c}} = 1$ and $c_1 = c$.
Nothing in the following, however, depends on this choice.

\paragraph{Optimization problem.}
The material model is parameterized by the weights and biases $\bm{\theta}$ of its networks and by the conditions $\bar{\mathbf{c}}$.
In the discovery, the conditions $\bar{\mathbf{c}}_k$ of all $N_{\mathrm{exp}}$ training experiments are known, and we seek the network parameters,
\begin{equation}
\bm{\theta}^\ast = \arg\min_{\bm{\theta} \in \Theta}\;
\sum_{k=1}^{N_{\mathrm{exp}}} \sum_{n=1}^{N_{\mathrm{t}}}
\mathcal{L}_{k,n}\big(\bm{u}_{k,n}^\ast, \bm{q}_{k,n}^\ast; \bm{\theta}, \bar{\mathbf{c}}_k\big)
\quad \text{s.t.} \quad
\begin{cases}
G\big(\bm{u}_{k,n}^\ast, \bm{q}_{k,n}^\ast; \bm{\theta}, \bar{\mathbf{c}}_k\big)[\delta\bm{u}] = 0 \quad \forall\, \delta\bm{u} \in \mathcal{V}_0, \\[2pt]
\bm{r}_{\mathrm{i}}\big(\bm{q}_{k,n}^\ast, \bm{q}_{k,n-1}^\ast, \bm{F}(\bm{u}_{k,n}^\ast); \bm{\theta}, \bar{\mathbf{c}}_k\big) = \bm{0},
\end{cases}
\label{eq:discovery}
\end{equation}
for all time steps $n = 1, \dots, N_{\mathrm{t}}$ and all experiments $k = 1, \dots, N_{\mathrm{exp}}$.
The semicolon separates the state from the quantities that parameterize the material.
The state comprises the displacement field $\bm{u}$ and the field $\bm{q}$ of internal variables, i.e., of the inelastic stretch at every material point.
Further, $\mathcal{L}_{k,n}$ denotes the contribution of time step $t_n$ of experiment $k$ to the loss, and $\Theta$ the admissible set of network parameters, which collects the sign constraints of \cref{sec:networks}.
We train the networks by solving \cref{eq:discovery}.

The first constraint is the weak form of the balance of linear momentum, which we state next.
The second constraint is the local residual of the time-discrete evolution equation of the internal variables, which \cref{sec:neural_inelasticity} specifies, starting from the undeformed state $\bm{q}_{k,0}^\ast = \bm{q}_0$.
Both constraints are coupled.
The stress in the weak form depends on the internal variables, whose evolution in turn depends on the deformation through $\bm{F}(\bm{u})$.

\paragraph{Inner problem.}
We consider quasi-static deformations.
In general, body forces and tractions prescribed on the Neumann boundary contribute an external term to the weak form.
In the tension tests, however, the strip is loaded exclusively through displacements $\bar{\bm{u}}_n$ prescribed on the Dirichlet boundary $\partial\mathcal{B}_{\bm{u}}$ at time $t_n$, while the remaining boundary is free of tractions and body forces are negligible.
We therefore omit the external term.
The displacement field thus lies in $\mathcal{U}_n := \{\bm{u} \in H^1(\mathcal{B}; \mathbb{R}^3) \,|\, \bm{u} = \bar{\bm{u}}_n \text{ on } \partial\mathcal{B}_{\bm{u}}\}$, and the test functions lie in $\mathcal{V}_0 := \{\delta\bm{u} \in H^1(\mathcal{B}; \mathbb{R}^3) \,|\, \delta\bm{u} = \bm{0} \text{ on } \partial\mathcal{B}_{\bm{u}}\}$.
The weak form of the balance of linear momentum reads
\begin{equation}
G(\bm{u}_n, \bm{q}_n; \bm{\theta}, \bar{\mathbf{c}})[\delta\bm{u}] := \int_{\mathcal{B}} \bm{P}\big(\bm{F}(\bm{u}_n), \bm{q}_n; \bm{\theta}, \bar{\mathbf{c}}\big) : \mathrm{Grad}\, \delta\bm{u} \, \mathrm{d}V = 0 \quad \forall\, \delta\bm{u} \in \mathcal{V}_0,
\label{eq:weak_form}
\end{equation}
where $\bm{F} = \bm{I} + \mathrm{Grad}\, \bm{u}$ denotes the deformation gradient and $\bm{P}$ the first Piola--Kirchhoff stress, which the material model provides.

For a hyperelastic material, the weak form is the stationarity condition of the total potential energy, such that the inner problem can be posed as a minimization.
Here, the stress depends on the internal variables as well, which follow from the evolution equation and hence from the previous time step.
We therefore state the inner problem by its weak form rather than by a functional.\footnote{For generalized standard materials, whose evolution derives from a convex dissipation potential, an incremental functional per time step can be recovered \citep{halphen1975,germain1983}. We do not pursue this route here.}
Without applied tractions, the only forces on the specimen are the reactions on $\partial\mathcal{B}_{\bm{u}}$.
These reactions do work on the prescribed displacements and are recorded by the testing machine.

\paragraph{Temporal and spatial discretization.}
We divide the loading path into $N_{\mathrm{t}}$ time steps $t_n$ with increments $\Delta t_n := t_n - t_{n-1}$ and take the prescribed displacements $\bar{\bm{u}}_n$ from the recorded machine displacement.
In contrast to hyperelasticity, the time steps cannot be solved independently, since the internal variables carry the history from one step to the next.
We therefore solve them in sequence.
We use isoparametric trilinear hexahedral elements with $\bm{u}^h = \mathbf{N}\, \mathbf{d}^e$ and store the internal variables at the quadrature points.
The vector $\mathbf{q}_n$ collects them for all quadrature points at $t_n$.
Inserting the approximation into \cref{eq:weak_form} yields the global residual
\begin{equation}
\mathbf{r}(\mathbf{d}_n, \mathbf{q}_n; \bm{\theta}, \bar{\mathbf{c}}) := \overset{n_{\mathrm{el}}}{\underset{e=1}{\mathsf{A}}} \int_{\mathcal{B}^e} \bm{P} : \frac{\partial \bm{F}}{\partial \mathbf{d}^e} \, \mathrm{d}V,
\label{eq:global_residual}
\end{equation}
where $\mathbf{d}_n$ collects the nodal displacements at $t_n$ and $\mathsf{A}$ denotes the assembly over all $n_{\mathrm{el}}$ elements.
We split $\mathbf{d}_n = [\mathbf{d}_{\mathrm{f},n}, \mathbf{d}_{\mathrm{D},n}]$ and the residual into a free and a prescribed part, $\mathbf{r}_{\mathrm{f}}$ and $\mathbf{r}_{\mathrm{D}}$.
Equilibrium constrains only the free part, whereas the prescribed part yields the nodal reaction forces,
\begin{equation}
\mathbf{r}_{\mathrm{f},n} := \mathbf{r}_{\mathrm{f}}(\mathbf{d}_n, \mathbf{q}_n; \bm{\theta}, \bar{\mathbf{c}}) = \mathbf{0}, \qquad
\mathbf{f}_{\mathrm{D},n} := \mathbf{r}_{\mathrm{D}}(\mathbf{d}_n, \mathbf{q}_n; \bm{\theta}, \bar{\mathbf{c}}).
\label{eq:equilibrium}
\end{equation}
At the quadrature points, the error in the evolution equation defines the local residual
\begin{equation}
\mathbf{r}_{\mathrm{i},n} := \mathbf{r}_{\mathrm{i}}(\mathbf{q}_n, \mathbf{q}_{n-1}, \mathbf{d}_n; \bm{\theta}, \bar{\mathbf{c}}) = \mathbf{0}.
\label{eq:local_residual}
\end{equation}
The index $n$ marks the residuals of time step $t_n$.

\paragraph{Solution of the inner problem.}
At each time step, we solve \cref{eq:equilibrium,eq:local_residual} by a nested Newton--Raphson scheme.
For every global iterate $\mathbf{d}_{\mathrm{f},n}$, the local problems are solved for $\mathbf{q}_n$.
The global iteration then employs the consistent tangent
\begin{equation}
\mathbf{K}_n := \frac{\partial \mathbf{r}_{\mathrm{f},n}}{\partial \mathbf{d}_{\mathrm{f},n}} - \frac{\partial \mathbf{r}_{\mathrm{f},n}}{\partial \mathbf{q}_n} \left[\frac{\partial \mathbf{r}_{\mathrm{i},n}}{\partial \mathbf{q}_n}\right]^{-1} \frac{\partial \mathbf{r}_{\mathrm{i},n}}{\partial \mathbf{d}_{\mathrm{f},n}},
\label{eq:consistent_tangent}
\end{equation}
which accounts for the change of the internal variables with the nodal displacements by the implicit function theorem.
Since $\partial \mathbf{r}_{\mathrm{i},n}/\partial\mathbf{q}_n$ is block diagonal, its inverse is computed quadrature point by quadrature point.
In the implementation, we obtain $\mathbf{K}_n$ by forward-mode automatic differentiation of the residual, where the local problem is differentiated implicitly, without calculating any derivative by hand.

\paragraph{Loss function.}
The testing machine records the grip force, i.e., the axial resultant of the reactions at the moving grip.
In the model, we sum the axial components of the nodal reactions $\bm{f}^i_{\mathrm{D},n} \in \mathbb{R}^3$ over the set $\mathcal{F}$ of grip nodes, where $\bm{e}$ denotes the axial unit vector,
\begin{equation}
\mathcal{H}(\mathbf{d}_n, \mathbf{q}_n; \bm{\theta}, \bar{\mathbf{c}}) := \bm{e} \cdot \sum_{i \in \mathcal{F}} \bm{f}^i_{\mathrm{D},n}.
\label{eq:grip_force}
\end{equation}
The parameters affect $\mathcal{H}$ both through the equilibrium state and directly, since the reactions are computed from the stress at the current internal variables.
Each training experiment $k$ provides the measured force $f^{\mathrm{exp}}_{k,n}$ at the same times.
It is the mean response of three specimens of the same hydrogel formulation, mapped onto the nominal specimen of \cref{sec:experimental_setup}.

The peak forces of the softest and the stiffest training gel differ by a factor of about eight, \SI{0.585}{N} against \SI{4.860}{N}.
We therefore normalize the error of each experiment by its own peak force $\bar{f}_k := \max_n |f^{\mathrm{exp}}_{k,n}|$,
\begin{equation}
\mathcal{L}(\bm{\theta}) = \sum_{k=1}^{N_{\mathrm{exp}}} \frac{1}{N_{\mathrm{t}}} \sum_{n=1}^{N_{\mathrm{t}}} \left[ \frac{\mathcal{H}(\mathbf{d}_{k,n}, \mathbf{q}_{k,n}; \bm{\theta}, \bar{\mathbf{c}}_k) - f^{\mathrm{exp}}_{k,n}}{\bar{f}_k} \right]^2.
\label{eq:loss_discovery}
\end{equation}
Hence, every experiment enters with its relative error, and a soft gel counts as much as a stiff one.
Moreover, the value of the loss does not depend on the unit of force.
We enforce $\bm{\theta} \in \Theta$ by projecting the network parameters onto $\Theta$ after every update.

\paragraph{Adjoint-based gradient.}
We train the networks by gradient-based optimization.
The loss depends on $\bm{\theta}$ explicitly through the reactions, and implicitly through the states $\mathbf{d}_{\mathrm{f},n}$ and $\mathbf{q}_n$.
Two couplings distinguish this setting from hyperelasticity.
First, the stress, and thus the residual and the reactions, depend on the internal variables, i.e., $\partial \mathbf{r}_{\mathrm{f},n}/\partial\mathbf{q}_n \neq \mathbf{0}$ and $\partial\mathcal{H}/\partial\mathbf{q}_n \neq \mathbf{0}$.
Second, the internal variables of step $t_n$ are the history of step $t_{n+1}$.
A change of $\bm{\theta}$ thus propagates from $t_n$ to every later step.
We account for both couplings by the adjoint method \citep{michaleris1994,cao2003,plessix2006}.
We state it for one experiment, dropping the index $k$, and give a detailed derivation in \cref{app:adjoint}.
Let $\mathcal{L}_n$ denote the summand of time step $t_n$ in \cref{eq:loss_discovery}.
Starting from $\bm{\eta}_{N_{\mathrm{t}}+1} = \mathbf{0}$, we solve backward in time, for $n = N_{\mathrm{t}}, \dots, 1$,
\begin{equation}
\begin{bmatrix}
\big[\partial \mathbf{r}_{\mathrm{f},n} / \partial \mathbf{d}_{\mathrm{f},n}\big]^T & \big[\partial \mathbf{r}_{\mathrm{i},n} / \partial \mathbf{d}_{\mathrm{f},n}\big]^T \\[2pt]
\big[\partial \mathbf{r}_{\mathrm{f},n} / \partial \mathbf{q}_n\big]^T & \big[\partial \mathbf{r}_{\mathrm{i},n} / \partial \mathbf{q}_n\big]^T
\end{bmatrix}
\begin{bmatrix}
\bm{\lambda}_n \\ \bm{\eta}_n
\end{bmatrix}
=
\begin{bmatrix}
\big[\partial \mathcal{L}_n / \partial \mathbf{d}_{\mathrm{f},n}\big]^T \\[2pt]
\big[\partial \mathcal{L}_n / \partial \mathbf{q}_n\big]^T - \big[\partial \mathbf{r}_{\mathrm{i},n+1} / \partial \mathbf{q}_n\big]^T \bm{\eta}_{n+1}
\end{bmatrix},
\label{eq:adjoint}
\end{equation}
where $\bm{\lambda}_n$ and $\bm{\eta}_n$ denote the adjoint variables of the global and the local residual.
All derivatives are evaluated at the converged state of $t_n$.
The residual $\mathbf{r}_{\mathrm{i},n+1}$ belongs to the following step, which depends on $\mathbf{q}_n$ as its history.
The gradient of the loss is the sum of the contributions of all time steps,
\begin{equation}
\frac{\mathrm{d}\mathcal{L}}{\mathrm{d}\bm{\theta}} = \sum_{n=1}^{N_{\mathrm{t}}} \left[ \frac{\partial \mathcal{L}_n}{\partial \bm{\theta}} - \bm{\lambda}_n^T \frac{\partial \mathbf{r}_{\mathrm{f},n}}{\partial \bm{\theta}} - \bm{\eta}_n^T \frac{\partial \mathbf{r}_{\mathrm{i},n}}{\partial \bm{\theta}} \right],
\label{eq:gradient_discovery}
\end{equation}
Inserting the solution of \cref{eq:adjoint} confirms that \cref{eq:gradient_discovery} is the total derivative of the loss.
Its cost, one backward sweep per experiment, does not grow with the number of network parameters \citep{griewank2008}.\footnote{In the implementation, we obtain \cref{eq:gradient_discovery} by reverse-mode automatic differentiation \citep{griewank2008} through the time loop, combined with implicit differentiation \citep{blondel2022} of the local and the global Newton--Raphson iterations in JAX \citep{bradbury2018}.}
Since $\partial \mathbf{r}_{\mathrm{i},n}/\partial\mathbf{q}_n$ is block diagonal, $\bm{\eta}_n$ can be eliminated at every quadrature point.
This leaves a global system for $\bm{\lambda}_n$ with the transposed consistent tangent $\mathbf{K}_n^T$ of \cref{eq:consistent_tangent}.
Unlike for hyperelastic materials, $\mathbf{K}_n$ is in general not symmetric.
The term $\bm{\eta}_{n+1}$ transports the sensitivity of all later steps back to $t_n$, meaning that the adjoint equations are solved backward in time.
The same backward recursion underlies backpropagation through time in recurrent neural networks \citep{werbos1990} and the equations of optimal control \citep{bryson1975}.

\paragraph{Inverse design.}
Once $\bm{\theta}^\ast$ is found, the same finite element model can be inverted for the conditions.
The design keeps the network parameters fixed and seeks the conditions that reproduce a target force $f^{\mathrm{tar}}_n$, e.g., the measured response of a gel,
\begin{equation}
\bar{\mathbf{c}}^\ast = \arg\min_{\bar{\mathbf{c}} \in \mathbb{R}^{N_{\mathrm{c}}}} \mathcal{L}^{\mathrm{des}}(\bar{\mathbf{c}}),
\qquad \text{with} \quad
\mathcal{L}^{\mathrm{des}}(\bar{\mathbf{c}}) = \frac{1}{N_{\mathrm{t}}} \sum_{n=1}^{N_{\mathrm{t}}} \left[ \frac{\mathcal{H}(\mathbf{d}_n, \mathbf{q}_n; \bm{\theta}^\ast, \bar{\mathbf{c}}) - f^{\mathrm{tar}}_n}{\bar{f}} \right]^2,
\label{eq:design}
\end{equation}
subject to the constraints of \cref{eq:discovery} with $\bm{\theta} = \bm{\theta}^\ast$ and $\bar{f} := \max_n |f^{\mathrm{tar}}_n|$.
The design loss is thus the discovery loss of a single experiment, with the conditions as unknowns.
We do not restrict $\bar{\mathbf{c}}$ to $[-1, 1]^{N_{\mathrm{c}}}$, such that the design may also extrapolate beyond the training conditions.
Its gradient follows from the same adjoint equations with $\mathcal{L}^{\mathrm{des}}$ instead of $\mathcal{L}$, see \cref{app:design}.

Both inverse problems rest on the stress and on the evolution equation of the material, which we specify next.

\subsection{Neural inelastic model}
\label{sec:neural_inelasticity}

The inverse problems of \cref{sec:discovery} require the stress and the time-discrete evolution equation of the internal variables.
For the agarose gels, we adopt a neural inelastic model \citep{holthusen2026complement} and restrict it to isotropy.
Since the model is derived in detail there, we summarize only what the inverse problems need and state where we deviate.
Both of its potentials are neural networks, which we describe in detail in \cref{sec:networks}.
Here, we treat them as functions of their inputs and derive their required properties.
In the following, we first introduce the kinematics and the energetic potential, then the thermodynamic consistency, the dual dissipation potential, and its constant scaling, then the time-discrete local residual, and conclude with the requirements on the networks.

\paragraph{Kinematics.}
We decompose the deformation gradient multiplicatively into an elastic and an inelastic part, $\bm{F} = \bm{F}_{\mathrm{e}} \bm{F}_{\mathrm{i}}$ \citep{holthusen2026complement}.
This decomposition is unique only up to a rotation.
We therefore work in the co-rotated intermediate configuration \citep{holthusen2023}, in which the inelastic part enters through its right stretch tensor $\bm{U}_{\mathrm{i}}$ from $\bm{F}_{\mathrm{i}} = \bm{R}_{\mathrm{i}} \bm{U}_{\mathrm{i}}$.
The internal variable at every material point is hence the symmetric, positive definite tensor $\bm{U}_{\mathrm{i}}$ with six independent components.
We further use the right Cauchy--Green deformation tensor $\bm{C} = \bm{F}^T\bm{F}$, the inelastic right Cauchy--Green tensor $\bm{C}_{\mathrm{i}} := \bm{U}_{\mathrm{i}}^2$, the Jacobian $J = \det\bm{F}$, the inelastic Jacobian $J_{\mathrm{i}} := \det\bm{U}_{\mathrm{i}}$, and the elastic Jacobian $J_{\mathrm{e}} = J/J_{\mathrm{i}}$.

\paragraph{Energetic potential.}
The energetic potential consists of a network and a growth term,
\begin{equation}
\psi(\bm{C}, \bm{C}_{\mathrm{i}}; \bm{\theta}, \bar{\mathbf{c}}) := \mathcal{N}_\psi\big(\mathbf{x}(\bm{C}, \bm{C}_{\mathrm{i}}); \bm{\theta}, \bar{\mathbf{c}}\big) + \psi_{\mathrm{gr}}(J, J_{\mathrm{e}}),
\label{eq:energy}
\end{equation}
where $\mathcal{N}_\psi$ denotes a neural network with parameters $\bm{\theta}$, conditioned on $\bar{\mathbf{c}}$.
Its input collects ten invariants, each passed through a normalization function,
\begin{equation}
\begin{aligned}
\mathbf{x} := \Big[\,
&\beta_1\big(\bm{C}\bm{C}_{\mathrm{i}}^{-1}\big),\;
\beta_1\big(J_{\mathrm{i}}^{-2}\, \bm{C}_{\mathrm{i}} \operatorname{cof}\bm{C}\big),\;
\beta_2\big(J/J_{\mathrm{i}}\big),\;
\beta_1\big(\bm{C}_{\mathrm{i}}\big),\;
\beta_1\big(\operatorname{cof}\bm{C}_{\mathrm{i}}\big),\;
\beta_2(J), \\
&\beta_1(\bm{C}),\;
\beta_1(\operatorname{cof}\bm{C}),\;
\beta_1\big(J_{\mathrm{i}}^{-2}\, \bm{C}_{\mathrm{i}} \operatorname{cof}\bm{C}\, \bm{C}_{\mathrm{i}}\big),\;
\beta_1\big(J_{\mathrm{i}}^{2}\, \bm{C}\bm{C}_{\mathrm{i}}^{-2}\big)
\,\Big]^T,
\end{aligned}
\label{eq:energy_inputs}
\end{equation}
with the normalization functions
\begin{equation}
\beta_1(\bm{A}) := \operatorname{tr}\bm{A} - 3 - \ln\det\bm{A}, \qquad
\beta_2(a) := a - 1 - \ln a.
\label{eq:beta}
\end{equation}
The first three entries of $\mathbf{x}$ describe the elastic deformation, the next three the inelastic deformation, the seventh and eighth the total deformation, and the last two couple elastic and inelastic parts.
They stem from the irreducible isotropic basis of the elastic right and the inelastic left Cauchy--Green tensors in the intermediate configuration, mapped onto the reference configuration \citep{holthusen2026complement}.
In the sixth entry, $J$ replaces $J_{\mathrm{i}}$, such that the volumetric growth acts on the total volume.\footnote{The last two entries are normalized by $\beta_1$. In \citep{holthusen2026complement}, $\beta_3$ is printed for them, which is a typo. With $\beta_3$, neither the entries nor their derivatives would vanish in the reference state.}

\paragraph{Normalization.}
Both $\beta_1$ and $\beta_2$ are convex and non-negative.
Moreover, they vanish together with their first derivative at $\bm{A} = \bm{I}$ and $a = 1$.
Hence, every entry of $\mathbf{x}$ and its derivative vanish at $\bm{C} = \bm{C}_{\mathrm{i}} = \bm{I}$.
If, in addition, the network vanishes at zero input, the energetic potential and the stress vanish in the undeformed state for all $\bm{\theta}$ and $\bar{\mathbf{c}}$.
In contrast to the hyperelastic network in \citep{holthusen2026hyperreduction}, whose inputs have a non-zero slope at the reference state, no additional normalization term is required.
If the network is moreover non-decreasing, $\mathbf{x} \geq \mathbf{0}$ implies that its contribution to the energetic potential is non-negative.

\paragraph{Convexity in the deformation.}
For frozen internal variables, the energetic potential is designed to be polyconvex in the sense of \citep{ball1977}.
This requires a function $\mathcal{P}(\,\cdot\,; \bm{C}_{\mathrm{i}})$ that is jointly convex in its three arguments and satisfies $\psi(\bm{F}^T\bm{F}, \bm{C}_{\mathrm{i}}) = \mathcal{P}(\bm{F}, \operatorname{cof}\bm{F}, \det\bm{F}; \bm{C}_{\mathrm{i}})$ for all $\bm{F}$ with $\det\bm{F} > 0$.
For fixed $\bm{C}_{\mathrm{i}}$, each entry of $\mathbf{x}$ is convex in $\bm{F}$, in $\operatorname{cof}\bm{F}$, or in $J$ \citep{holthusen2026complement}.
Since a convex, non-decreasing function of convex arguments is convex \citep{Rockafellar1970}, a network that is convex and non-decreasing in $\mathbf{x}$ provides such a function.
Along a load path with $\dot{\bm{U}}_{\mathrm{i}} \neq \bm{0}$, however, the inelastic stretch follows from the evolution equation and thus depends on the deformation itself.
The response is then governed by $\psi\big(\bm{C}, \bm{C}_{\mathrm{i}}(\bm{F})\big)$, whose convexity properties in $\bm{F}$ do not follow from those at fixed $\bm{C}_{\mathrm{i}}$.
This design is thus carried over from hyperelasticity, but it is no guarantee for the inelastic boundary value problem.

\paragraph{Growth term.}
The growth term adds a convex volumetric contribution that the network cannot remove,
\begin{equation}
\psi_{\mathrm{gr}}(J, J_{\mathrm{e}}) := \epsilon \big[\beta_2(J) + \beta_2(J_{\mathrm{e}})\big],
\label{eq:growth}
\end{equation}
where $0 < \epsilon \ll 1$ denotes a fixed parameter.
It lets the energetic potential grow without bound as $J \to 0^+$ or $J_{\mathrm{e}} \to 0^+$, inspired by the requirement that the total and the elastic volume ratios remain positive.
It does not, however, render $\psi$ coercive in the sense of \citep{ball1977}.
Such an estimate requires growth in $\|\bm{F}\|$, in $\|\operatorname{cof}\bm{F}\|$, and in a superlinear power of $J$.
In contrast, $\beta_2$ grows only linearly for large volume ratios, and any growth in the isochoric invariants depends on the trained weights.
Consequently, the existence theorem in \citep{ball1977} does not apply, not even for frozen internal variables.
Moreover, the internal variables are not independent of the deformation.
They follow from the evolution equation and hence from the entire history of $\bm{F}$, such that the energy of a time step depends on the deformation also through $\bm{C}_{\mathrm{i}}$.
Polyconvexity in $\bm{F}$ at frozen internal variables therefore says little about the coupled problem.
Existence results for such problems rest on a time-incremental minimization over the deformation and the internal variables together, in which a dissipation distance controls the internal variables and the condensed energy is polyconvex \citep{mielke2003,mielke2004}, see also \citep{mielke2015} for rate-independent and \citep{mielke2014visco} for viscoelastic materials.
Whether the present potentials satisfy such conditions is not examined here.

\paragraph{Thermodynamic consistency.}
In the co-rotated intermediate configuration, the reduced dissipation inequality reads
\begin{equation}
\mathcal{D} := \bm{\Sigma} : \bm{D}_{\mathrm{i}} \geq 0, \qquad
\bm{\Sigma} := -2\, \bm{U}_{\mathrm{i}} \operatorname{sym}\!\Big(\frac{\partial \psi}{\partial \bm{C}_{\mathrm{i}}}\Big) \bm{U}_{\mathrm{i}}, \qquad
\bm{D}_{\mathrm{i}} := \operatorname{sym}\big(\dot{\bm{U}}_{\mathrm{i}} \bm{U}_{\mathrm{i}}^{-1}\big) = \tfrac{1}{2}\bm{U}_{\mathrm{i}}^{-1} \dot{\bm{C}}_{\mathrm{i}} \bm{U}_{\mathrm{i}}^{-1},
\label{eq:driving_force}
\end{equation}
where $\bm{\Sigma}$ denotes the driving force conjugate to the inelastic stretching $\bm{D}_{\mathrm{i}}$ \citep{holthusen2023,holthusen2026complement}.
Under the same condition as the energetic potential and the stress, the driving force vanishes in the undeformed state.
To satisfy this inequality a priori, we derive the inelastic stretching from a dual dissipation potential $\phi$ \citep{rice1971,germain1983},
\begin{equation}
\bm{D}_{\mathrm{i}} = \frac{\partial \phi}{\partial \bm{\Sigma}},
\label{eq:evolution}
\end{equation}
which is an ordinary differential equation for $\bm{C}_{\mathrm{i}}$ at every material point.
Let $\phi$ depend on $\bm{\Sigma}$ through a vector $\mathbf{s}$ of invariants that are positively 1-homogeneous, i.e., $(\partial \mathbf{s}/\partial\bm{\Sigma}) : \bm{\Sigma} = \mathbf{s}$.
Then the dissipation reduces to
\begin{equation}
\mathcal{D} = \frac{\partial \phi}{\partial \mathbf{s}} \cdot \mathbf{s} \geq \phi(\mathbf{s}) - \phi(\mathbf{0}) \geq 0,
\label{eq:dissipation_bound}
\end{equation}
where the first inequality holds if $\phi$ is convex in $\mathbf{s}$ and the second if $\phi$ is zero-valued and non-negative.
These three properties are thus sufficient for thermodynamic consistency \citep{holthusen2026generalized,flaschel2025convex,ji2026}.
The relaxation of convexity to monotonicity along the invariants in \citep{holthusen2026complement} is not used here.

\paragraph{Dual dissipation potential.}
For isotropy, we use two invariants of the scaled driving force $\bm{A} := \bm{\Sigma}/J$,
\begin{equation}
\mathbf{s} := \Big[\operatorname{tr}\bm{A},\; \sqrt{J_2 + \sigma_{\mathrm{r}}^2} - \sigma_{\mathrm{r}}\Big]^T, \qquad
J_2 := \tfrac{1}{2} \operatorname{tr}\big((\operatorname{dev}\bm{A})^2\big),
\label{eq:stress_invariants}
\end{equation}
where $\sigma_{\mathrm{r}} > 0$ denotes a small regularization stress.\footnote{In contrast to \citep{holthusen2026complement}, we omit the third invariant, the cubic root of $\tfrac{1}{3}\operatorname{tr}\big((\operatorname{dev}\bm{A})^3\big)$. In preliminary trainings, it drove most of the inelastic flow in the first cycle and changed its sign during the test, such that the peak force of the model rose from cycle to cycle. Moreover, its root is not differentiable at a Lode angle of $30^\circ$, independent of the magnitude of the driving force. Without it, both invariants in \cref{eq:stress_invariants} are convex in $\bm{\Sigma}$, which the variant in \cref{app:variant_sigma} exploits.}
The first invariant is linear and the second a smoothed norm of the deviator, which, in contrast to $\sqrt{J_2}$, is differentiable at $\bm{\Sigma} = \bm{0}$.
For $J_2 \gg \sigma_{\mathrm{r}}^2$, the second invariant approaches $\sqrt{J_2}$, such that both invariants are positively 1-homogeneous in $\bm{\Sigma}$.\footnote{Below this stress, homogeneity holds only approximately. With $(\partial s_2/\partial\bm{A}) : \bm{A} - s_2 = \sigma_{\mathrm{r}}\big[1 - \sigma_{\mathrm{r}}/\sqrt{J_2 + \sigma_{\mathrm{r}}^2}\big] \in [0, \sigma_{\mathrm{r}})$, the dissipation differs from \cref{eq:dissipation_bound} by at most $|\partial\phi/\partial s_2|\, \sigma_{\mathrm{r}}$, cf.\ \citep{holthusen2026complement}.}
If the energetic potential depends on the elastic deformation only, $\bm{\Sigma}$ and the Kirchhoff stress have the same eigenvalues \citep{dettmer2004}.
Dividing by $J$ then yields the eigenvalues of the Cauchy stress, the scale on which viscosities are commonly given.
In the present energetic potential, several entries of $\mathbf{x}$ depend on $\bm{C}_{\mathrm{i}}$ as well, such that this correspondence holds only approximately.
The network of the dual dissipation potential receives the invariants together with their negatives,
\begin{equation}
\mathbf{y} := \begin{bmatrix} \mathbf{s} \\ -\mathbf{s} \end{bmatrix}, \qquad
\phi(\bm{\Sigma}, J; \bm{\theta}, \bar{\mathbf{c}}) := \zeta \left[ \mathcal{N}_\phi(\mathbf{y}; \bm{\theta}, \bar{\mathbf{c}}) - \frac{\partial \mathcal{N}_\phi}{\partial \mathbf{y}}\bigg|_{\mathbf{y} = \mathbf{0}} \cdot \mathbf{y} \right],
\label{eq:dual_potential}
\end{equation}
where $\mathcal{N}_\phi$ denotes a second neural network with parameters $\bm{\theta}$, conditioned on $\bar{\mathbf{c}}$, and $\zeta > 0$ a constant scale, which we discuss below.
Since $\mathbf{y}$ depends linearly on $\mathbf{s}$, convexity in $\mathbf{y}$ carries over to $\mathbf{s}$.

\begin{figure}[tbp]
    \centering
    \includegraphics{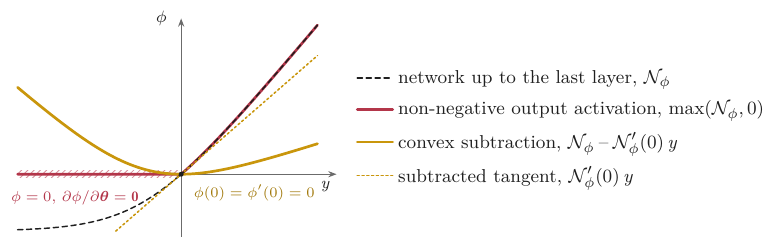}
    \caption{\textbf{Non-negativity of the dual dissipation potential, one-dimensional illustration.} The anchored convex network up to its last layer (dashed) vanishes at the origin but has a non-zero slope there. A non-negative output activation, e.g., a ReLU (red), cuts off its negative part. On the resulting half-axis (hatched), $\phi$, the inelastic stretching, and their derivatives with respect to all network parameters vanish, such that the training cannot activate the flow from states in this region. The convex subtraction (yellow) instead removes the tangent at the origin (dotted), \cref{eq:dual_potential}. The potential remains convex, vanishes together with its slope at the origin, and is positive on both sides.}
    \label{fig:convex_subtraction}
\end{figure}

\paragraph{Convex subtraction.}
Let $\mathcal{N}_\phi$ be convex in $\mathbf{y}$ and vanish at $\mathbf{y} = \mathbf{0}$.
Since its slope at the origin does not vanish in general, it takes both signs, and non-negativity has to be enforced separately.
In \citep{holthusen2026complement}, non-negativity follows from a non-negative activation of the last layer, e.g., a ReLU, which, however, sets $\phi$, $\bm{D}_{\mathrm{i}}$, and all their parameter derivatives to zero wherever the network is negative, see \cref{fig:convex_subtraction}.
Training at the material point over many states of the driving force still finds the active region, whereas the grip forces of a single protocol probe too few states. In preliminary trainings with such an activation, all models ended purely elastic.
We therefore subtract the tangent plane at the origin, i.e., the second term in \cref{eq:dual_potential}.
The resulting potential is convex in $\mathbf{y}$ and hence in $\mathbf{s}$, vanishes together with its slope at the origin, and is thus non-negative everywhere, which satisfies \cref{eq:dissipation_bound}.
The vanishing slope moreover implies $\bm{D}_{\mathrm{i}} = \bm{0}$ at $\bm{\Sigma} = \bm{0}$, i.e., the undeformed material does not creep.
The subtraction, however, also restricts the class of material behavior.
Since the smooth, convex potential has its minimum only at the origin, its gradient vanishes only there, unless the network is affine along a ray through the origin.
Any non-zero driving force thus causes inelastic flow, and no purely elastic domain exists.
Consequently, the model is restricted to viscoelastic behavior, and (visco-)plasticity with a yield threshold is excluded, in contrast to output activations that cut off negative values \citep{boes2026,vandervelden2026}.
Near the stress-free state, $s_2 \approx J_2/(2\sigma_{\mathrm{r}})$ is quadratic, such that the deviatoric fluidity vanishes at $\bm{\Sigma} = \bm{0}$, although the deviatoric flow does not vanish for any non-zero deviatoric driving force.
Finally, $\phi$ is not necessarily convex in $\bm{\Sigma}$, since $-s_2$ is concave. \cref{app:variant_sigma} presents a variant that is.

\paragraph{Constant scaling.}
The dual dissipation potential carries the constant scale $\zeta$ in \cref{eq:dual_potential}, which is not trained.
It sets the magnitude of the inelastic flow at the beginning of the training.
In the units of the model, the inputs and the output of the network are of order one, whereas the inelastic stretching has to match the rate of the experiment.
For randomly initialized network parameters, there is no reason for both to agree.
In the present setting, the initial network yields an inelastic stretching about three orders of magnitude below the strain rate of the experiment, see \cref{tab:settings}.
The optimizer would then first have to bridge this gap through the weights, while the response of the initial model is practically elastic.
We therefore choose $\zeta$ once before the training, such that the initial model flows at the rate of the experiment.
Since the initial model is the same for every condition (\cref{sec:networks}), we evaluate it at $\bar{\mathbf{c}} = \mathbf{0}$ in isochoric uniaxial tension, $\bm{F} = \operatorname{diag}\big(\lambda_{\max}, \lambda_{\max}^{-1/2}, \lambda_{\max}^{-1/2}\big)$, where $\lambda_{\max} = 1 + \max_c u_{\max}(c)/L_0$ denotes the peak stretch of the training data, with $\bm{C}_{\mathrm{i}} = \bm{I}$, and set
\begin{equation}
\zeta := \frac{\dot{\varepsilon}_{\mathrm{exp}}}{\big\|\partial \phi_1 / \partial \bm{\Sigma}\big\|}, \qquad
\dot{\varepsilon}_{\mathrm{exp}} := \operatorname*{median}_{c}\, \frac{u_{\max}(c)}{L_0\, t_{\max}(c)},
\label{eq:scaling}
\end{equation}
where $\phi_1$ denotes \cref{eq:dual_potential} with $\zeta = 1$, and $\dot{\varepsilon}_{\mathrm{exp}}$ the nominal strain rate. Here, $u_{\max}(c)$ denotes the largest grip displacement of the mean response at the content $c$, $t_{\max}(c)$ the time from the start of the test until it is first reached, and $L_0$ the free length of the nominal specimen.
The maximum and the median run over the contents of the training data.
Since $\zeta$ is positive and constant, it changes neither the convexity, nor the zero value, nor the slope at the origin, nor the sign of the dissipation.
In principle, the same factor could be absorbed into the non-negative output weights of $\mathcal{N}_\phi$.
Keeping it outside the network leaves the initialization and the scale of the parameters unchanged, and only fixes the unit in which the network measures the fluidity.
The resulting values of $\zeta$ are listed in \cref{tab:settings}.

\paragraph{Time-discrete local residual.}
We use the time steps $t_n$ and increments $\Delta t_n$ of \cref{sec:discovery}.
We integrate \cref{eq:evolution} by an implicit exponential scheme \citep{holthusen2023,vladimirov2008}, which yields the local residual at every material point,
\begin{equation}
\bm{r}_{\mathrm{i},n} := \bm{C}_{\mathrm{i},n-1} - \bm{U}_{\mathrm{i},n} \exp\!\big(-2\, \Delta t_n\, \bm{D}_{\mathrm{i},n}\big) \bm{U}_{\mathrm{i},n} = \bm{0},
\qquad
\bm{D}_{\mathrm{i},n} := \frac{\partial \phi}{\partial \bm{\Sigma}}\Big(\bm{\Sigma}(\bm{C}_n, \bm{U}_{\mathrm{i},n}), J_n; \bm{\theta}, \bar{\mathbf{c}}\Big).
\label{eq:evolution_discrete}
\end{equation}
The exponential map keeps $\bm{C}_{\mathrm{i}}$ symmetric and positive definite for any step size.
Since $\bm{D}_{\mathrm{i},n}$ depends on $\bm{U}_{\mathrm{i},n}$ through the driving force, \cref{eq:evolution_discrete} is nonlinear.
We solve it for the six components of $\bm{U}_{\mathrm{i},n}$ by a local Newton--Raphson scheme, starting from $\bm{U}_{\mathrm{i},n-1}$.\footnote{We evaluate the matrix exponential by a truncated Taylor series with scaling and squaring \citep{moler2003,higham2008}, and evaluate the Taylor polynomial with the reduced number of matrix products of \citep{bader2019}. Its degree and the number of squarings are listed in \cref{tab:settings}. In contrast to an eigendecomposition, it remains differentiable for isotropic arguments, in particular for $\bm{D}_{\mathrm{i}} = \bm{0}$ in the first increment.}
The stress then follows as $\bm{P} = \partial\psi/\partial\bm{F}$ at the converged $\bm{C}_{\mathrm{i},n}$.
In \citep{holthusen2026complement}, a Liquid Neural Network predicts the internal variables during training instead.
In contrast, we solve \cref{eq:evolution_discrete} in every forward evaluation.
Hence, the local residual enters the inverse problems of \cref{sec:discovery} as an exact constraint.

\paragraph{Requirements on the networks.}
The properties derived above hold for any two networks that satisfy three requirements,
\begin{itemize}
\item[(R1)] $\mathcal{N}_\psi$ is convex and non-decreasing in $\mathbf{x}$ and vanishes at $\mathbf{x} = \mathbf{0}$,
\item[(R2)] $\mathcal{N}_\phi$ is convex and non-decreasing in $\mathbf{y}$ and vanishes at $\mathbf{y} = \mathbf{0}$,
\item[(R3)] (R1) and (R2) hold for every fixed $\bar{\mathbf{c}}$.
\end{itemize}
Requirement (R1) yields the normalization, the non-negativity, and the convexity of the energetic potential at frozen internal variables.
Requirement (R2) renders $\mathcal{N}_\phi$ convex in $\mathbf{s}$, and together with the convex subtraction it yields thermodynamic consistency and a creep-free undeformed state.
Monotonicity in $\mathbf{y}$ is not needed for consistency, but it lets both networks share one architecture.
It imposes no monotonicity in $\mathbf{s}$, since the derivative with respect to each invariant is the difference of two non-negative derivatives and may take either sign.
Requirement (R3) transfers all properties to every gel of the family.
We construct networks that satisfy the three requirements next.

\subsection{FiLM- and MoE-conditioned physics-constrained neural networks}
\label{sec:networks}

The material model of \cref{sec:neural_inelasticity} requires two networks that satisfy the requirements (R1) to (R3).
In the following, we first introduce a network architecture and show that it satisfies (R1) and (R2), and conclude with two ways to let the conditions enter the networks such that (R3) holds as well.

\paragraph{Input Convex Neural Network.}
We represent both $\mathcal{N}_\psi$ and $\mathcal{N}_\phi$ by zero-anchored Input Convex Neural Networks (ICNNs) \citep{amos_input_2017} with skip connections from the input \citep{holthusen2026complement,holthusen2026hyperreduction}.
For an input $\mathbf{x}$, which is $\mathbf{y}$ in the case of $\mathcal{N}_\phi$, the hidden layers and the output read
\begin{equation}
\begin{aligned}
\mathbf{z}_\ell &:= \mathbf{W}_\ell \mathbf{h}_{\ell-1} + \mathbf{S}_\ell \mathbf{x} + \mathbf{b}_\ell, &
\mathbf{h}_\ell &:= \varphi_\ell(\mathbf{z}_\ell) - \varphi_\ell(\mathbf{b}_\ell), \quad \ell = 1, \dots, L, \\
z_{\mathrm{o}} &:= \mathbf{W}_{\mathrm{o}} \mathbf{h}_L + \mathbf{S}_{\mathrm{o}} \mathbf{x}, &
\mathcal{N} &:= \varphi_{\mathrm{o}}(z_{\mathrm{o}}) - \varphi_{\mathrm{o}}(0),
\end{aligned}
\label{eq:icnn}
\end{equation}
with $\mathbf{h}_0 := \mathbf{0}$.
Here, $\mathbf{z}_\ell$ denotes the pre-activation and $\mathbf{h}_\ell$ the output of layer $\ell$.
The matrix $\mathbf{W}_\ell$ acts on the previous layer, $\mathbf{S}_\ell$ on the original input, and $\mathbf{b}_\ell$ is a bias vector.
The output combines the last layer and the input with the row vectors $\mathbf{W}_{\mathrm{o}}$ and $\mathbf{S}_{\mathrm{o}}$ and carries no bias.
The functions $\varphi_\ell$ and $\varphi_{\mathrm{o}}$ denote the activations, and $\bm{\theta}$ collects all weights and biases.
At zero input, all previous layers vanish, such that $\mathbf{z}_\ell = \mathbf{b}_\ell$ and $z_{\mathrm{o}} = 0$.
Subtracting the activation of these values anchors the network, i.e., $\mathcal{N}(\mathbf{0}) = 0$ for all parameter values.
This is the zero-valuedness required by (R1) and (R2).

\paragraph{Convexity and monotonicity.}
We constrain all weights $\mathbf{W}_\ell$, $\mathbf{S}_\ell$, $\mathbf{W}_{\mathrm{o}}$, and $\mathbf{S}_{\mathrm{o}}$ to be non-negative and denote the resulting admissible set of parameters by $\Theta$.
The hidden layers use the softplus activation, which is convex and non-decreasing.
Since a convex, non-decreasing function of convex arguments is convex \citep{Rockafellar1970}, every layer is convex and non-decreasing in its input, and so is the network.
The output activation is the softplus for $\mathcal{N}_\psi$ and the identity for $\mathcal{N}_\phi$.
Hence, $\mathcal{N}_\psi$ satisfies (R1) and $\mathcal{N}_\phi$ satisfies (R2).

\paragraph{Conditioning.}
The conditions never enter the convex path of a network.
Instead, $\bar{\mathbf{c}}$ acts on the network parameters, such that convexity, monotonicity, and anchoring hold for every fixed $\bar{\mathbf{c}}$, as (R3) requires.
We consider two architectures that guarantee this, and each potential receives its own conditioning.

\begin{figure}[tbp]
    \centering
    \includegraphics[width=\textwidth]{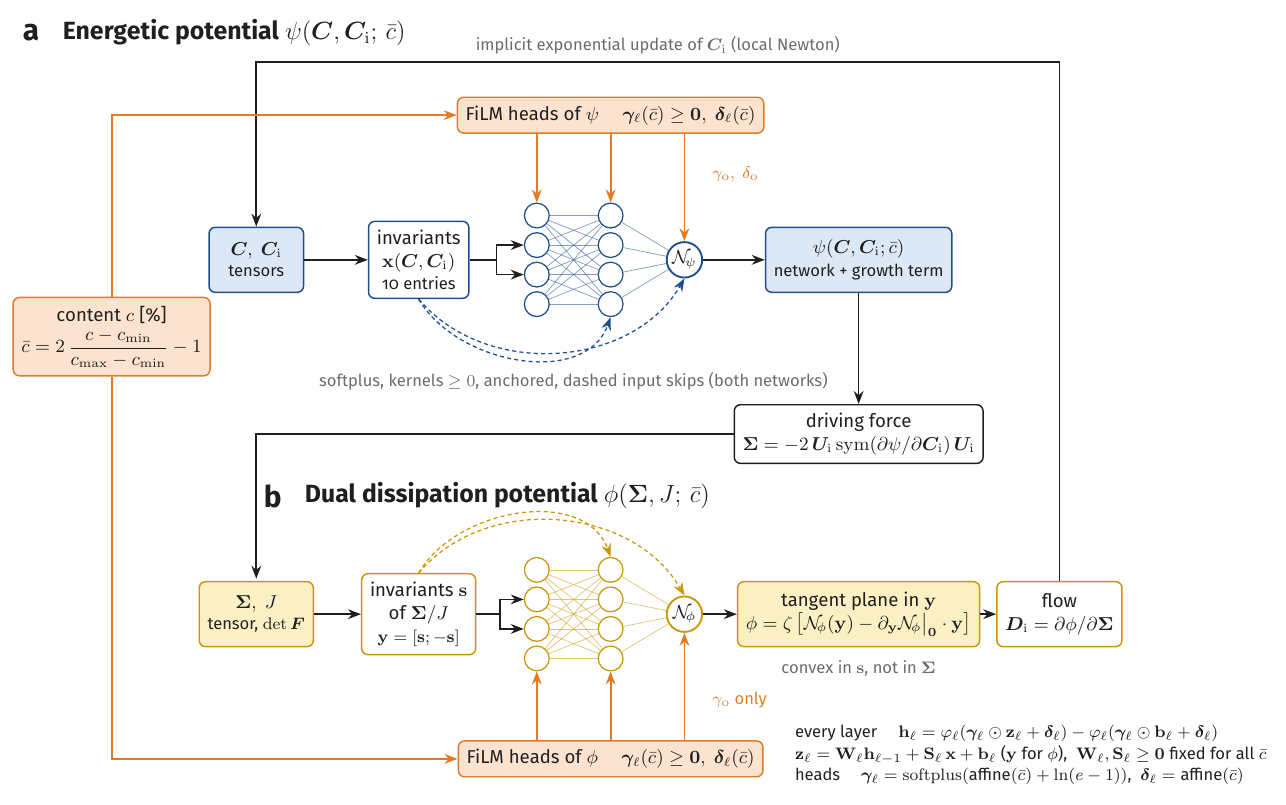}
    \caption{\textbf{FiLM-conditioned neural inelastic model.} (a) The energetic potential maps the ten invariants $\mathbf{x}(\bm{C}, \bm{C}_{\mathrm{i}})$ of \cref{eq:energy_inputs} through an Input Convex Neural Network with non-negative kernels, anchored at zero and with input skips (dashed), and adds the growth term \cref{eq:growth}. Its derivative yields the driving force $\bm{\Sigma}$ of \cref{eq:driving_force}. (b) The invariants $\mathbf{s}$ of $\bm{\Sigma}/J$, \cref{eq:stress_invariants}, enter the dual dissipation potential as $\mathbf{y} = [\mathbf{s}; -\mathbf{s}]$. The tangent plane in $\mathbf{y}$ is subtracted, and the result is scaled by $\zeta$, \cref{eq:dual_potential}. The inelastic stretching $\bm{D}_{\mathrm{i}} = \partial\phi/\partial\bm{\Sigma}$ updates $\bm{C}_{\mathrm{i}}$ by the implicit exponential scheme \cref{eq:evolution_discrete}. The normalized content $\bar{c}$ (orange) scales and shifts the pre-activation of every layer by $\bm{\gamma}_\ell(\bar{c}) \geq \mathbf{0}$ and $\bm{\delta}_\ell(\bar{c})$, \cref{eq:film}, but never enters the convex path. The output of $\mathcal{N}_\phi$ is only scaled, since a shift would cancel against the anchoring.}
    \label{fig:networks_film}
\end{figure}

\paragraph{Feature-wise Linear Modulation.}
The first architecture is Feature-wise Linear Modulation, abbreviated as FiLM by the authors who introduced it to let an external input steer the layers of a network \citep{perez2018film}.
It scales and shifts the pre-activation $\mathbf{z}_\ell$ of \cref{eq:icnn} in every layer, while the pre-activation itself, and with it the input $\mathbf{x}$ through $\mathbf{S}_\ell \mathbf{x}$, remains unchanged,
\begin{equation}
\mathbf{h}_\ell := \varphi_\ell\big(\bm{\gamma}_\ell(\bar{\mathbf{c}}) \odot \mathbf{z}_\ell + \bm{\delta}_\ell(\bar{\mathbf{c}})\big) - \varphi_\ell\big(\bm{\gamma}_\ell(\bar{\mathbf{c}}) \odot \mathbf{b}_\ell + \bm{\delta}_\ell(\bar{\mathbf{c}})\big), \qquad
\mathcal{N}_\psi := \varphi_{\mathrm{o}}\big(\gamma_{\mathrm{o}}(\bar{\mathbf{c}})\, z_{\mathrm{o}} + \delta_{\mathrm{o}}(\bar{\mathbf{c}})\big) - \varphi_{\mathrm{o}}\big(\delta_{\mathrm{o}}(\bar{\mathbf{c}})\big),
\label{eq:film}
\end{equation}
where $\odot$ denotes the component-wise product.
The scale $\bm{\gamma}_\ell$ and the shift $\bm{\delta}_\ell$ follow from affine maps of $\bar{\mathbf{c}}$, and a shifted softplus, $z \mapsto \ln\big(1 + [e-1] \exp z\big)$, keeps the scale positive.
The subtracted terms are the modulated pre-activations at zero input, where $\mathbf{z}_\ell = \mathbf{b}_\ell$ and $z_{\mathrm{o}} = 0$, such that the network remains zero-anchored.
Since $\bm{\gamma}_\ell \geq \mathbf{0}$, every layer remains convex and non-decreasing for every $\bar{\mathbf{c}}$.
For $\mathcal{N}_\phi$, whose output activation is the identity, a shift of the output would cancel against the subtracted term, such that only the scale remains, $\mathcal{N}_\phi = \gamma_{\mathrm{o}}(\bar{\mathbf{c}})\, z_{\mathrm{o}}$.
At initialization, $\bm{\gamma}_\ell = \mathbf{1}$ and $\bm{\delta}_\ell = \mathbf{0}$, such that the initial model is the same for every condition.
\cref{fig:networks_film} summarizes the FiLM-conditioned material model.

\begin{figure}[tbp]
    \centering
    \includegraphics[width=\textwidth]{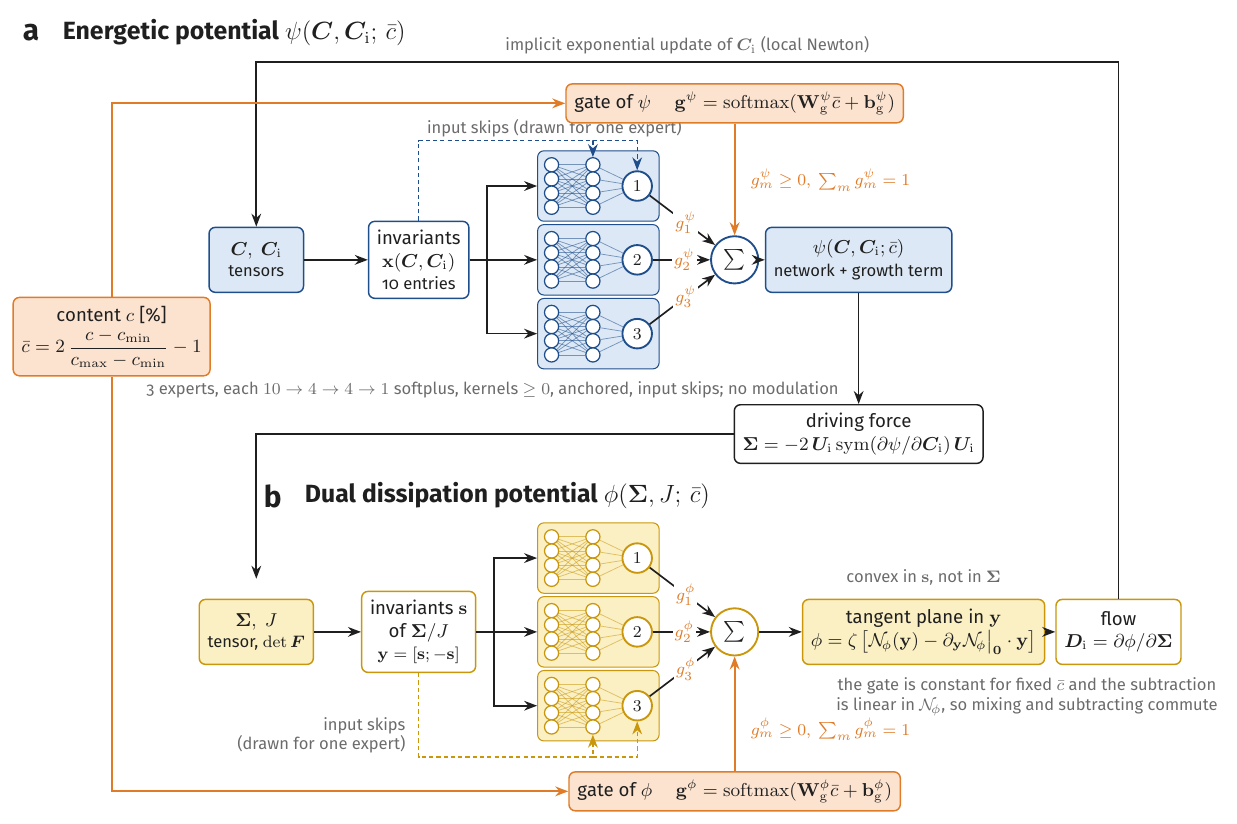}
    \caption{\textbf{MoE-conditioned neural inelastic model.} Energetic potential (a) and dual dissipation potential (b) as in \cref{fig:networks_film}, but each network is a mixture of three fixed experts of the form \cref{eq:icnn}, \cref{eq:moe}. A gate per potential reads the normalized content $\bar{c}$ alone and yields non-negative weights that sum to one, such that every mixture is convex, non-decreasing, and anchored in its input. Since the gate is constant for a fixed content, mixing the experts and subtracting the tangent plane commute.}
    \label{fig:networks_moe}
\end{figure}

\paragraph{Mixture of Experts.}
The second architecture is a Mixture of Experts (MoE) \citep{jacobs1991}.
It blends $N_{\mathrm{m}}$ unconditioned networks of the form \cref{eq:icnn}, the experts, with weights that depend on the conditions,
\begin{equation}
\mathcal{N}(\mathbf{x}; \bm{\theta}, \bar{\mathbf{c}}) := \sum_{m=1}^{N_{\mathrm{m}}} g_m(\bar{\mathbf{c}})\, \mathcal{N}^{(m)}(\mathbf{x}), \qquad
\mathbf{g}(\bar{\mathbf{c}}) := \operatorname{softmax}\big(\mathbf{W}_{\mathrm{g}}\, \bar{\mathbf{c}} + \mathbf{b}_{\mathrm{g}}\big),
\label{eq:moe}
\end{equation}
where $\mathbf{W}_{\mathrm{g}} \in \mathbb{R}^{N_{\mathrm{m}} \times N_{\mathrm{c}}}$ and $\mathbf{b}_{\mathrm{g}} \in \mathbb{R}^{N_{\mathrm{m}}}$ denote the parameters of the gate $\mathbf{g}(\bar{\mathbf{c}})$.
The gate assigns to every condition the weights with which the experts enter the mixture.
For every $\bar{\mathbf{c}}$, the weights $g_m$ are non-negative and sum to one.
The mixture is thus a convex combination of the experts and inherits convexity, monotonicity, and anchoring for any gate parameters.
This holds only because the gate reads $\bar{\mathbf{c}}$ alone.
A gate that also depended on $\mathbf{x}$ would multiply two functions of the input and lose convexity.
At initialization, $\mathbf{W}_{\mathrm{g}} = \mathbf{0}$ and $\mathbf{b}_{\mathrm{g}} = \mathbf{0}$, such that $g_m = 1/N_{\mathrm{m}}$ and the initial model is the mean of the experts for every condition.
\cref{fig:networks_moe} summarizes the MoE-conditioned material model.

While FiLM modulates the layers of a single network continuously, MoE is confined to the convex hull of $N_{\mathrm{m}}$ fixed potentials.
Both architectures satisfy (R3) for arbitrary values of the parameters that read the conditions, i.e., of the affine maps of FiLM and of the gate of MoE.
These parameters therefore remain unconstrained, and the only constraint during training is the projection of the weights $\mathbf{W}_\ell$, $\mathbf{S}_\ell$, $\mathbf{W}_{\mathrm{o}}$, and $\mathbf{S}_{\mathrm{o}}$, of the single network for FiLM and of every expert for MoE, onto $\Theta$.

\section{Results}
\label{sec:results}

We now examine whether a single conditioned neural material model, discovered from the grip forces of a single protocol, can describe a whole family of agarose gels, and whether it can be inverted for the composition.
We proceed in five steps.
\cref{sec:res_experiments} presents the experimental data and the boundary value problem of the clamped strip.
\cref{sec:res_discovery} discovers the material model from the incremental amplitude protocol of all six contents, once with FiLM and once with MoE conditioning.
\cref{sec:res_test} tests both models on the cyclic protocol, which never entered the training.
\cref{sec:res_stiffness} analyzes the discovered material at a material point, in terms of its instantaneous and relaxed stiffness and its relaxation times.
Finally, \cref{sec:res_design} inverts the models for the agarose content of a gel they have not seen.
Throughout this section, the dual dissipation potential follows from \cref{eq:dual_potential}. The variant that is convex in the driving force is treated in \cref{app:variant_sigma}.
All settings are collected in \cref{tab:settings} in \cref{app:settings}, and both conditionings share all of them except the architecture of \cref{sec:networks}.
We quantify the agreement of model and experiment by the coefficient of determination $R^2$ and by the root-mean-square error of the grip force relative to the peak force of the measured curve.
Both omit the first, unloaded time step.
Code and hardware are listed in \cref{tab:settings}, and all wall-clock times refer to this hardware.

\subsection{Experimental data and boundary value problem}
\label{sec:res_experiments}

\begin{figure}[tbp]
    \centering
    \begin{subfigure}{\textwidth}
        \centering
        \includegraphics[width=0.8\textwidth]{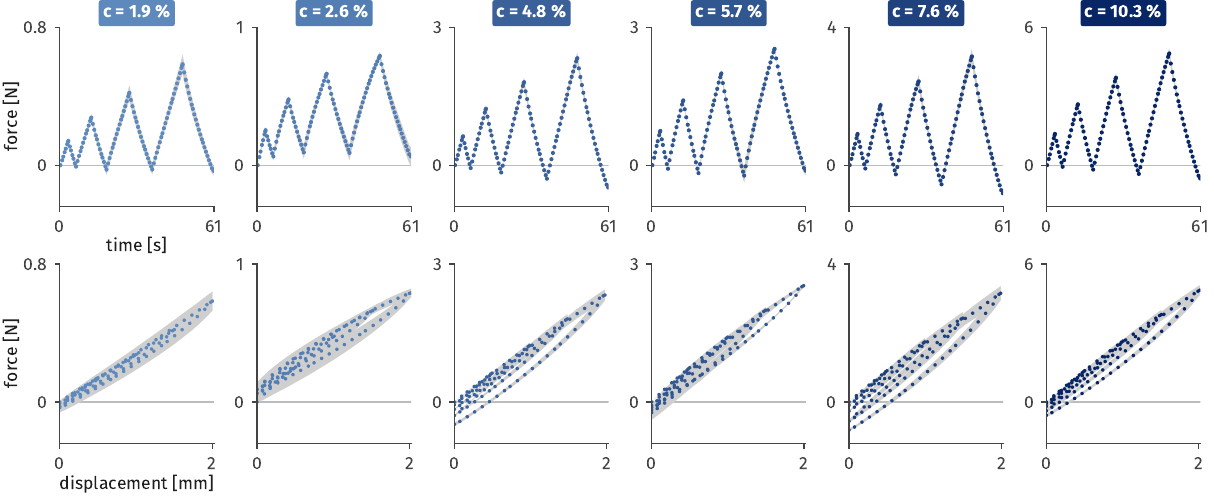}
        \caption{Incremental amplitude protocol (training)}
        \label{fig:res_data_incramp}
    \end{subfigure}\\[6pt]
    \begin{subfigure}{\textwidth}
        \centering
        \includegraphics[width=0.8\textwidth]{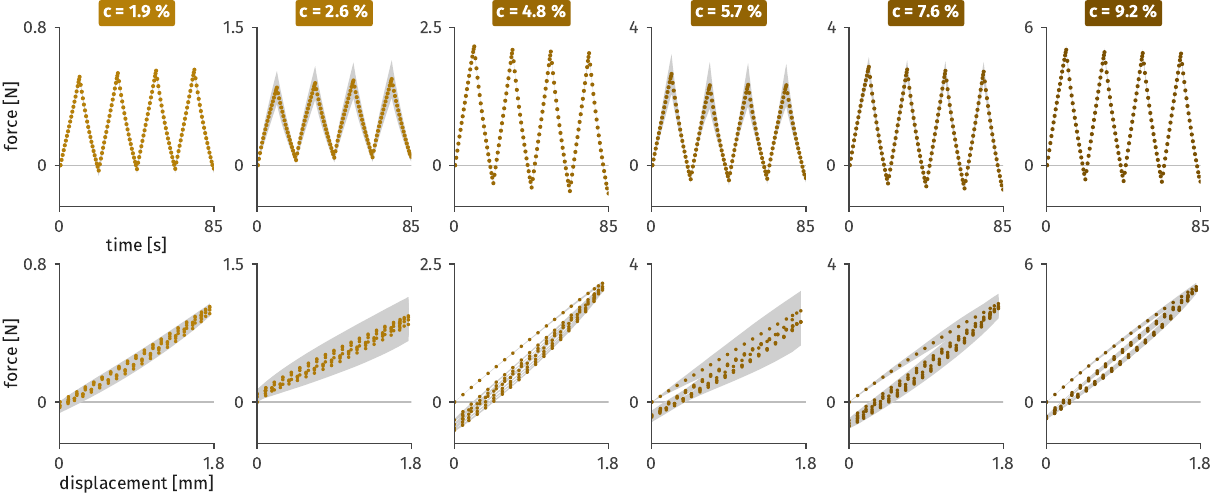}
        \caption{Cyclic protocol (test)}
        \label{fig:res_data_cyclic}
    \end{subfigure}
    \caption{\textbf{Experiments, measured grip force of the agarose strips.} Force over time (upper rows) and over grip displacement (lower rows), mean of the three specimens per content (points) with one standard deviation (grey band), mapped onto the nominal specimen. The colors darken with the agarose content. (a) Under incremental amplitudes of 0.5, 1.0, 1.5, and \SI{2.0}{mm}, the peak force grows from \SI{0.585}{N} at $c = \SI{1.9}{\%}$ to \SI{4.86}{N} at $c = \SI{10.3}{\%}$. For $c \geq \SI{4.8}{\%}$, the strips are compressed at the end of every unloading, by up to \SI{-0.81}{N}. (b) Under four cycles to \SI{1.75}{mm}, the peak force of the stiffer gels decreases from cycle to cycle. The wide bands at $c = \SI{2.6}{\%}$ and $\SI{5.7}{\%}$ stem from one specimen each that is about $1.5$ times stiffer than the other two on the nominal specimen, and the gel with $c = \SI{9.2}{\%}$ is stiffer than the gel with $c = \SI{10.3}{\%}$ in (a).}
    \label{fig:res_data}
\end{figure}

\paragraph{Measured responses.}
\cref{fig:res_data} shows the mean grip force of the three specimens per content for both protocols, together with one standard deviation.
For the incremental amplitude protocol, the peak force at the largest amplitude of \SI{2}{mm} increases from \SI{0.585}{N} at $c = \SI{1.9}{\%}$ to \SI{4.86}{N} at $c = \SI{10.3}{\%}$, i.e., by a factor of $8.3$ over the range of contents.
At the largest amplitude, the standard deviation across the three specimens lies between \SI{1.4}{\%} and \SI{9.5}{\%} of the peak force.
All contents dissipate energy, and the loop area of the last cycle grows from \SI{0.089}{N\,mm} at $c = \SI{1.9}{\%}$ to \SI{1.12}{N\,mm} at $c = \SI{10.3}{\%}$, i.e., between \SI{16}{\%} and \SI{34}{\%} of the work of the last loading, without a monotonic trend in the content.
For $c \geq \SI{4.8}{\%}$, the force becomes compressive before the grip returns to its initial position, and reaches between \SI{-0.12}{N} and \SI{-0.81}{N} at the end of the protocol.
For $c \leq \SI{2.6}{\%}$, it remains close to zero.
The cyclic protocol shows the same trends.
Three of its contents, however, stand out.
At $c = \SI{2.6}{\%}$, one of the three specimens reaches a peak force of \SI{1.22}{N} on the nominal specimen, compared with \SI{0.75}{N} and \SI{0.84}{N} of the other two, which widens the band of the mean.
A similar outlier occurs at $c = \SI{5.7}{\%}$, with \SI{3.44}{N} against \SI{2.10}{N} and \SI{2.39}{N}.
At $c = \SI{9.2}{\%}$, the gel is stiffer than the gel with $c = \SI{10.3}{\%}$ of the incremental amplitude protocol. At a grip displacement of \SI{1.75}{mm}, it reaches \SI{4.85}{N} in the fourth cycle, whereas the gel with $c = \SI{10.3}{\%}$ reaches \SI{4.29}{N} in its fourth loading.
Both gels stem from separate preparations, cf.\ \cref{sec:experimental_setup}.

\begin{figure}[tbp]
    \centering
    \edef\SetupHeight{\the\dimexpr0.5\textwidth\relax}%
    \begin{subfigure}[b]{0.5\textwidth}
        \centering
        \parbox[c][\SetupHeight][c]{\linewidth}{\centering\includegraphics[width=0.9\linewidth]{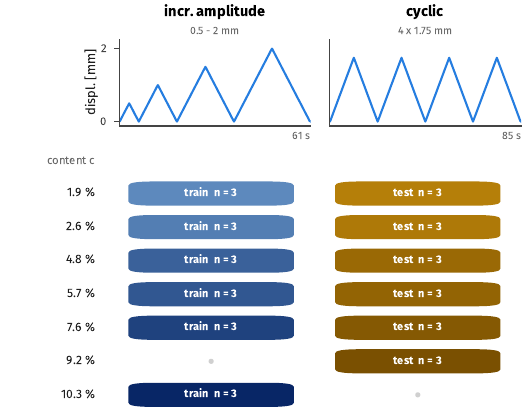}}
        \caption{Protocols and use of the data}
        \label{fig:res_setup_protocols}
    \end{subfigure}\hspace{0.04\textwidth}%
    \begin{subfigure}[b]{0.3\textwidth}
        \centering
        \includegraphics[height=\SetupHeight]{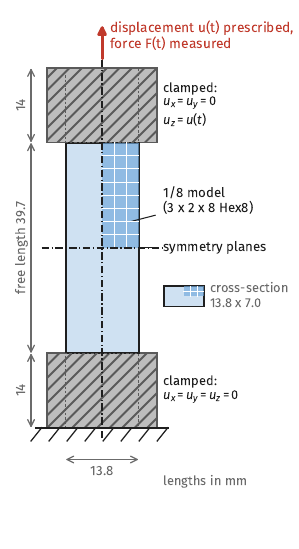}
        \caption{Boundary value problem}
        \label{fig:res_setup_bvp}
    \end{subfigure}
    \caption{\textbf{Setup of the discovery.} (a) Prescribed grip displacement of the incremental amplitude protocol (left, \SI{61}{s}) and of the cyclic protocol (right, \SI{85}{s}), both at \SI{10}{mm/min}, and the use of the three specimens of every content. All six contents of the incremental amplitude protocol enter the training (blue), whereas all six contents of the cyclic protocol serve as test data only (brown). The gel with $c = \SI{9.2}{\%}$ is tested in the cyclic protocol only, the gel with $c = \SI{10.3}{\%}$ in the incremental amplitude protocol only. (b) Nominal strip with free length \SI{39.7}{mm}, cross-section $\SI{13.8}{mm} \times \SI{7.0}{mm}$, and clamped lengths of \SI{14}{mm}. The upper clamp prescribes the axial displacement $u(t)$. The eighth model, which consists of $3 \times 2 \times 8$ trilinear hexahedral elements, prescribes $u(t)/2$ on its clamped face and $u_z = 0$ on the mid-plane, and the measured force $F(t)$ is compared with four times the axial reaction on its clamped face.}
    \label{fig:res_setup}
\end{figure}

\begin{figure}[tbp]
    \centering
    \begin{subfigure}[b]{\textwidth}
        \centering
        \includegraphics[height=6cm]{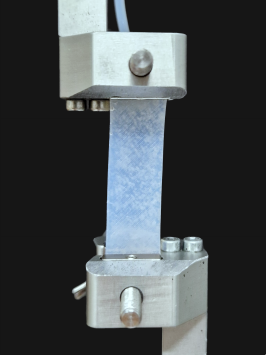}
        \caption{Experiment}
        \label{fig:res_loaded_exp}
    \end{subfigure}\\[2ex]
    \begin{subfigure}[b]{\textwidth}
        \centering
        \includegraphics[width=0.85\textwidth]{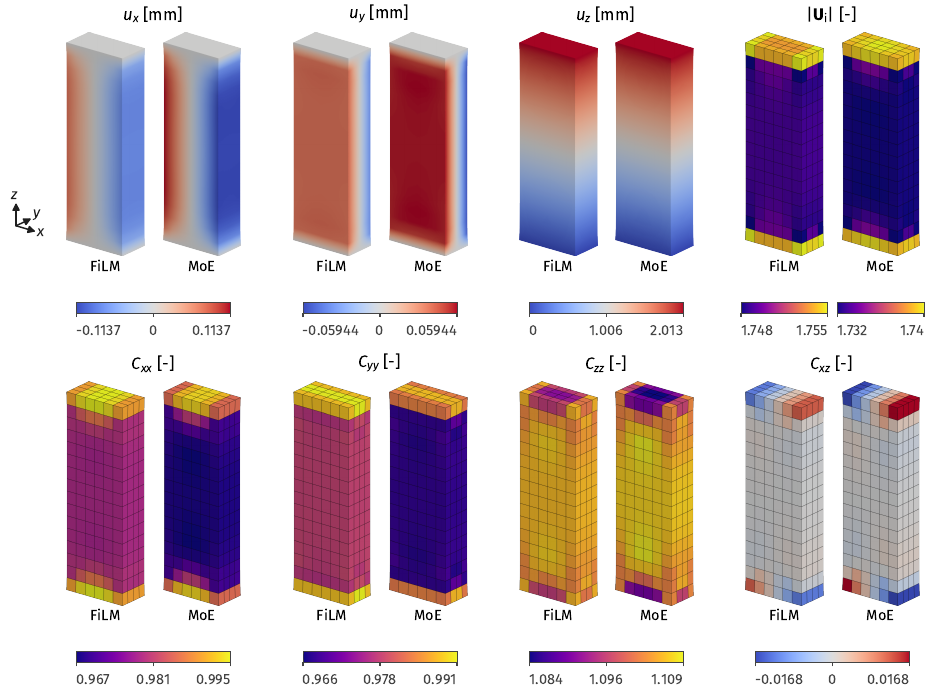}
        \caption{Finite element model}
        \label{fig:res_loaded_fem}
    \end{subfigure}
    \caption{\textbf{Experiment and model under load.} (a) Clamped specimen with $c = \SI{10.3}{\%}$ in the testing machine at a grip displacement of \SI{1.5}{mm}. (b) Finite element models discovered with FiLM and MoE for $c = \SI{10.3}{\%}$ at the peak of the incremental amplitude protocol, i.e., at a grip displacement of \SI{2.01}{mm} after \SI{48.7}{s}, mirrored from the simulated eighth to the full free length and shown in the deformed configuration without magnification. At this instant, both models give a grip force of \SI{4.75}{N}, compared with the measured \SI{4.86}{N}. From left to right, the upper row shows the lateral displacements $u_x$ across the width and $u_y$ across the thickness and the axial displacement $u_z$, each with a common color range for both models, and the norm of the inelastic stretch $\|\bm{U}_{\mathrm{i}}\|$, with a separate color range per model. The lower row shows the components $C_{xx}$, $C_{yy}$, $C_{zz}$, and $C_{xz}$ of the right Cauchy--Green tensor $\bm{C} = \bm{F}^T\bm{F}$ per element, with a common color range for both models; in the reference configuration, $\bm{C} = \bm{I}$. Each element is colored by the norm of the mean of $\bm{U}_{\mathrm{i}}$ over its eight Gauss points, which equals $\sqrt{3} \approx 1.732$ in the reference configuration. Since the clamped faces are fixed laterally, the strip contracts only away from the clamps, by up to \SI{0.076}{mm} (FiLM) and \SI{0.114}{mm} (MoE) at each edge of the width. The inelastic stretch is largest in the rows of elements next to the clamps and nearly uniform in between. It ranges from 1.748 to 1.755 for FiLM and from 1.732 to 1.740 for MoE. The shear component $C_{xz}$ is confined to the rows next to the clamps.}
    \label{fig:res_loaded}
\end{figure}

\paragraph{Boundary value problem.}
\cref{fig:res_setup} summarizes how the data enter the discovery, and \cref{fig:res_loaded} compares a clamped specimen under load with the deformed finite element model.
Since the clamped faces are fixed in the lateral directions, the model contracts laterally only away from the clamps, by at most \SI{0.076}{mm} (FiLM) and \SI{0.114}{mm} (MoE) at each edge of the strip, i.e., by \SI{1.1}{\%} and \SI{1.7}{\%} of the half-width, at the peak of the training protocol for $c = \SI{10.3}{\%}$ (\cref{fig:res_loaded}(b)).
Both models reach nearly the same grip force at this instant, whereas their lateral contraction differs by about \SI{50}{\%}.
This is consistent with the observation that the grip force constrains the lateral response only through the clamps (\cref{sec:res_stiffness}).
Such a contraction is too small to be seen in the photograph (\cref{fig:res_loaded}(a)).
The finite element simulation confirms that the deformation remains nearly homogeneous over most of the free length.
In the middle half of the strip, the axial component $C_{zz}$ of the right Cauchy--Green tensor varies only between $1.104$ and $1.106$ for FiLM, and the shear component $|C_{xz}|$ stays below $0.0012$ in both models, whereas it reaches $0.0122$ (FiLM) and $0.0168$ (MoE) in the rows of elements next to the clamps.
The heterogeneity caused by the clamps thus decays over the first rows of elements, and the remainder of the strip experiences a close-to-uniform state of deformation.
Even there, however, the grip force does not determine the deformation completely.
At nearly the same grip force and a mean axial component of $C_{zz} = 1.105$ (FiLM) and $1.107$ (MoE), the lateral component $C_{xx}$ in the middle half is $0.978$ for FiLM and $0.967$ for MoE, i.e., the strip contracts laterally by \SI{1.1}{\%} and \SI{1.6}{\%}.
Unless the lateral strain is measured, e.g., by digital image correlation, or the material is assumed to be incompressible, a calibration at the material point would have to find the lateral stretch from the condition of vanishing lateral stress with the model itself, i.e., by solving a nonlinear boundary value problem.
FEMU solves this problem as part of the discovery and accounts for the clamps as well.
We simulate the experiment on the nominal strip of \cref{sec:experimental_setup}, with a free length of \SI{39.7}{mm} and a cross-section of $\SI{13.8}{mm} \times \SI{7.0}{mm}$.
Exploiting three planes of symmetry, we discretize one eighth of it by $3 \times 2 \times 8$ trilinear hexahedral elements.
The clamped face of the eighth is fixed in the lateral directions and follows half the recorded grip displacement, while the mid-plane carries the symmetry condition $u_z = 0$.
The grip force of the model is four times the axial reaction force on the clamped face of the eighth.
We use the incremental amplitude protocol of all six contents for the discovery and the cyclic protocol for the test.

\subsection{Discovery with FiLM and MoE conditioning}
\label{sec:res_discovery}

The two conditionings of \cref{sec:networks} lead to two different families of potentials over the content.
FiLM modulates every layer of a single network continuously, whereas MoE blends three fixed experts.
This raises two questions: Do both conditionings reproduce the training data of all six contents with one set of network parameters, and do they arrive at the same material?
In the following, we first describe the training, then compare the discovered responses with the training data.
The material itself is analyzed in \cref{sec:res_stiffness}.

\paragraph{Loss and hyperparameters.}
We discover the material exclusively from the grip force, with the loss \cref{eq:loss_discovery}.
Each content enters with its own peak force, $\bar{f}_k$ between \SI{0.585}{N} at $c = \SI{1.9}{\%}$ and \SI{4.86}{N} at $c = \SI{10.3}{\%}$, such that the softest gel counts as much as the stiffest.
Both potentials use two hidden layers of four neurons each, and MoE uses three experts per potential.
We train with Adam \citep{kingma2015} at a learning rate of $0.03$ in two stages of 100 epochs each.
In the first stage, only the energetic potential is trained, while the dual dissipation potential keeps its initial form with the constant scaling of \cref{eq:scaling}, which yields $\zeta = 819$ for FiLM and $\zeta = 501$ for MoE.
The stiffness is thus fitted first, before the optimizer can lower the error by reducing the inelastic flow, which also stiffens the response.
In the second stage, all parameters are free.
We prescribe the grip displacement in increments of \SI{0.2}{mm} in the first and of \SI{0.1}{mm} in the second stage, which yields 62 and 112 time steps per content.
In preliminary runs with increments of \SI{0.2}{mm} throughout, the global Newton--Raphson scheme failed to converge at the load peaks once the inelastic flow was trained, which the finer increments together with a halved last step onto each load peak avoid.
In the present runs, no epoch had to be repeated, and every finite element solve converged.
All remaining settings are listed in \cref{tab:settings}.

\begin{figure}[tbp]
    \centering
    \begin{subfigure}{\textwidth}
        \centering
        \includegraphics[width=0.8\textwidth]{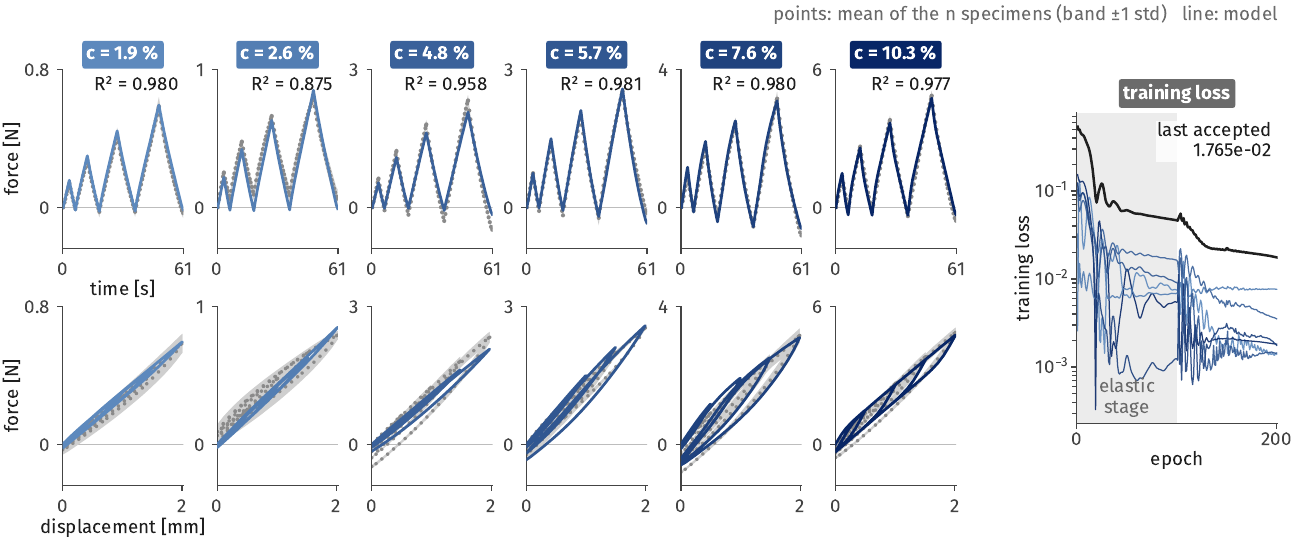}
        \caption{FiLM}
        \label{fig:res_fit_film}
    \end{subfigure}\\[6pt]
    \begin{subfigure}{\textwidth}
        \centering
        \includegraphics[width=0.8\textwidth]{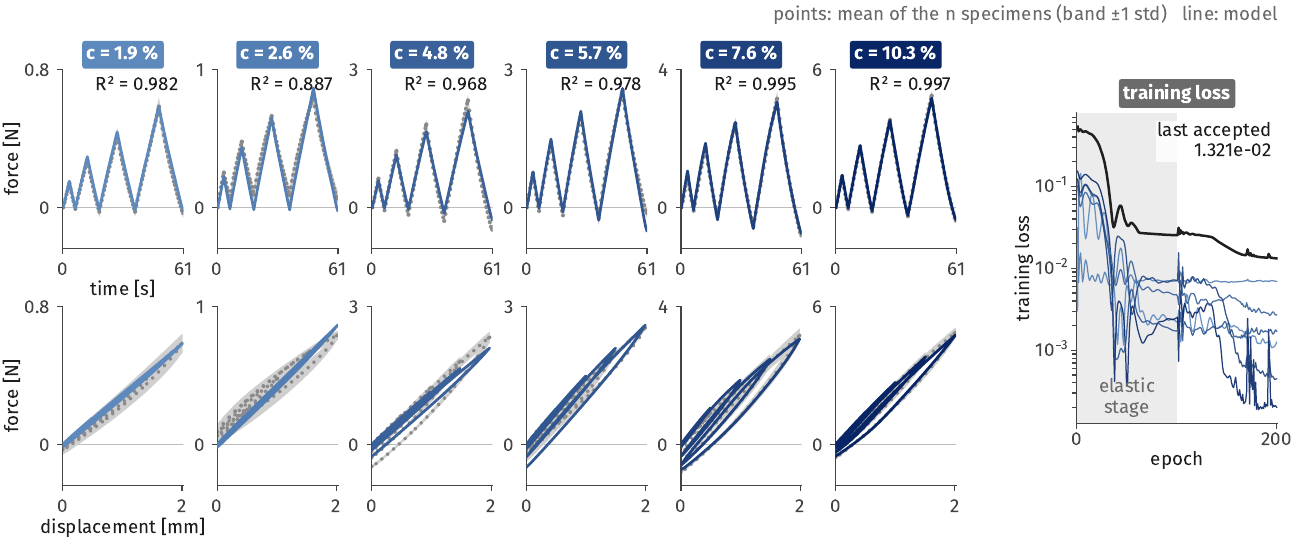}
        \caption{MoE}
        \label{fig:res_fit_moe}
    \end{subfigure}
    \caption{\textbf{Discovery, one model for all six contents on the incremental amplitude protocol.} Measured grip force (grey points, mean of three specimens, band of one standard deviation) and response of the discovered model (lines) over time (upper rows) and over grip displacement (lower rows). The right column shows the training loss, total (black) and per content (thin), with the first stage, in which only the energetic potential is trained, shaded. (a) FiLM reaches $R^2$ between $0.958$ and $0.981$ for all contents but $c = \SI{2.6}{\%}$ ($R^2 = 0.875$), and its loops are too wide at $c = \SI{7.6}{\%}$ and $\SI{10.3}{\%}$. At $c = \SI{10.3}{\%}$, every reversal starts with a stiff segment, followed by a branch of nearly constant tangent, as in linear kinematic hardening. The loss decreases from $0.538$ to $1.76 \cdot 10^{-2}$. (b) MoE reaches $R^2$ between $0.968$ and $0.997$ for all contents but $c = \SI{2.6}{\%}$ ($R^2 = 0.887$) and a final loss of $1.32 \cdot 10^{-2}$. Releasing the dual dissipation potential after epoch 100 lowers the loss by \SI{62}{\%} for FiLM and by \SI{48}{\%} for MoE.}
    \label{fig:res_fit}
\end{figure}

\paragraph{Training history.}
The training curves are the right-most panels of \cref{fig:res_fit}.
In the first stage, the loss decreases from $0.538$ to $4.66 \cdot 10^{-2}$ for FiLM and from $0.536$ to $2.53 \cdot 10^{-2}$ for MoE.
Once the dual dissipation potential is released, it drops further, to $1.76 \cdot 10^{-2}$ for FiLM and $1.32 \cdot 10^{-2}$ for MoE after 200 epochs.
In both cases, the content $c = \SI{2.6}{\%}$ contributes the largest share of the final loss, $7.7 \cdot 10^{-3}$ for FiLM and $6.9 \cdot 10^{-3}$ for MoE.
The 200 epochs took \SI{3.60}{h} for FiLM and \SI{3.22}{h} for MoE in total.
The median epoch took \SI{30}{s} and \SI{40}{s} in the first stage and \SI{98}{s} and \SI{70}{s} in the second stage, respectively.

\paragraph{Discovered response.}
Both models reproduce the incremental amplitude protocol of all six contents, see \cref{fig:res_fit}.
For FiLM, the coefficient of determination lies between $0.958$ and $0.981$ for five of the six contents, and the root-mean-square error between \SI{3.7}{\%} and \SI{5.9}{\%} of the respective peak force.
For MoE, the corresponding ranges are $0.968$ to $0.997$ and \SIrange{1.4}{5.2}{\%}.
At $c = \SI{2.6}{\%}$, both models fit worse, with $R^2 = 0.875$ and $0.887$ and a relative error of \SI{8.8}{\%} and \SI{8.3}{\%}.
The largest differences between both conditionings occur at the two stiffest contents.
At $c = \SI{7.6}{\%}$ and $c = \SI{10.3}{\%}$, MoE reaches $R^2 = 0.995$ and $0.997$, compared with $0.980$ and $0.977$ for FiLM.
Over all six contents, the mean coefficient of determination is $0.959$ for FiLM and $0.968$ for MoE.
In the force--displacement plane, FiLM yields loops that are too wide at the two stiffest contents, with a loop area of \SI{1.22}{N\,mm} at $c = \SI{7.6}{\%}$ in the last cycle, compared with \SI{0.92}{N\,mm} measured and \SI{1.00}{N\,mm} for MoE.
For $c \leq \SI{2.6}{\%}$, both models dissipate less than measured, e.g., \SI{0.06}{N\,mm} (FiLM) and \SI{0.04}{N\,mm} (MoE) against \SI{0.09}{N\,mm} at $c = \SI{1.9}{\%}$.
The gates of MoE vary smoothly with the content.
For the energetic potential, the second expert carries a weight of $0.89$ at $c = \SI{1.9}{\%}$, whereas the first and the third expert share the weight at $c = \SI{10.3}{\%}$ ($0.46$ and $0.50$).
For the dual dissipation potential, the third expert carries a weight of at least $0.93$ for $c \leq \SI{5.7}{\%}$ and the first expert a weight of $0.99$ at $c = \SI{10.3}{\%}$.

At $c = \SI{10.3}{\%}$, the loops of FiLM resemble those of linear kinematic hardening in plasticity \citep{simo1998} (\cref{fig:res_fit}(a)).
After every reversal of the grip, the response is first stiff and then follows a branch of nearly constant slope, and every unloading ends at about the same compressive force of \SI{-0.33}{N}, whereas the measured force at this point grows with the amplitude.
The model, however, cannot represent kinematic hardening, since it has no elastic domain and is rate-dependent by construction (\cref{sec:neural_inelasticity}).
We attribute the resemblance to the deviatoric fluidity of the discovered dual dissipation potential, i.e., the sensitivity of the inelastic stretching to the driving force, \cref{eq:fluidity}, which vanishes for a vanishing driving force, but yields a deviatoric relaxation time of only \SI{86}{ms} at the edge of the data (\cref{tab:res_moduli}).
After a reversal, the driving force is small, the flow is slow, and the strip responds almost elastically.
Once the driving force has grown, the flow becomes fast enough to limit it, much like a yield stress, while the invariants of the total deformation in \cref{eq:energy_inputs} act like the back stress of kinematic hardening.

In summary, both conditionings describe all six gels with one set of network parameters, with mean coefficients of determination of $0.959$ (FiLM) and $0.968$ (MoE).
In the next step, we examine whether this agreement persists for a load path the models have not seen.

\subsection{Test on the cyclic protocol}
\label{sec:res_test}

The cyclic protocol differs from the training protocol in its amplitude and in its history.
It repeats the same amplitude of \SI{1.75}{mm} four times, which probes whether the discovered models capture the evolution from cycle to cycle.
We evaluate both models without any refit, at the same contents as in the experiments.
For $c \le \SI{7.6}{\%}$, these are contents of the training, whereas $c = \SI{9.2}{\%}$ is a new content between the two stiffest training gels.

\begin{figure}[tbp]
    \centering
    \begin{subfigure}{\textwidth}
        \centering
        \includegraphics[width=0.8\textwidth]{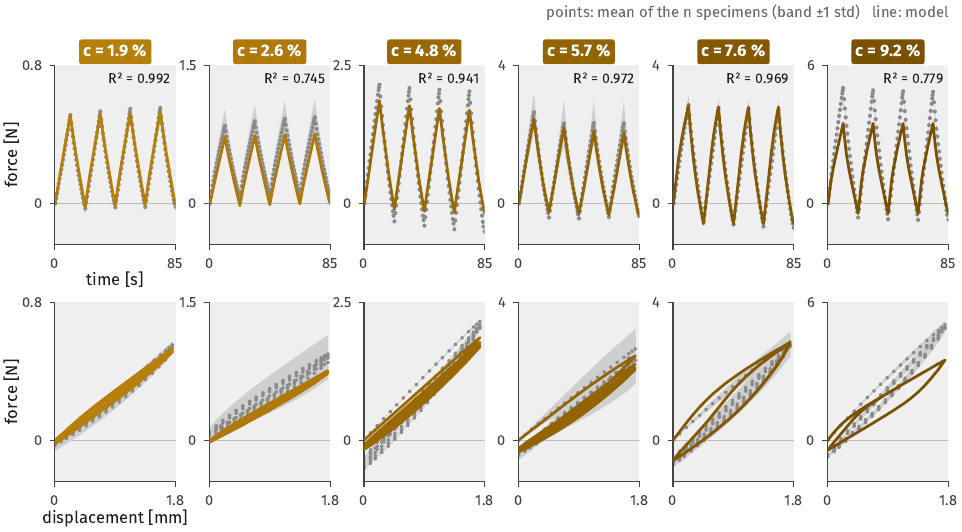}
        \caption{FiLM}
        \label{fig:res_test_film}
    \end{subfigure}\\[6pt]
    \begin{subfigure}{\textwidth}
        \centering
        \includegraphics[width=0.8\textwidth]{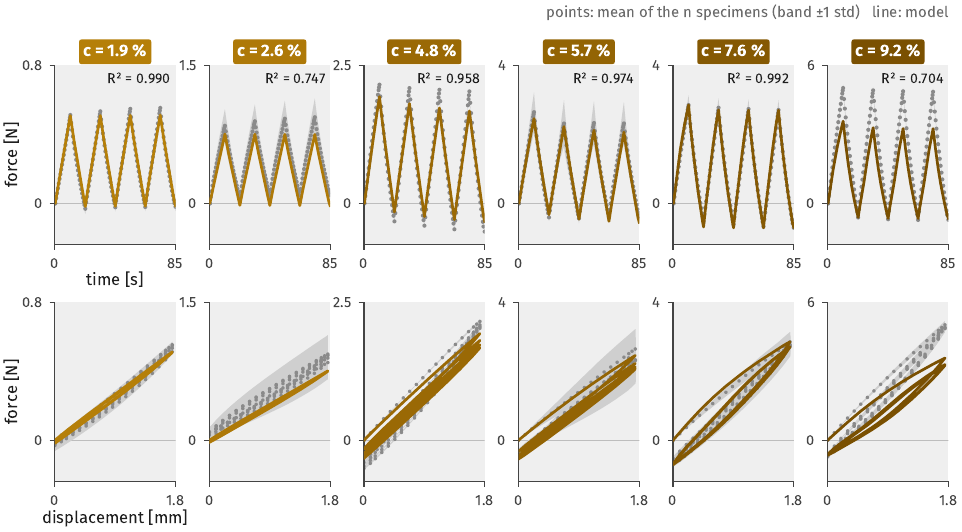}
        \caption{MoE}
        \label{fig:res_test_moe}
    \end{subfigure}
    \caption{\textbf{Test, prediction of the cyclic protocol without refit.} Measured grip force (grey points, mean of three specimens, band of one standard deviation) and prediction of the discovered model (lines) over time (upper rows) and over grip displacement (lower rows). The shaded background marks data that never entered the training. (a) FiLM predicts the contents $1.9$, $4.8$, $5.7$, and \SI{7.6}{\%} with $R^2$ between $0.941$ and $0.992$. (b) MoE reaches $R^2$ between $0.958$ and $0.992$ for the same contents. In both models, the prediction is weaker at $c = \SI{2.6}{\%}$ ($R^2 = 0.745$ and $0.747$), where one specimen is about $1.5$ times stiffer than the other two, and at $c = \SI{9.2}{\%}$ ($R^2 = 0.779$ and $0.704$), where the measured gel is stiffer than the training gel with $c = \SI{10.3}{\%}$. There, the predicted peak force of \SI{3.5}{N} lies about \SI{30}{\%} below the measured one.}
    \label{fig:res_test}
\end{figure}

\paragraph{Predicted response.}
\cref{fig:res_test} compares the predictions with the measurements.
For $c \in \{1.9, 4.8, 5.7, 7.6\}\,\%$, FiLM predicts the cyclic response with $R^2$ between $0.941$ and $0.992$ and a root-mean-square error between \SI{2.8}{\%} and \SI{8.4}{\%} of the peak force.
MoE reaches $R^2$ between $0.958$ and $0.992$ and relative errors between \SI{3.0}{\%} and \SI{7.0}{\%}.
These values are close to those of the training, see \cref{sec:res_discovery}.
The predictions deteriorate at the two contents whose cyclic data deviate from the incremental amplitude data, see \cref{sec:res_experiments}.
At $c = \SI{2.6}{\%}$, both models predict a peak force of about \SI{0.75}{N}, within the band of the measurements but below its mean of \SI{0.84}{N} to \SI{0.94}{N}, with $R^2 = 0.745$ (FiLM) and $0.747$ (MoE).
At $c = \SI{9.2}{\%}$, the measured peak force reaches \SI{5.01}{N} in the first cycle, whereas FiLM predicts \SI{3.48}{N} and MoE between \SI{3.25}{N} and \SI{3.57}{N}, with $R^2 = 0.779$ and $0.704$.
Both predictions lie between the responses of the same model at the two adjacent training contents on this path, $c = \SI{7.6}{\%}$ and $\SI{10.3}{\%}$ (first cycle: FiLM \SI{2.84}{N} and \SI{4.19}{N}, MoE \SI{2.86}{N} and \SI{4.45}{N}), as the model interpolates the content.
Over all six contents, the mean coefficient of determination is $0.900$ for FiLM and $0.894$ for MoE, and $0.968$ and $0.979$ without $c = \SI{2.6}{\%}$ and $\SI{9.2}{\%}$.

\paragraph{Evolution from cycle to cycle.}
More informative than the agreement of the curves, however, is the evolution of the peak force over the four cycles, which the training protocol does not contain, since it never repeats an amplitude.
For $c \geq \SI{4.8}{\%}$, the measured peak force decreases from the first to the fourth cycle by \SIrange{3}{12}{\%}.
Both models reproduce this softening at $c = \SI{4.8}{\%}$ and $\SI{5.7}{\%}$, with decreases of \SI{9}{\%} and \SI{16}{\%} (FiLM) and \SI{13}{\%} and \SI{16}{\%} (MoE), against \SI{6}{\%} and \SI{12}{\%} measured.
At $c = \SI{7.6}{\%}$, MoE predicts a decrease of \SI{5}{\%}, as measured, whereas FiLM predicts only \SI{1}{\%}, and at $c = \SI{9.2}{\%}$, FiLM predicts constant peaks.
For $c \leq \SI{2.6}{\%}$, the measured peak force increases by \SI{8}{\%} and \SI{11}{\%}, which FiLM reproduces only partly (\SI{4}{\%}) and MoE not at all.

In summary, the models predict the cyclic protocol with an accuracy close to that of the training, wherever the cyclic and the incremental amplitude data of a content agree.
While both conditionings perform similarly on the force, the next section shows that they describe the gels by different materials.

\subsection{Discovered stiffness and relaxation times}
\label{sec:res_stiffness}

The force at the grip integrates the response of the entire strip and does not reveal which material produced it.
We therefore evaluate the two discovered potentials at a single material point.
This raises two questions: How do the stiffness and the relaxation times of the gels depend on the agarose content, and how do they change with the deformation?
In the following, we first introduce a parameterization of the deformation, then the stiffness measures and the relaxation times, before we report their values in the stress-free state and over the deformation.

\paragraph{Coaxial states and Hencky strains.}
The potentials depend on the tensors $\bm{C}$ and $\bm{C}_{\mathrm{i}}$, i.e., on twelve independent components.
To display them over the deformation, we restrict ourselves to coaxial states, in which $\bm{U}$ and $\bm{U}_{\mathrm{i}}$ share their principal directions.
This is a special case.
It covers a deformation with fixed principal directions that starts from $\bm{U}_{\mathrm{i}} = \bm{I}$, since the isotropic potentials then yield a coaxial driving force and, by \cref{eq:evolution}, a coaxial inelastic stretching, but it excludes rotating principal directions.
The same restriction underlies the principal-axes formulations of finite viscoelasticity \citep{reese1998}.
In coaxial states, we describe both stretches by Hencky strains \citep{hencky1928,neff2016},
\begin{equation}
\bm{\varepsilon} := \ln\bm{U}, \qquad \bm{\varepsilon}_{\mathrm{i}} := \ln\bm{U}_{\mathrm{i}}, \qquad
\text{i.e.,} \qquad \bm{C} = \exp(2\bm{\varepsilon}), \qquad \bm{C}_{\mathrm{i}} = \exp(2\bm{\varepsilon}_{\mathrm{i}}),
\label{eq:hencky_def}
\end{equation}
where $\ln$ and $\exp$ denote the tensor logarithm and the tensor exponential, which act on the eigenvalues.
The potentials are thus evaluated at the tensors to which the tensor exponential maps the Hencky strains.
We span the tensors that are coaxial with $\bm{\varepsilon}$ by three orthonormal tensors,
\begin{equation}
\bm{N}_{\mathrm{n}} := \frac{\bm{I}}{\sqrt{3}}, \qquad
\bm{N}_{\mathrm{r}} := \cos\omega\, \bm{N}_1 + \sin\omega\, \bm{N}_2, \qquad
\bm{N}_\omega := -\sin\omega\, \bm{N}_1 + \cos\omega\, \bm{N}_2,
\label{eq:hencky}
\end{equation}
where $\bm{N}_1 := [2\, \bm{e}_1 \otimes \bm{e}_1 - \bm{e}_2 \otimes \bm{e}_2 - \bm{e}_3 \otimes \bm{e}_3]/\sqrt{6}$ and $\bm{N}_2 := [\bm{e}_2 \otimes \bm{e}_2 - \bm{e}_3 \otimes \bm{e}_3]/\sqrt{2}$ are built from the common principal directions $\bm{e}_k$, and $\omega$ denotes the Lode angle of $\operatorname{dev}\bm{\varepsilon}$.
Since $\bm{N}_{\mathrm{r}} = \operatorname{dev}\bm{\varepsilon}/\|\operatorname{dev}\bm{\varepsilon}\|$ by construction, the total strain has no component along $\bm{N}_\omega$,
\begin{equation}
\bm{\varepsilon} = \frac{\ln J}{\sqrt{3}}\, \bm{N}_{\mathrm{n}} + \|\operatorname{dev}\bm{\varepsilon}\|\, \bm{N}_{\mathrm{r}},
\label{eq:hencky_decomp}
\end{equation}
and $\bm{N}_\omega$ completes the basis for increments, which may change the Lode angle.
Hence, an increment along $\bm{N}_{\mathrm{n}}$ changes the volume, an increment along $\bm{N}_{\mathrm{r}}$ increases the current mode of deformation proportionally, and an increment along $\bm{N}_\omega$ changes the mode at constant magnitude, e.g., from uniaxial tension towards pure shear.
Since $\operatorname{tr}\ln\bm{U} = \ln\det\bm{U} = \ln J$, the Hencky strains split the deformation additively and exactly into a volumetric and an isochoric part \citep{neff2016}.
Consequently, the plane $\ln J = 0$ contains exactly the isochoric deformations.
In analogy to the $\pi$-plane of the principal stress space in plasticity \citep{desouzaneto2008}, we refer to it as the $\pi$-plane of the strains, with the magnitude $\|\operatorname{dev}\bm{\varepsilon}\|$ as radius and the Lode angle as polar angle.
In this plane, uniaxial tension lies at $\omega = 0^\circ$, pure shear at $30^\circ$, and uniaxial compression at $60^\circ$.
The meridian section through uniaxial tension and compression adds the volume change $\ln J$.
A uniaxial stretch $\lambda$ with lateral contraction $\lambda^{-\nu}$ has the principal Hencky strains $\ln\lambda$ and twice $-\nu\ln\lambda$ and thus maps onto a straight line in this section,
\begin{equation}
\ln J = [1 - 2\nu] \ln\lambda, \qquad
\|\operatorname{dev}\bm{\varepsilon}\| = \sqrt{\tfrac{2}{3}}\, [1 + \nu] \ln\lambda.
\label{eq:uniaxial_path}
\end{equation}
At the peak stretch of the training data, $\lambda = 1.051$, and with the discovered $\nu \approx 0.29$, this line ends at $\|\operatorname{dev}\bm{\varepsilon}\| = 0.052$ and $\ln J = 0.021$, which marks the edge of the data in the following figures.

\paragraph{Stresses and their increments.}
In coaxial states, the energetic potential is a function $\psi(\bm{\varepsilon}, \bm{\varepsilon}_{\mathrm{i}})$ of both Hencky strains.
Its derivatives define two stresses,
\begin{equation}
\bm{\tau} = \frac{\partial \psi}{\partial \bm{\varepsilon}}, \qquad
\bm{\Sigma} = -\frac{\partial \psi}{\partial \bm{\varepsilon}_{\mathrm{i}}},
\label{eq:coaxial_stresses}
\end{equation}
where $\bm{\tau}$ denotes the Kirchhoff stress, whose principal values are the derivatives of the energy with respect to the logarithmic principal stretches \citep{ogden1997}, and $\bm{\Sigma}$ the driving force of \cref{eq:driving_force}.
The latter agrees with \cref{eq:driving_force}, since $\partial\psi/\partial\bm{\varepsilon}_{\mathrm{i}} = 2\, \bm{U}_{\mathrm{i}}\, [\partial\psi/\partial\bm{C}_{\mathrm{i}}]\, \bm{U}_{\mathrm{i}}$ holds whenever $\partial\psi/\partial\bm{C}_{\mathrm{i}}$ commutes with $\bm{C}_{\mathrm{i}}$, which is the case for coaxial $\bm{C}$ and $\bm{C}_{\mathrm{i}}$.\footnote{With $\bm{A} := \partial\psi/\partial\bm{C}_{\mathrm{i}}$, $\bm{C}_{\mathrm{i}} = \exp(2\bm{\varepsilon}_{\mathrm{i}})$, and the derivative of the exponential map, $\mathrm{D}\exp(\bm{X})[\bm{Y}] = \int_0^1 \exp(\xi\bm{X})\, \bm{Y} \exp([1-\xi]\bm{X})\, \mathrm{d}\xi$ \citep{higham2008}, the cyclic property of the trace yields $\delta\psi = 2 \int_0^1 \exp(2[1-\xi]\bm{\varepsilon}_{\mathrm{i}})\, \bm{A} \exp(2\xi\bm{\varepsilon}_{\mathrm{i}})\, \mathrm{d}\xi : \delta\bm{\varepsilon}_{\mathrm{i}}$. If $\bm{A}$ commutes with $\bm{\varepsilon}_{\mathrm{i}}$, the integrand equals $\bm{A}\bm{C}_{\mathrm{i}} = \bm{U}_{\mathrm{i}}\bm{A}\bm{U}_{\mathrm{i}}$ for all $\xi$, whereas the increment $\delta\bm{\varepsilon}_{\mathrm{i}}$ need not be coaxial. Since $\psi$ depends on $\bm{C}$ and $\bm{C}_{\mathrm{i}}$ through isotropic invariants, $\bm{A}$ is a sum of products of powers of both tensors and commutes with $\bm{C}_{\mathrm{i}}$ if both are coaxial. All basis tensors in \cref{eq:hencky} share the principal directions, such that the increments in \cref{eq:hessian_blocks} preserve coaxiality and the relation also holds for the second derivatives.}
For increments $\delta\bm{\varepsilon} = \sum_b \delta\varepsilon_b\, \bm{N}_b$ and $\delta\bm{\varepsilon}_{\mathrm{i}} = \sum_b \delta\varepsilon_{\mathrm{i},b}\, \bm{N}_b$, with $b \in \{\mathrm{n}, \mathrm{r}, \omega\}$, we collect the components in $\cv{\delta\bm{\varepsilon}}, \cv{\delta\bm{\varepsilon}}_{\mathrm{i}} \in \mathbb{R}^3$ and those of the stress increments, $\delta\tau_a := \bm{N}_a : \delta\bm{\tau}$ and $\delta\Sigma_a := \bm{N}_a : \delta\bm{\Sigma}$, in $\cv{\delta\bm{\tau}}, \cv{\delta\bm{\Sigma}} \in \mathbb{R}^3$.
Here and in the following, an underline marks the coordinates of a tensor in the basis of \cref{eq:hencky}, cf.\ \cref{app:notation}.
Linearizing \cref{eq:coaxial_stresses} then yields
\begin{equation}
\begin{bmatrix} \cv{\delta\bm{\tau}} \\ -\cv{\delta\bm{\Sigma}} \end{bmatrix}
=
\begin{bmatrix} \mathbf{H}_{\varepsilon\varepsilon} & \mathbf{H}_{\varepsilon\mathrm{i}} \\ \mathbf{H}_{\mathrm{i}\varepsilon} & \mathbf{H}_{\mathrm{ii}} \end{bmatrix}
\begin{bmatrix} \cv{\delta\bm{\varepsilon}} \\ \cv{\delta\bm{\varepsilon}}_{\mathrm{i}} \end{bmatrix},
\qquad
[\mathbf{H}_{\varepsilon\varepsilon}]_{ab} := \bm{N}_a : \frac{\partial^2 \psi}{\partial \bm{\varepsilon}\, \partial \bm{\varepsilon}} : \bm{N}_b,
\label{eq:hessian_blocks}
\end{equation}
and analogously $[\mathbf{H}_{\varepsilon\mathrm{i}}]_{ab} = [\mathbf{H}_{\mathrm{i}\varepsilon}]_{ba}$ with $\partial^2\psi/\partial\bm{\varepsilon}\,\partial\bm{\varepsilon}_{\mathrm{i}}$ and $[\mathbf{H}_{\mathrm{ii}}]_{ab}$ with $\partial^2\psi/\partial\bm{\varepsilon}_{\mathrm{i}}\,\partial\bm{\varepsilon}_{\mathrm{i}}$.
The block matrix is the Hessian of $\psi$ in the coordinates of the basis \cref{eq:hencky}, and each block has dimension $3 \times 3$.

\paragraph{Instantaneous and relaxed stiffness.}
Two limits of \cref{eq:hessian_blocks} characterize a viscoelastic solid \citep{biot1954}.
Directly after a sudden deformation, the internal variables have had no time to evolve, i.e., $\cv{\delta\bm{\varepsilon}}_{\mathrm{i}} = \mathbf{0}$, and the first row of \cref{eq:hessian_blocks} yields the instantaneous stiffness
\begin{equation}
\cv{\delta\bm{\tau}} = \mathbf{H}_0\, \cv{\delta\bm{\varepsilon}}, \qquad \mathbf{H}_0 := \mathbf{H}_{\varepsilon\varepsilon}\big|_{\bm{\varepsilon}_{\mathrm{i}} = \bm{0}},
\label{eq:instantaneous}
\end{equation}
which we evaluate at the unrelaxed state $\bm{\varepsilon}_{\mathrm{i}} = \bm{0}$, i.e., $\bm{C}_{\mathrm{i}} = \bm{I}$.
After a sufficiently long hold, in contrast, the internal variables reach the relaxed state, in which the driving force and, by the vanishing slope of the dual dissipation potential, the inelastic stretching vanish.
A strain increment from one relaxed state to the next thus keeps $\cv{\delta\bm{\Sigma}} = \mathbf{0}$.
The second row of \cref{eq:hessian_blocks} then determines the accompanying increment of the internal variables, $\cv{\delta\bm{\varepsilon}}_{\mathrm{i}} = -\mathbf{H}_{\mathrm{ii}}^{-1}\mathbf{H}_{\mathrm{i}\varepsilon}\, \cv{\delta\bm{\varepsilon}}$, and inserting it into the first row yields the relaxed stiffness as the Schur complement of $\mathbf{H}_{\mathrm{ii}}$ \citep{zhang2005},
\begin{equation}
\cv{\delta\bm{\tau}} = \mathbf{H}_\infty\, \cv{\delta\bm{\varepsilon}}, \qquad
\mathbf{H}_\infty := \Big[\mathbf{H}_{\varepsilon\varepsilon} - \mathbf{H}_{\varepsilon\mathrm{i}}\, \mathbf{H}_{\mathrm{ii}}^{-1}\, \mathbf{H}_{\mathrm{i}\varepsilon}\Big]_{\bm{\varepsilon}_{\mathrm{i}} = \bm{\varepsilon}_{\mathrm{i}}^\infty(\bm{\varepsilon})},
\label{eq:schur}
\end{equation}
evaluated at the relaxed state $\bm{\varepsilon}_{\mathrm{i}}^\infty(\bm{\varepsilon})$, which solves $\partial\psi/\partial\bm{\varepsilon}_{\mathrm{i}} = \bm{0}$ for the given total strain.
From a variational perspective, the relaxed state minimizes the energy over the internal variables, and $\mathbf{H}_\infty$ is the Hessian of the condensed energy $\psi_\infty(\bm{\varepsilon}) := \min_{\bm{\varepsilon}_{\mathrm{i}}} \psi(\bm{\varepsilon}, \bm{\varepsilon}_{\mathrm{i}})$, cf.\ \citep{halphen1975}.
This elimination is known as static condensation, and if $\mathbf{H}_{\mathrm{ii}}$ is positive definite, the subtracted term is positive semi-definite, such that the relaxed response is never stiffer than the instantaneous one \citep{boyd2004}.
In the stress-free state, $\bm{\varepsilon} = \bm{\varepsilon}_{\mathrm{i}} = \bm{0}$, the energy of an isotropic material is, to second order, $\psi \approx \tfrac{1}{2} K [\ln J]^2 + \mu \|\operatorname{dev}\bm{\varepsilon}\|^2$ \citep{ogden1997}.
With $\ln J = \sqrt{3}\, \varepsilon_{\mathrm{n}}$ and $\|\operatorname{dev}\bm{\varepsilon}\|^2 = \varepsilon_{\mathrm{r}}^2 + \varepsilon_\omega^2$ from \cref{eq:hencky}, both stiffnesses are diagonal, $\operatorname{diag}(3K, 2\mu, 2\mu)$.
We therefore define the instantaneous and the relaxed bulk and shear moduli as
\begin{equation}
K_0 := \tfrac{1}{3} \big[\mathbf{H}_0\big]_{\mathrm{nn}}, \qquad
\mu_0 := \tfrac{1}{2} \big[\mathbf{H}_0\big]_{\mathrm{rr}}, \qquad
K_\infty := \tfrac{1}{3} \big[\mathbf{H}_\infty\big]_{\mathrm{nn}}, \qquad
\mu_\infty := \tfrac{1}{2} \big[\mathbf{H}_\infty\big]_{\mathrm{rr}}, \qquad
\text{at } \bm{\varepsilon} = \bm{\varepsilon}_{\mathrm{i}} = \bm{0},
\label{eq:moduli}
\end{equation}
from which Young's modulus $E = 9K\mu/[3K + \mu]$ and Poisson's ratio $\nu = [3K - 2\mu]/[2(3K + \mu)]$ follow.
Away from the stress-free state, we report every diagonal entry of $\mathbf{H}_0$ and $\mathbf{H}_\infty$ relative to its stress-free value, i.e., divided by $3K_0$ or $2\mu_0$ and by $3K_\infty$ or $2\mu_\infty$, respectively.
A value of one thus marks the stiffness at rest, and larger values a stiffening.

\paragraph{Relaxation times.}
Between both limits, the internal variables relax at a rate that the dual dissipation potential sets.
At a fixed total strain, $\cv{\delta\bm{\varepsilon}} = \mathbf{0}$, they evolve by $\dot{\bm{\varepsilon}}_{\mathrm{i}} = \partial\phi/\partial\bm{\Sigma}$, the coaxial form of \cref{eq:evolution}.
Linearizing this evolution equation gives $\delta\dot{\bm{\varepsilon}}_{\mathrm{i}} = [\partial^2\phi/\partial\bm{\Sigma}\,\partial\bm{\Sigma}] : \delta\bm{\Sigma}$.
Projecting onto $\bm{N}_a$ and inserting $\delta\bm{\Sigma} = \sum_b \delta\Sigma_b\, \bm{N}_b$ yields $\delta\dot{\varepsilon}_{\mathrm{i},a} = \sum_b [\bm{\Phi}]_{ab}\, \delta\Sigma_b$ with the fluidity matrix
\begin{equation}
[\bm{\Phi}]_{ab} := \bm{N}_a : \frac{\partial^2 \phi}{\partial \bm{\Sigma}\, \partial \bm{\Sigma}} : \bm{N}_b, \qquad a, b \in \{\mathrm{n}, \mathrm{r}, \omega\},
\label{eq:fluidity}
\end{equation}
which is to the dual dissipation potential what $\mathbf{H}_{\mathrm{ii}}$ is to the energetic potential.
Inserting $\cv{\delta\bm{\Sigma}} = -\mathbf{H}_{\mathrm{ii}}\, \cv{\delta\bm{\varepsilon}}_{\mathrm{i}}$ from the second row of \cref{eq:hessian_blocks} then yields a linear system of ordinary differential equations,
\begin{equation}
\cv{\delta\dot{\bm{\varepsilon}}}_{\mathrm{i}} = \bm{\Phi}\, \cv{\delta\bm{\Sigma}} = -\bm{\Phi}\, \mathbf{H}_{\mathrm{ii}}\, \cv{\delta\bm{\varepsilon}}_{\mathrm{i}}.
\label{eq:linearized_evolution}
\end{equation}
Its solution is a superposition of decaying modes, $\cv{\delta\bm{\varepsilon}}_{\mathrm{i}}(t) = \sum_k \chi_k\, \cv{\bm{m}}_k \exp(-t/\tau_k)$, with the relaxation rates $\varrho_k$ and modes $\cv{\bm{m}}_k$ of the eigenvalue problem
\begin{equation}
\bm{\Phi}\, \mathbf{H}_{\mathrm{ii}}\, \cv{\bm{m}}_k = \varrho_k\, \cv{\bm{m}}_k, \qquad
\tau_k := \frac{1}{\varrho_k}, \qquad k = 1, 2, 3,
\label{eq:relaxation_times}
\end{equation}
which has been derived for linear viscoelasticity with internal variables in \citep{biot1954}.
We order the relaxation times as $\tau_1 \geq \tau_2 \geq \tau_3$.
In one dimension, with a scalar fluidity $\Phi$ and stiffness $H_{\mathrm{ii}}$, $\tau = 1/[\Phi H_{\mathrm{ii}}]$ is the ratio of a viscosity to a stiffness, as for the Maxwell element, cf.\ \citep{reese1998}.
If $\bm{\Phi}$ and $\mathbf{H}_{\mathrm{ii}}$ are symmetric and positive definite, $\bm{\Phi}\mathbf{H}_{\mathrm{ii}}$ is similar to the symmetric matrix $\bm{\Phi}^{1/2}\mathbf{H}_{\mathrm{ii}}\bm{\Phi}^{1/2}$, and all eigenvalues are real and positive.
A non-positive eigenvalue, in contrast, can only occur if $\bm{\Phi}$ or $\mathbf{H}_{\mathrm{ii}}$ is not positive definite, i.e., if $\phi$ or $\psi$ is not convex in the respective direction, and indicates a mode that does not relax.
We evaluate \cref{eq:relaxation_times} at $\bm{C}_{\mathrm{i}} = \bm{I}$, i.e., directly after a sudden deformation from rest.
In the stress-free state, both matrices are diagonal by isotropy, and the volumetric relaxation time $\tau_{\mathrm{V}} = 1/\big([\bm{\Phi}]_{\mathrm{nn}}[\mathbf{H}_{\mathrm{ii}}]_{\mathrm{nn}}\big)$ is finite, whereas the deviatoric ones diverge, since the deviatoric fluidity vanishes at $\bm{\Sigma} = \bm{0}$, see \cref{sec:neural_inelasticity}.
We therefore report, as deviatoric relaxation time $\tau_{\mathrm{D}}$, the intermediate time $\tau_2$ after a sudden isochoric deformation along uniaxial tension ($\omega = 0$, $\ln J = 0$) to the edge of the data, $\|\operatorname{dev}\bm{\varepsilon}\| = \sqrt{2/3}\,[1+\nu_0]\ln\lambda_{\max} \approx 0.052$.
We evaluate $\tau_{\mathrm{D}}$ at $\ln J = 0$, since on the uniaxial path itself, at $\ln J \approx 0.021$, one or both of the slower modes do not relax for most contents, as shown at the end of this section.

\begin{figure}[tbp]
    \centering
    \begin{subfigure}{\textwidth}
        \centering
        \includegraphics[width=0.75\textwidth]{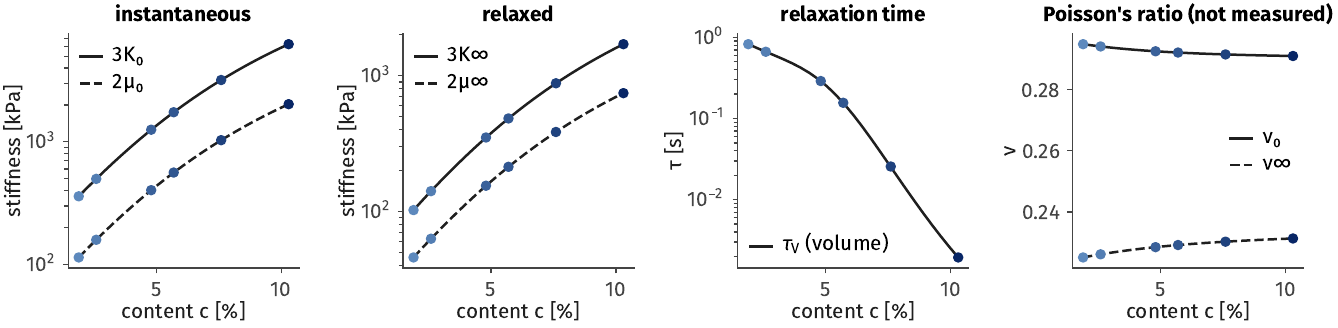}
        \caption{FiLM}
        \label{fig:res_free_film}
    \end{subfigure}\\[6pt]
    \begin{subfigure}{\textwidth}
        \centering
        \includegraphics[width=0.75\textwidth]{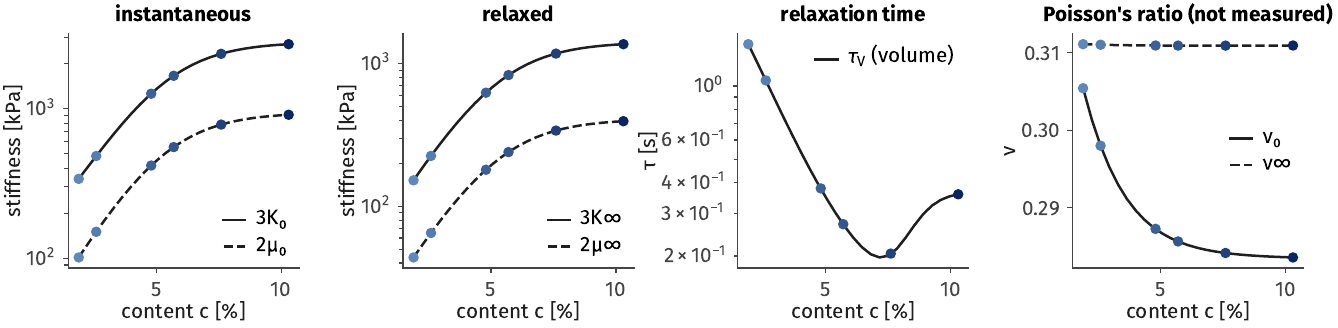}
        \caption{MoE}
        \label{fig:res_free_moe}
    \end{subfigure}
    \caption{\textbf{Discovered material, stress-free state over the agarose content.} From left to right, the panels show the instantaneous moduli $3K_0$ (solid) and $2\mu_0$ (dashed), relaxed moduli $3K_\infty$ and $2\mu_\infty$, volumetric relaxation time $\tau_{\mathrm{V}}$, and Poisson's ratios $\nu_0$ (solid) and $\nu_\infty$ (dashed), \cref{eq:moduli}, evaluated continuously over the content. Dots mark the six training contents. The deviatoric relaxation time is infinite in the stress-free state. (a) The instantaneous bulk modulus of FiLM grows by a factor of about $17$ over the range of contents, and $\tau_{\mathrm{V}}$ falls from \SI{0.82}{s} to \SI{1.9}{ms}. (b) That of MoE grows by a factor of about $8$ and saturates above $c = \SI{7.6}{\%}$, and $\tau_{\mathrm{V}}$ has a minimum of \SI{0.20}{s} near $c = \SI{7.2}{\%}$. Poisson's ratio is not measured. In both models, $\nu_0$ lies between $0.28$ and $0.31$, whereas $\nu_\infty$ is $0.23$ for FiLM and $0.31$ for MoE.}
    \label{fig:res_free}
\end{figure}

\paragraph{Stress-free state over the content.}
\cref{fig:res_free} and \cref{tab:res_moduli} report the moduli and the relaxation times of the stress-free state as continuous functions of the content.
Both models stiffen monotonically with the agarose content, but they differ in how.
For FiLM, the instantaneous bulk modulus grows by a factor of $17$, from \SI{120}{kPa} at $c = \SI{1.9}{\%}$ to \SI{2087}{kPa} at $c = \SI{10.3}{\%}$, and the instantaneous shear modulus by a factor of $18$, from \SI{57}{kPa} to \SI{1015}{kPa}.
For MoE, both grow by factors of $8$ and $9$ only, from \SI{113}{kPa} to \SI{901}{kPa} and from \SI{51}{kPa} to \SI{455}{kPa}.
Between $c = \SI{7.6}{\%}$ and $\SI{10.3}{\%}$, the shear modulus of MoE increases by \SI{16}{\%}, that of FiLM by \SI{97}{\%}.
The relaxed moduli follow the same trends, at \SIrange{35}{38}{\%} of the instantaneous Young's modulus for FiLM and at \SIrange{43}{44}{\%} for MoE.
The relaxation times decrease with the content.
For FiLM, $\tau_{\mathrm{V}}$ falls from \SI{0.82}{s} to \SI{1.9}{ms} and $\tau_{\mathrm{D}}$ from \SI{111}{s} to \SI{86}{ms}, i.e., by more than two orders of magnitude each.
For MoE, $\tau_{\mathrm{D}}$ falls from \SI{190}{s} to \SI{1.2}{s}, while $\tau_{\mathrm{V}}$ decreases from \SI{1.48}{s} to a minimum of \SI{0.20}{s} near $c = \SI{7.2}{\%}$ and increases again to \SI{0.36}{s} at $c = \SI{10.3}{\%}$.
For comparison, a time step of the training lasts about \SI{0.6}{s}.
Poisson's ratio, which the grip force constrains only through the clamps, lies between $0.28$ and $0.31$ in the instantaneous response of both models, and at $0.23$ (FiLM) and $0.31$ (MoE) in the relaxed response.

\begin{table}[tbp]
    \centering
    \caption{\textbf{Discovered material, moduli and relaxation times per content.} Instantaneous and relaxed bulk and shear moduli of \cref{eq:moduli}, the Young's moduli and Poisson's ratios that follow from them, volumetric relaxation time $\tau_{\mathrm{V}}$ in the stress-free state, and deviatoric relaxation time $\tau_{\mathrm{D}} = \tau_2$ after a sudden isochoric deformation along uniaxial tension ($\ln J = 0$) to $\|\operatorname{dev}\bm{\varepsilon}\| = 0.052$, \cref{eq:relaxation_times}. The content $c = \SI{9.2}{\%}$ is not part of the training.}
    \label{tab:res_moduli}
    \footnotesize
    \begin{tabular}{@{}llrrrrrrr@{}}
        \toprule
        & content $c$ [\%] & 1.9 & 2.6 & 4.8 & 5.7 & 7.6 & 9.2 & 10.3 \\
        \midrule
        FiLM
            & $K_0$ [kPa] & 120 & 166 & 418 & 581 & 1064 & 1624 & 2087 \\
            & $\mu_0$ [kPa] & 57 & 79 & 201 & 281 & 516 & 789 & 1015 \\
            & $K_\infty$ [kPa] & 34 & 47 & 117 & 162 & 293 & 444 & 569 \\
            & $\mu_\infty$ [kPa] & 23 & 32 & 77 & 107 & 193 & 291 & 372 \\
            & $E_0$ [kPa] & 148 & 205 & 521 & 725 & 1332 & 2036 & 2619 \\
            & $E_\infty$ [kPa] & 56 & 77 & 190 & 262 & 474 & 717 & 916 \\
            & $\nu_0$ [-] & 0.29 & 0.29 & 0.29 & 0.29 & 0.29 & 0.29 & 0.29 \\
            & $\nu_\infty$ [-] & 0.23 & 0.23 & 0.23 & 0.23 & 0.23 & 0.23 & 0.23 \\
            & $\tau_{\mathrm{V}}$ [s] & 0.82 & 0.66 & 0.29 & 0.16 & 0.025 & 0.0051 & 0.0019 \\
            & $\tau_{\mathrm{D}}$ [s] & 111 & 40.7 & 3.78 & 1.81 & 0.48 & 0.17 & 0.086 \\
        \midrule
        MoE
            & $K_0$ [kPa] & 113 & 161 & 420 & 553 & 777 & 870 & 901 \\
            & $\mu_0$ [kPa] & 51 & 75 & 208 & 277 & 392 & 440 & 455 \\
            & $K_\infty$ [kPa] & 51 & 75 & 208 & 277 & 392 & 441 & 456 \\
            & $\mu_\infty$ [kPa] & 22 & 33 & 90 & 120 & 170 & 191 & 197 \\
            & $E_0$ [kPa] & 132 & 195 & 536 & 712 & 1006 & 1129 & 1169 \\
            & $E_\infty$ [kPa] & 57 & 85 & 237 & 314 & 445 & 500 & 518 \\
            & $\nu_0$ [-] & 0.31 & 0.30 & 0.29 & 0.29 & 0.28 & 0.28 & 0.28 \\
            & $\nu_\infty$ [-] & 0.31 & 0.31 & 0.31 & 0.31 & 0.31 & 0.31 & 0.31 \\
            & $\tau_{\mathrm{V}}$ [s] & 1.48 & 1.05 & 0.38 & 0.27 & 0.20 & 0.32 & 0.36 \\
            & $\tau_{\mathrm{D}}$ [s] & 190 & 82.4 & 17.0 & 10.5 & 2.65 & 1.28 & 1.17 \\
        \bottomrule
    \end{tabular}
\end{table}

\begin{figure}[tbp]
    \centering
    \begin{subfigure}{\textwidth}
        \centering
        \includegraphics[width=0.72\textwidth]{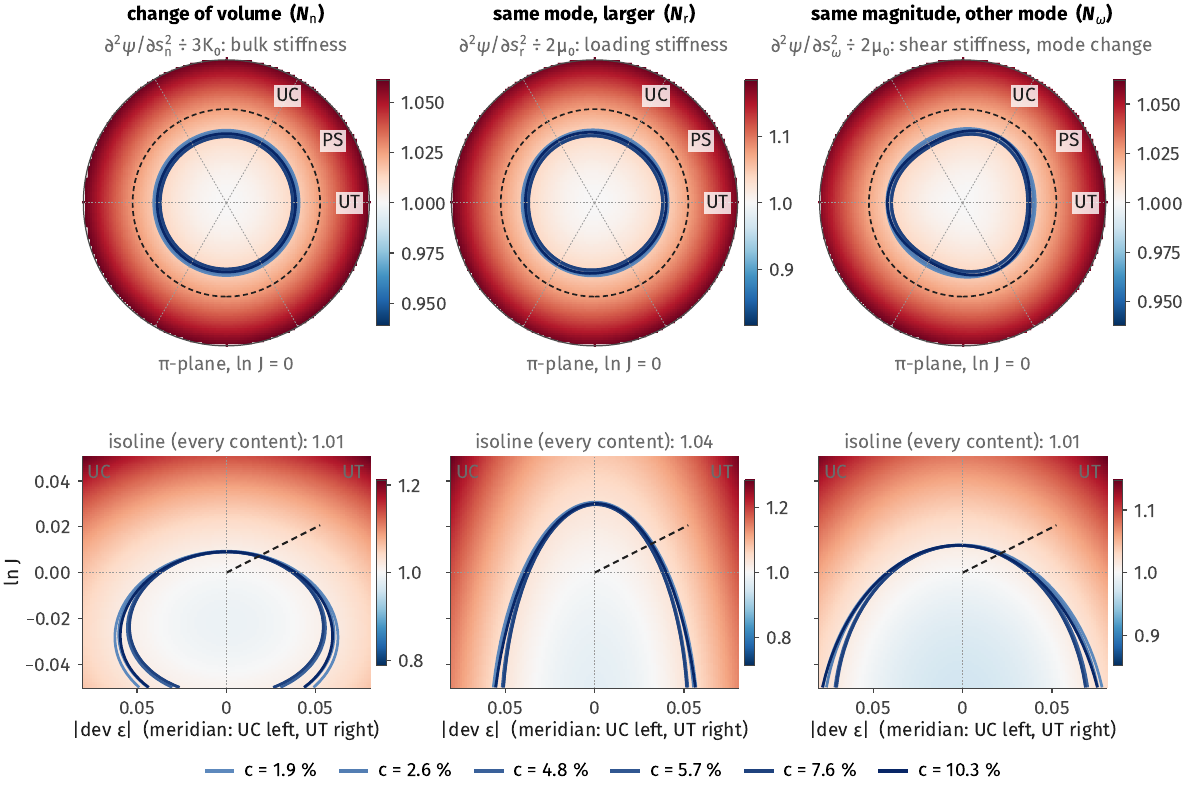}
        \caption{FiLM}
        \label{fig:res_instantaneous_film}
    \end{subfigure}\\[6pt]
    \begin{subfigure}{\textwidth}
        \centering
        \includegraphics[width=0.72\textwidth]{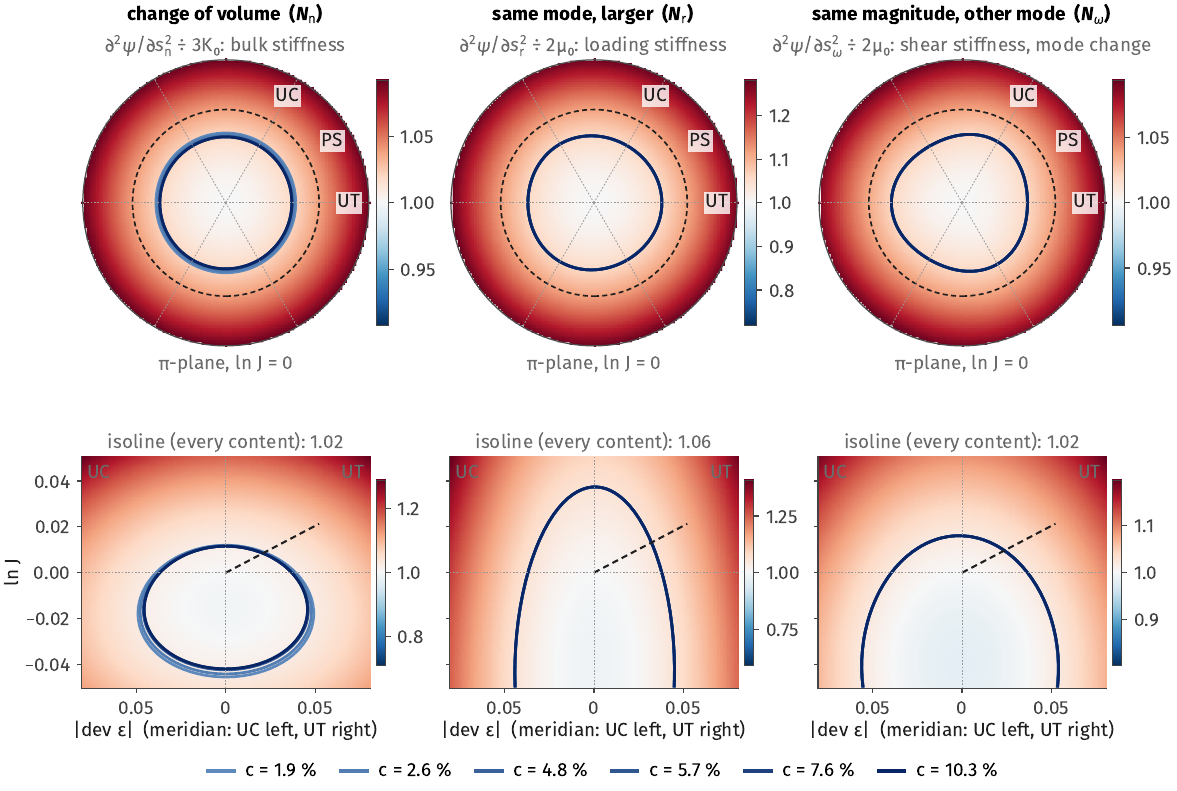}
        \caption{MoE}
        \label{fig:res_instantaneous_moe}
    \end{subfigure}
    \caption{\textbf{Discovered material, instantaneous stiffness at $\bm{C}_{\mathrm{i}} = \bm{I}$ over the deformation.} Diagonal entries of $\mathbf{H}_0$, \cref{eq:instantaneous}, in three directions: a change of volume ($\bm{N}_{\mathrm{n}}$, divided by $3K_0$), an increase of the current mode ($\bm{N}_{\mathrm{r}}$, divided by $2\mu_0$), and a change of the mode at constant magnitude ($\bm{N}_\omega$, divided by $2\mu_0$). Upper rows: $\pi$-plane, with uniaxial tension UT, pure shear PS, and uniaxial compression UC. Lower rows: meridian section through uniaxial tension (right) and compression (left). The heat map shows the content $c = \SI{5.7}{\%}$, the colored isolines one level of the same quantity for every content. Dashed lines mark the edge of the data, i.e., the deviatoric strain of the peak of the training protocol (circle) and its uniaxial path with $\nu_0 = 0.29$, \cref{eq:uniaxial_path} (line). (a) FiLM stiffens by up to \SI{8}{\%} along $\bm{N}_{\mathrm{r}}$ and by up to \SI{3}{\%} in the other two directions within the data. (b) MoE stiffens by up to \SI{12}{\%} and \SI{4}{\%}, respectively. In both models, the isolines of all contents nearly coincide, i.e., the content scales the stiffness but hardly changes its dependence on the deformation.}
    \label{fig:res_instantaneous}
\end{figure}

\paragraph{Instantaneous stiffness over the deformation.}
\cref{fig:res_instantaneous} shows the three diagonal entries of $\mathbf{H}_0$ in the $\pi$-plane and in the meridian section.
Within the range of the data in the $\pi$-plane, the deformation stiffens both models in every direction, by up to \SI{8}{\%} (FiLM) and \SI{12}{\%} (MoE) for an increment along $\bm{N}_{\mathrm{r}}$, and by up to \SI{3}{\%} and \SI{4}{\%} for the bulk stiffness and the shear stiffness along $\bm{N}_\omega$.
In the $\pi$-plane, this stiffening depends hardly on the Lode angle.
In the meridian section, dilatation stiffens and compression softens the response.
The isolines of all six contents lie close to each other, i.e., the stiffening relative to the stress-free state hardly depends on the content, although the moduli change by one order of magnitude.

\begin{figure}[tbp]
    \centering
    \begin{subfigure}{\textwidth}
        \centering
        \includegraphics[width=0.72\textwidth]{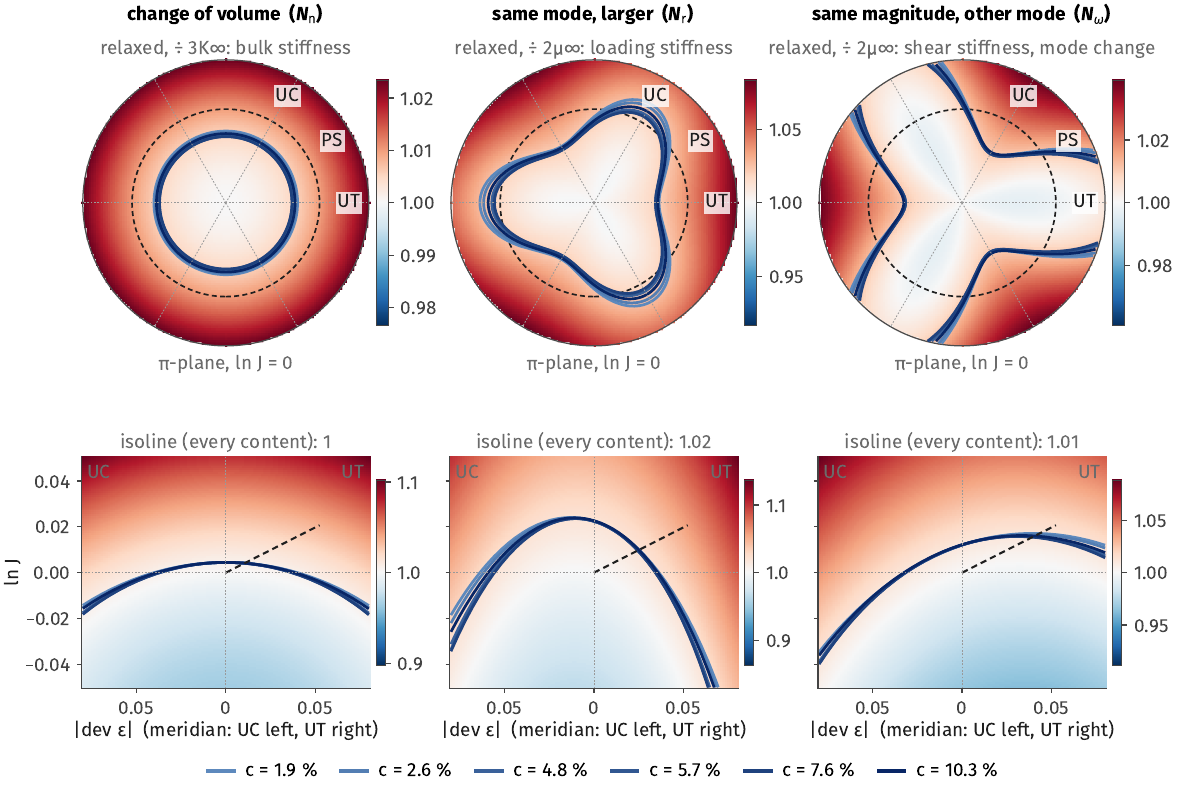}
        \caption{FiLM}
        \label{fig:res_relaxed_film}
    \end{subfigure}\\[6pt]
    \begin{subfigure}{\textwidth}
        \centering
        \includegraphics[width=0.72\textwidth]{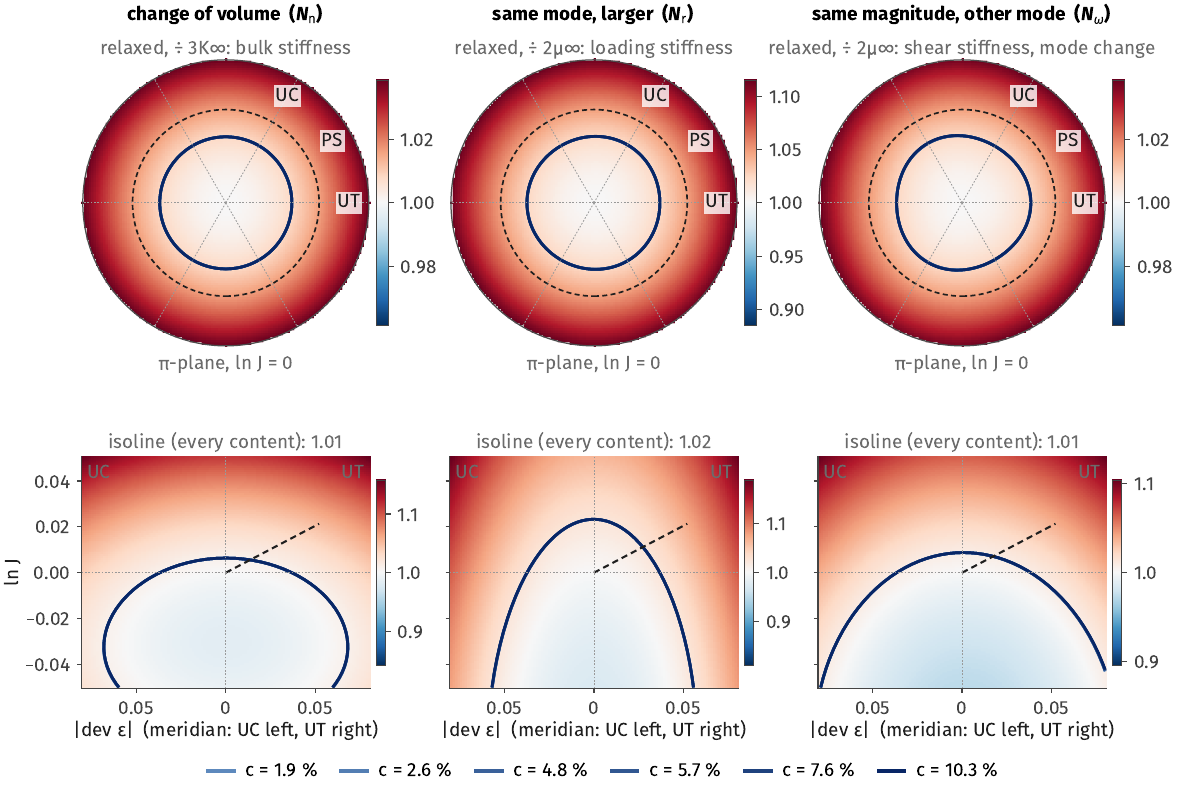}
        \caption{MoE}
        \label{fig:res_relaxed_moe}
    \end{subfigure}
    \caption{\textbf{Discovered material, relaxed stiffness over the deformation.} Diagonal entries of the Schur complement $\mathbf{H}_\infty$, \cref{eq:schur}, at the relaxed state, divided by $3K_\infty$ and $2\mu_\infty$. Arrangement, heat map, isolines, and dashed lines are as in \cref{fig:res_instantaneous}. (a) For FiLM, the relaxed stiffness changes by at most \SI{4}{\%} within the data in the $\pi$-plane and by at most \SI{6}{\%} along the uniaxial path, and the loading and the shear stiffness depend on the Lode angle with a threefold symmetry. (b) For MoE, it changes by at most \SI{5}{\%} and \SI{7}{\%}, respectively, and is nearly axisymmetric in the $\pi$-plane. As for the instantaneous stiffness, the isolines of all contents nearly coincide.}
    \label{fig:res_relaxed}
\end{figure}

\paragraph{Relaxed stiffness over the deformation.}
The relaxed stiffness changes less with the deformation than the instantaneous one, see \cref{fig:res_relaxed}.
Within the range of the data in the $\pi$-plane, it deviates from its stress-free value by at most \SI{4}{\%} (FiLM) and \SI{5}{\%} (MoE), and along the uniaxial path by at most \SI{6}{\%} and \SI{7}{\%}.
The two models differ in the shape of this dependence.
For FiLM, the relaxed loading stiffness along $\bm{N}_{\mathrm{r}}$ and the relaxed shear stiffness along $\bm{N}_\omega$ depend on the Lode angle with a threefold symmetry, and the shear stiffness falls slightly below its stress-free value, to $0.995$, near uniaxial tension and compression.
For MoE, all three entries are nearly axisymmetric in the $\pi$-plane and do not fall below their stress-free values.

\begin{figure}[tbp]
    \centering
    \begin{subfigure}{\textwidth}
        \centering
        \includegraphics[width=0.72\textwidth]{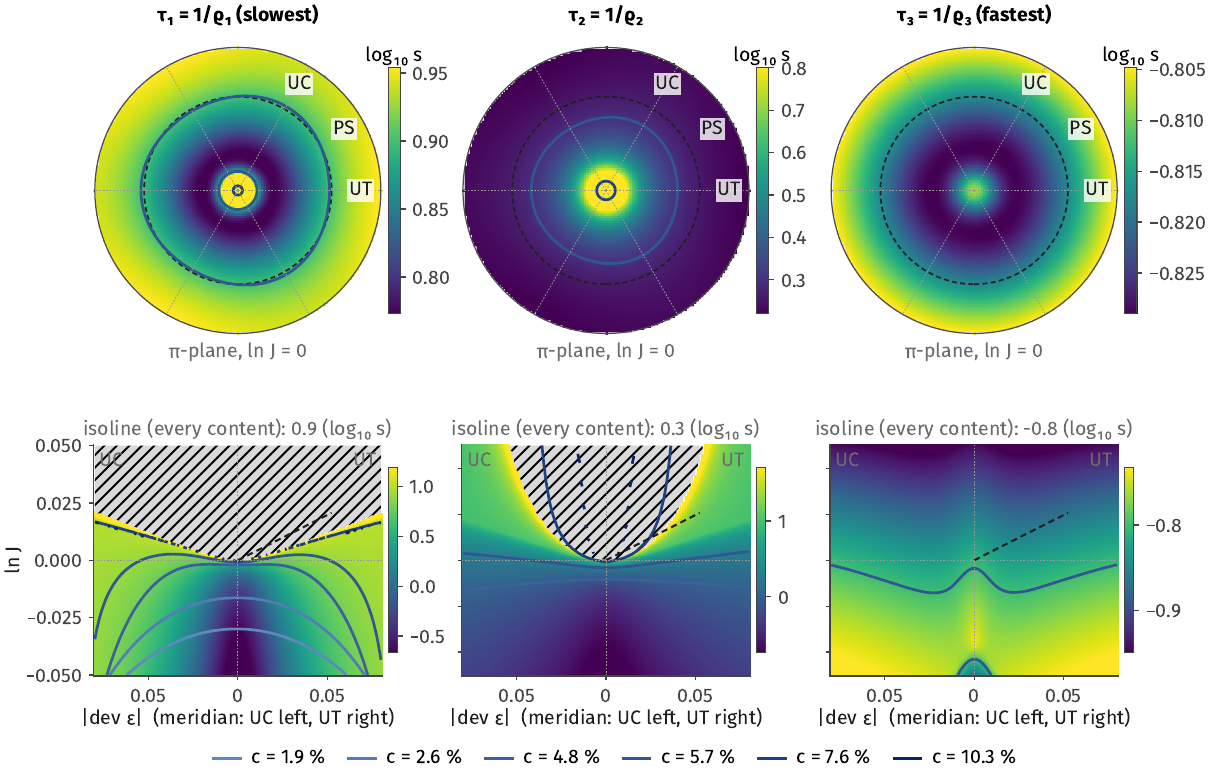}
        \caption{FiLM}
        \label{fig:res_times_film}
    \end{subfigure}\\[6pt]
    \begin{subfigure}{\textwidth}
        \centering
        \includegraphics[width=0.72\textwidth]{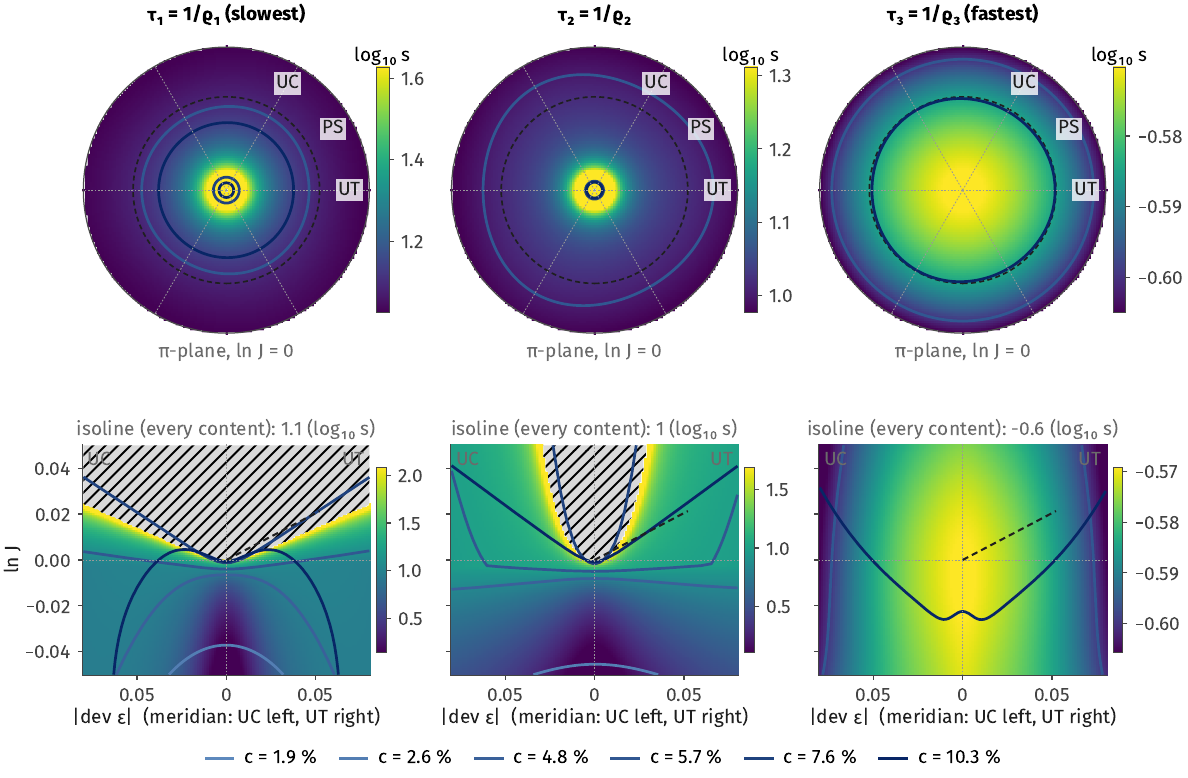}
        \caption{MoE}
        \label{fig:res_times_moe}
    \end{subfigure}
    \caption{\textbf{Discovered material, relaxation times after a sudden deformation from rest.} Relaxation times $\tau_1 \geq \tau_2 \geq \tau_3$ of \cref{eq:relaxation_times} at $\bm{C}_{\mathrm{i}} = \bm{I}$, on a logarithmic scale ($\log_{10}$ of $\tau$ in s), in the $\pi$-plane (upper rows) and in the meridian section (lower rows). The heat map shows $c = \SI{5.7}{\%}$ and the isolines every content, and the dashed lines are as in \cref{fig:res_instantaneous}. Hatched regions mark states in which the eigenvalue of the respective mode is non-positive, i.e., a perturbation in this mode does not decay under the linearized evolution. The dissipation remains non-negative there, since thermodynamic consistency does not require convexity in the driving force. (a) For FiLM at the edge of the data, $\tau_1 \approx \SI{8.0}{s}$, $\tau_2 \approx \SI{1.8}{s}$, and $\tau_3 \approx \SI{0.15}{s}$. (b) For MoE, $\tau_1 \approx \SI{12}{s}$, $\tau_2 \approx \SI{10}{s}$, and $\tau_3 \approx \SI{0.26}{s}$. In both models, $\tau_1$ and $\tau_2$ diverge towards the stress-free state, and the two slower modes do not relax for dilatational states off the $\pi$-plane, where the dual dissipation potential is not convex in the driving force.}
    \label{fig:res_times}
\end{figure}

\paragraph{Relaxation times over the deformation.}
\cref{fig:res_times} shows the three relaxation times of \cref{eq:relaxation_times} at the content $c = \SI{5.7}{\%}$.
At the edge of the data in the $\pi$-plane, FiLM relaxes with $\tau_1 \approx \SI{8.0}{s}$, $\tau_2 \approx \SI{1.8}{s}$, and $\tau_3 \approx \SI{0.15}{s}$, and MoE with $\tau_1 \approx \SI{12}{s}$, $\tau_2 \approx \SI{10}{s}$, and $\tau_3 \approx \SI{0.26}{s}$.
The fastest time $\tau_3$ hardly changes with the deformation and agrees with the volumetric relaxation time of the stress-free state.
The two slower times grow without bound towards the stress-free state, in line with the vanishing deviatoric fluidity.
In the $\pi$-plane, all eigenvalues are positive for every content.
Off the $\pi$-plane, however, the two slower modes have non-positive eigenvalues for dilatational states, $\ln J \gtrsim 0$, in both models (hatched).
Along the uniaxial path of the data, the slowest mode does not relax for all contents of FiLM and for $c \leq \SI{5.7}{\%}$ of MoE, and the intermediate mode does not relax for $c \leq \SI{2.6}{\%}$ in both models.
For the stiffer gels, both slower modes also fail to relax on the inner part of the path, close to the stress-free state.

\paragraph{Modes that do not relax.}
The hatched regions in \cref{fig:res_times} mark states in which the eigenvalue $\varrho_k$ of the respective mode in \cref{eq:relaxation_times} is non-positive, or has a non-positive real part if the eigenvalues are complex.
In such a mode, a perturbation of the internal variables does not decay under the linearized evolution \cref{eq:linearized_evolution}, and no relaxation time can be assigned.
This does not violate the second law of thermodynamics.
The dissipation inequality \cref{eq:dissipation_bound} holds by construction in every state and for all network parameters, up to the regularization of the second invariant in \cref{eq:stress_invariants}, since it requires convexity of $\phi$ in the invariants, but not in the driving force.
Hence, the stored energy decreases during relaxation, also in the hatched regions.
What the hatching indicates instead is a lack of stability of the linearized relaxation.
By \cref{eq:relaxation_times}, a non-positive eigenvalue requires that $\bm{\Phi}$ or $\mathbf{H}_{\mathrm{ii}}$ is not positive definite.
In the present model, this stems from the dual dissipation potential, which is convex in the invariants but not necessarily in the driving force (\cref{sec:neural_inelasticity}).
In the variant of \cref{app:variant_sigma}, which is convex in the driving force, the fluidity matrix is positive semi-definite, such that this cause does not occur (\cref{fig:variant_times}).
An indefinite fluidity matrix means that a larger driving force in some direction reduces the corresponding inelastic stretching, i.e., the flow rule is not monotone there.
Thermodynamics admits this, but it is not expected for a hydrogel, which should relax in every mode.
We therefore regard the hatched regions as a property of the model class that the uniaxial data do not exclude, rather than as a property of agarose.

In summary, both conditionings discover gels that stiffen and relax faster with increasing agarose content, but FiLM extends this trend over the whole range, whereas MoE saturates above $c = \SI{7.6}{\%}$.
In the final step, we invert the models for the content.

\subsection{Inverse design of the agarose content}
\label{sec:res_design}

The discovered models map a composition to a response.
For the design of a gel, the reverse map is needed: Given a desired mechanical behavior, which composition produces it?
The inverse design of \cref{eq:design} answers this question with the network parameters fixed and the conditions as the only unknowns.
A measured response of a gel whose content is known but that never entered the training provides a test of this map with a known answer.
This raises two questions: Can a model identify the content of a gel it has not seen, and how does the identified content depend on the conditioning?
To answer them, we discover six further models per conditioning, each of which omits one of the six contents of the incremental amplitude protocol, and identify the omitted content from its measured response.
For the interior contents, this is an interpolation between trained contents.
For $c = \SI{1.9}{\%}$ and $\SI{10.3}{\%}$, it is an extrapolation beyond the trained contents, although the normalized content lies at $\bar{c} = \mp 1$, since the range of the normalization is kept fixed, cf.\ \cref{sec:discovery}.
In the following, we first assess the twelve leave-one-out models, then the solution of the design problem, before we report the identified contents and conclude with the shape of the design loss.

\paragraph{Leave-one-out models.}
The leave-one-out models use the settings of \cref{sec:res_discovery} and differ only in the omitted content.
Their trainings took between \SI{2.8}{h} and \SI{3.6}{h}, and only one of the 2\,400 epochs had to be repeated.
The final losses lie between $5.7 \cdot 10^{-3}$ and $1.8 \cdot 10^{-2}$ for FiLM and between $5.4 \cdot 10^{-3}$ and $1.2 \cdot 10^{-2}$ for MoE, where the smallest values belong to the models without the poorly fitted content $c = \SI{2.6}{\%}$.
On their five training contents, the models reach $R^2$ between $0.864$ and $0.995$ (FiLM) and between $0.875$ and $0.997$ (MoE), i.e., the same accuracy as the models trained on all six contents.
More informative, however, is the response at the omitted content, which none of these models has seen, evaluated at its true content.
For FiLM, the coefficient of determination lies between $0.805$ and $0.973$, compared with $0.875$ to $0.981$ for the same contents in the model trained on all six, see \cref{tab:res_design}.
For MoE, it lies between $0.812$ and $0.948$ for five contents, but drops to $0.611$ at $c = \SI{10.3}{\%}$.
There, the MoE model predicts a peak force of \SI{3.10}{N} against \SI{4.86}{N} measured, i.e., it does not stiffen beyond the stiffest trained gel, whereas FiLM predicts \SI{5.03}{N}.
At the other end of the range, the extrapolation to $c = \SI{1.9}{\%}$ is too stiff for FiLM, with a peak force of \SI{0.68}{N} against \SI{0.58}{N}, and closer for MoE, with \SI{0.63}{N}.
Among the interior contents, the largest absolute deviation occurs for MoE at $c = \SI{7.6}{\%}$, with \SI{3.60}{N} against \SI{3.15}{N}.

\paragraph{Solution of the design problem.}
Since the design has a single unknown, we first evaluate the design loss on 27 points of $\bar{c} \in [-1.3, 1.3]$, i.e., for contents between \SI{0.64}{\%} and \SI{11.6}{\%}.
This scan shows whether the loss has a single minimum, and the best point and its neighbors bracket it.
Within the bracket, a safeguarded quasi-Newton iteration on $\mathrm{d}\mathcal{L}^{\mathrm{des}}/\mathrm{d}\bar{c} = 0$ converges in six to eight evaluations of the loss and its adjoint gradient of \cref{app:design}.
At the true content, the adjoint gradient deviates from a central difference by less than $5 \cdot 10^{-7}$ relative to its value.
In eleven of the twelve cases, the design loss has a single local minimum on the grid. Only the FiLM model without $c = \SI{5.7}{\%}$ shows two neighboring minima.
At five of the 324 grid points, all of them at contents of at least \SI{10.3}{\%} for FiLM, the forward solve did not converge, and these points are discarded.

\begin{figure}[tbp]
    \centering
    \includegraphics[width=\textwidth]{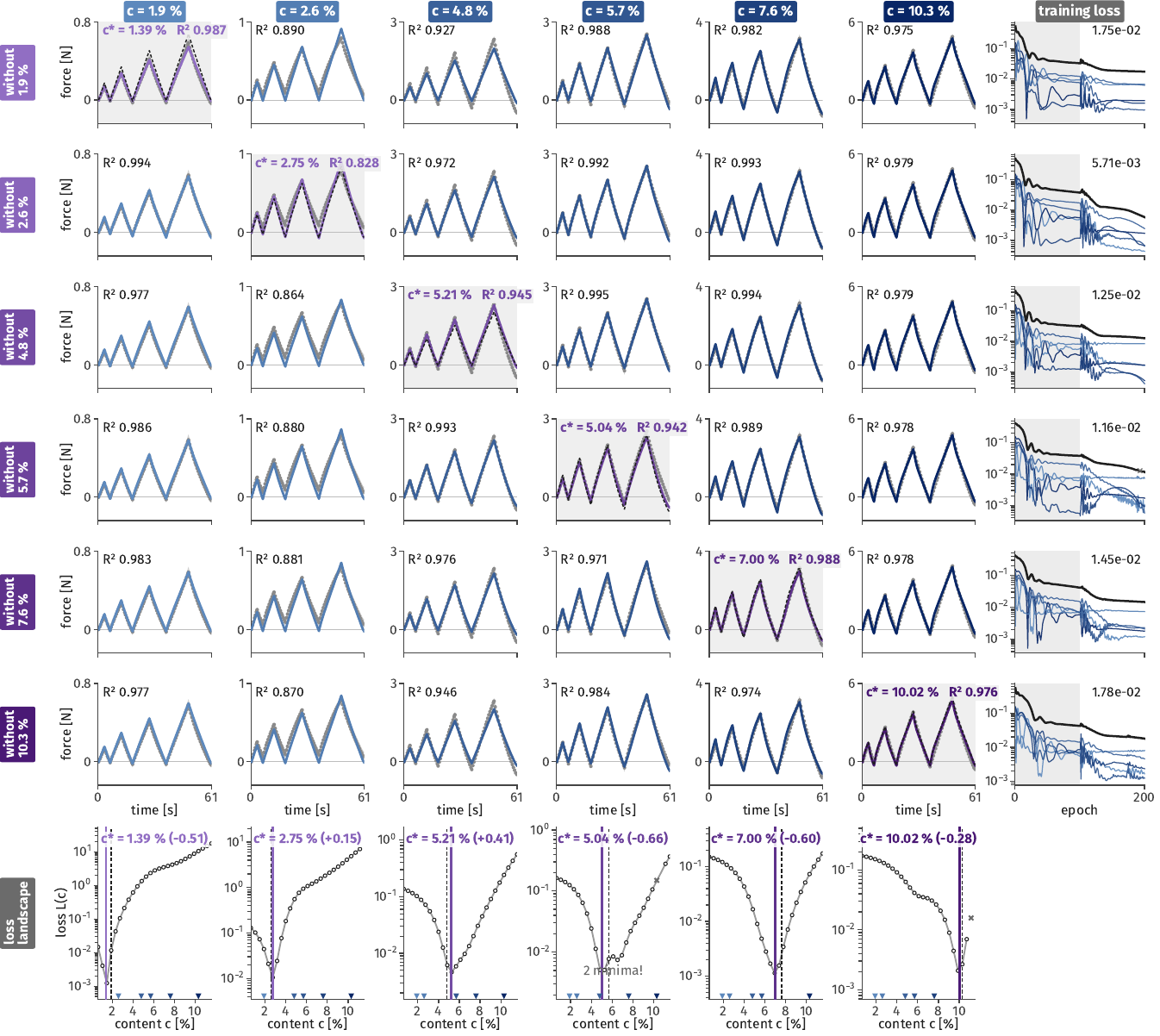}
    \caption{\textbf{Inverse design with FiLM, identification of the content of a gel that the model has not seen.} Each row belongs to one model, discovered without the content of its label (violet). The columns show the incremental amplitude response of every content, measured (grey points, mean of three specimens) and of the model (lines), and the training loss of the model (right). The shaded diagonal shows the omitted content, measured, with the model at the identified content $c^\ast$ (violet) and at the true content (dashed), together with $c^\ast$ and $R^2$ at $c^\ast$. The bottom row shows the design loss $\mathcal{L}^{\mathrm{des}}$, \cref{eq:design}, over the content, with grid evaluations as circles and non-converged evaluations as crosses, together with $c^\ast$ (violet line), the true content (dashed line), and the five trained contents (triangles). FiLM identifies all six contents with errors between $-0.66$ and $+0.41$ percentage points, including both extrapolations ($c^\ast = \SI{1.39}{\%}$ and $\SI{10.02}{\%}$). The design loss has a single, well-defined minimum for every content except $c = \SI{5.7}{\%}$, where two neighboring minima occur.}
    \label{fig:res_design_film}
\end{figure}

\begin{figure}[tbp]
    \centering
    \includegraphics[width=\textwidth]{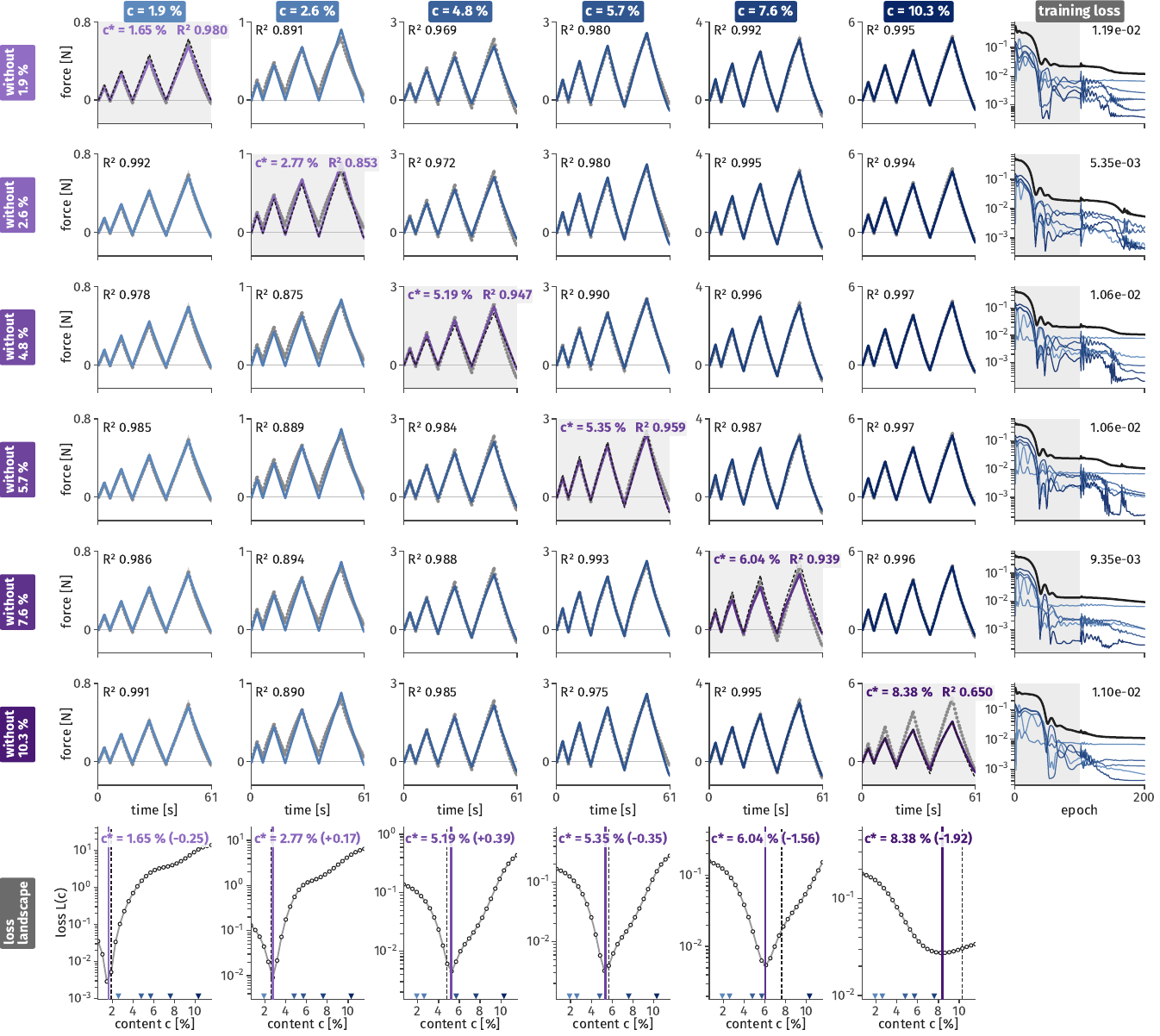}
    \caption{\textbf{Inverse design with MoE, identification of the content of a gel that the model has not seen.} Arrangement as in \cref{fig:res_design_film}. MoE identifies $c = \SI{1.9}{\%}$ and the interior contents $2.6$ to \SI{5.7}{\%} with errors of at most $0.39$ percentage points. At $c = \SI{7.6}{\%}$, the model without this content is too stiff and finds $c^\ast = \SI{6.04}{\%}$. Without $c = \SI{10.3}{\%}$, the model saturates at a peak force of about \SI{3.1}{N}, compared with \SI{4.86}{N} measured, its design loss remains flat between \SI{5.3}{\%} and \SI{11.6}{\%}, and it finds $c^\ast = \SI{8.38}{\%}$.}
    \label{fig:res_design_moe}
\end{figure}

\paragraph{Identified content.}
\cref{fig:res_design_film,fig:res_design_moe} show the response of all twelve models and the design loss over the content, and \cref{tab:res_design} summarizes the identified contents.
FiLM identifies all six omitted contents with errors between $-0.66$ and $+0.41$ percentage points, with a mean absolute error of $0.44$ percentage points.
This includes both extrapolations, with $c^\ast = \SI{1.39}{\%}$ for $c = \SI{1.9}{\%}$ and $c^\ast = \SI{10.02}{\%}$ for $c = \SI{10.3}{\%}$.
MoE identifies $c = \SI{1.9}{\%}$ with an error of $-0.25$ percentage points and the interior contents $2.6$ to \SI{5.7}{\%} with errors of at most $0.39$ percentage points, i.e., as accurately as FiLM.
At $c = \SI{7.6}{\%}$ and $\SI{10.3}{\%}$, however, it finds $c^\ast = \SI{6.04}{\%}$ and $\SI{8.38}{\%}$, i.e., errors of $-1.56$ and $-1.92$ percentage points, which raise its mean absolute error to $0.77$ percentage points.
These two largest errors coincide with the two poorest predictions at the true content, $R^2 = 0.812$ and $0.611$.
Restricted to the four interior contents, the mean absolute error is $0.46$ percentage points for FiLM and $0.62$ for MoE.
With the identified content, the models reproduce the omitted curve with $R^2$ between $0.828$ and $0.988$ (FiLM) and between $0.650$ and $0.980$ (MoE), i.e., at least as well as at the true content.
Notably, the sign of the error is the same for both conditionings at all six contents. Both overestimate $c = \SI{2.6}{\%}$ and $\SI{4.8}{\%}$ and underestimate the other four.

\begin{table}[tbp]
    \centering
    \caption{\textbf{Inverse design, identified content of the omitted gel.} Identified content $c^\ast$ and its error $\Delta c = c^\ast - c$ in percentage points, coefficient of determination of the omitted curve at the true content, $R^2(c)$, and at the identified content, $R^2(c^\ast)$, of the model trained without $c$. For comparison, $R^2_{\mathrm{all}}$ denotes the coefficient of determination of the same curve in the model trained on all six contents. The contents $1.9$ and \SI{10.3}{\%} are extrapolations.}
    \label{tab:res_design}
    \footnotesize
    \begin{tabular}{@{}r rrrrr rrrrr@{}}
        \toprule
        & \multicolumn{5}{c}{FiLM} & \multicolumn{5}{c}{MoE} \\
        \cmidrule(lr){2-6} \cmidrule(l){7-11}
        $c$ [\%] & $c^\ast$ [\%] & $\Delta c$ & $R^2(c)$ & $R^2(c^\ast)$ & $R^2_{\mathrm{all}}$ & $c^\ast$ [\%] & $\Delta c$ & $R^2(c)$ & $R^2(c^\ast)$ & $R^2_{\mathrm{all}}$ \\
        \midrule
        1.9 & 1.39 & $-0.51$ & 0.835 & 0.987 & 0.980 & 1.65 & $-0.25$ & 0.927 & 0.980 & 0.982 \\
        2.6 & 2.75 & $+0.15$ & 0.805 & 0.828 & 0.875 & 2.77 & $+0.17$ & 0.824 & 0.853 & 0.887 \\
        4.8 & 5.21 & $+0.41$ & 0.922 & 0.945 & 0.958 & 5.19 & $+0.39$ & 0.924 & 0.947 & 0.968 \\
        5.7 & 5.04 & $-0.66$ & 0.899 & 0.942 & 0.981 & 5.35 & $-0.35$ & 0.948 & 0.959 & 0.978 \\
        7.6 & 7.00 & $-0.60$ & 0.973 & 0.988 & 0.980 & 6.04 & $-1.56$ & 0.812 & 0.939 & 0.995 \\
        10.3 & 10.02 & $-0.28$ & 0.966 & 0.976 & 0.977 & 8.38 & $-1.92$ & 0.611 & 0.650 & 0.997 \\
        \midrule
        mean $|\Delta c|$ & & 0.44 & & & & & 0.77 & & & \\
        \bottomrule
    \end{tabular}
\end{table}

\paragraph{Shape of the design loss.}
The design loss in the bottom rows of \cref{fig:res_design_film,fig:res_design_moe} also shows how sharply the measured response determines the content.
For FiLM, all grid points with a loss below twice the minimum lie within $2.1$ percentage points of each other.
For the two softest gels, the loss rises towards the stiff end of the grid by three to four orders of magnitude at $c = \SI{1.9}{\%}$ and by about three at $c = \SI{2.6}{\%}$, in both conditionings.
For MoE, the same holds for the interior contents, whereas without $c = \SI{10.3}{\%}$, the loss stays below twice its minimum between \SI{5.3}{\%} and the end of the grid at \SI{11.6}{\%}.
In this case, the saturated model produces almost the same response over half of the range of contents, and the measured response hardly determines the content.
At the true content, the loss exceeds its minimum by a factor between $1.1$ and $12$ for FiLM and between $1.1$ and $3.6$ for MoE, where the largest factor belongs to the FiLM extrapolation to $c = \SI{1.9}{\%}$.

In summary, FiLM identifies the content of a gel that the model has not seen within $0.66$ percentage points, including both extrapolations.
MoE reaches $0.39$ percentage points for the four softest contents but misses the two stiffest gels by up to $1.92$ percentage points.

\FloatBarrier
\section{Discussion}
\label{sec:discussion}

\paragraph{Finite Element Model Updating discovers a single, fully neural, conditioned inelastic model at finite strains from the grip force alone.}
The central result of this work is that one set of network parameters describes six agarose gels with contents between 1.9 and \SI{10.3}{\%}, and that Finite Element Model Updating identifies these parameters from nothing but the grip force.
On the training protocol, the mean coefficient of determination is $0.959$ for FiLM and $0.968$ for MoE (\cref{fig:res_fit}).
On the cyclic protocol, which never entered the training, it reaches $0.968$ and $0.979$ without the two contents whose cyclic data deviate from the training data, $c = \SI{2.6}{\%}$ and $\SI{9.2}{\%}$ (\cref{fig:res_test}).
More telling than the agreement of the curves is the evolution from cycle to cycle.
The training protocol never repeats an amplitude, yet both models reproduce the decrease of the peak force at $c = \SI{4.8}{\%}$ and $\SI{5.7}{\%}$, although they overestimate it with 9 to \SI{16}{\%} against \SI{6}{\%} and \SI{12}{\%} measured.
This answers the first three questions raised in the introduction.
An inelastic model whose energetic and dual dissipation potentials are both neural networks can be trained from the force on a structure, and Finite Element Model Updating discovers it at finite strains.
Previous discoveries of complete constitutive models by Finite Element Model Updating, with neural networks \citep{wu2025,knipper2026,tan2026,regazzoni2026,holthusen2026hyperreduction} or with sparse feature libraries \citep{ghouli2026}, were restricted to hyperelasticity, and networks embedded in it for inelasticity represented single functions of a prescribed model \citep{xu2021,zhang2022,farsi2025}.
Here, both potentials are networks, such that neither the elastic response nor the evolution law is prescribed in functional form.
Residual-based identifications of inelastic models were restricted to small strains \citep{flaschel2023gsm,benady2024,ferreira2026,riemer2026}, and the finite-strain identification of neural yield functions \citep{gavris2025} to full displacement fields with a known elastic response.
Since the present approach requires neither stresses nor full fields, it carries over to other gels and specimen geometries, as long as the forward problem can be solved.

\paragraph{With force data alone, the dual dissipation potential must keep a non-vanishing gradient, since otherwise the inelastic response cannot be learned.}
Unlike the energetic potential, the dual dissipation potential can lose its training signal.
With a non-negative output activation, it vanishes together with its parameter derivatives on a half-space of the driving force (\cref{fig:convex_subtraction}), and in our preliminary trainings with such an activation, all models ended purely elastic.
Such a model cannot describe the gels, whose loops dissipate between 16 and \SI{34}{\%} of the work of the last loading already at nominal strains of about \SI{5}{\%} (\cref{sec:res_experiments}).
In \citep{holthusen2026complement}, a potential of this kind is trained at the material point, where many states of the driving force are available.
The grip force of a single protocol, in contrast, probes too few states to leave the inactive region.
Three choices keep the gradient non-zero in the present work.
First, the convex subtraction removes the inactive region altogether.
Second, the constant scaling of \cref{eq:scaling} lets the initial model flow at the rate of the experiment, whereas without it, the initial inelastic stretching is about three orders of magnitude too small (\cref{tab:settings}).
Third, the two-stage training fits the stiffness first, such that the optimizer cannot lower the error by suppressing the flow, and releasing the dual dissipation potential afterwards lowers the loss from $4.66 \cdot 10^{-2}$ to $1.76 \cdot 10^{-2}$ for FiLM (\cref{fig:res_fit}).
The price of the convex subtraction is the restriction to viscoelasticity, since no purely elastic domain remains.
A dual dissipation potential with a yield threshold, as in \citep{boes2026,vandervelden2026,vijayakumaran2026}, would therefore require data that activate the inelastic region from the start, e.g., several protocols or full-field measurements.

\paragraph{Both conditionings reproduce the force equally well, but they discover different materials between and beyond the trained contents.}
The mean coefficient of determination of the fit differs by less than $0.01$ between FiLM and MoE, and the variant of \cref{app:variant_sigma}, which is convex in the driving force, reaches the same accuracy (\cref{tab:variant_compare}).
The discovered materials, in contrast, differ markedly (\cref{fig:res_free}, \cref{tab:res_moduli}).
Over the range of contents, the instantaneous bulk modulus grows by a factor of $17$ for FiLM and of $8$ for MoE, and between $c = \SI{7.6}{\%}$ and $\SI{10.3}{\%}$, the shear modulus increases by \SI{97}{\%} for FiLM and by \SI{16}{\%} for MoE.
Hence, the grip force constrains the response of each gel, but not how the material changes between the trained contents.
We attribute the difference to the structure of the conditionings.
MoE blends three experts with weights that sum to one, such that its response remains within the span of its experts and saturates at the stiff end.
FiLM modulates every layer affinely and can therefore continue a trend beyond the trained contents.
The leave-one-out models make this visible.
Without the stiffest gel, MoE predicts a peak force of \SI{3.10}{N} against \SI{4.86}{N} measured, whereas FiLM predicts \SI{5.03}{N}.
At the soft end, however, FiLM is too stiff, with \SI{0.68}{N} against \SI{0.585}{N}.
A mixture of polyconvex potentials has been reported to generalize better to unseen descriptors than a single Partially Input Convex Neural Network \citep{yang2026mixture}.
In the present study, both conditionings interpolate with comparable accuracy, except for MoE at $c = \SI{7.6}{\%}$, where the model trained without this content is too stiff, with \SI{3.60}{N} against \SI{3.15}{N}, while only FiLM extrapolates towards stiffer gels.
The two conditionings also distribute the inelastic flow differently.
At $c = \SI{10.3}{\%}$, the loops of FiLM resemble those of linear kinematic hardening (\cref{sec:res_discovery}), although the model class has no elastic domain and hence no yield threshold.
The resemblance stems from the fluidity, which vanishes for a vanishing driving force, whereas FiLM relaxes within \SI{86}{ms} at the edge of the data, such that the flow limits the driving force much like a yield stress.
Whether agarose shows such an apparent threshold, or whether the discovered potential merely produces it at the single displacement rate of the data, can only be decided by tests at several rates or with holds.
Both conditionings retain convexity and monotonicity for every content by construction, which answers the fourth question of the introduction.
In contrast to conditioned inelastic models that predict single coefficients, include the temperature, or weight the terms of fixed potentials, all calibrated at the material point \citep{yang2025composition,jones2025thermo,boes2026tofu}, both conditionings modulate the networks of both potentials and are learned from the structural response.
Which of them is preferable depends on whether the contents of interest lie within the trained range.

\paragraph{The inverse design recovers the content of an unseen gel as long as the model predicts its response at the true content.}
With the network parameters fixed, the design problem \cref{eq:design} identifies the content of a gel that the model has not seen.
FiLM recovers all six omitted contents with a mean absolute error of $0.44$ percentage points, including both extrapolations (\cref{tab:res_design}).
MoE is equally accurate for the four softest contents, but misses $c = \SI{7.6}{\%}$ and $\SI{10.3}{\%}$ by $1.56$ and $1.92$ percentage points (\cref{fig:res_design_moe}).
Both failures coincide with the poorest forward predictions at the true content, with coefficients of determination of $0.812$ and $0.611$.
Moreover, at $c = \SI{10.3}{\%}$, the design loss of the saturated model stays below twice its minimum between $5.3$ and \SI{11.6}{\%}, such that the measured response hardly determines the content.
The optimization itself is not the limiting factor.
The adjoint gradient agrees with a central difference to within a relative deviation of $5 \cdot 10^{-7}$, and the design loss has a single minimum in eleven of the twelve cases.
Consequently, the accuracy of the design is bounded by the accuracy of the forward model at the unseen content, and the shape of the design loss indicates how sharply a response determines the content.
Inverse designs with neural constitutive models have so far targeted elastic responses \citep{jadoon2025inverse,jadoon2026topo,luo2026}, and the design of viscoelastic digital materials relies on a physics-based homogenized model \citep{wirth2025}.
In contrast, the present design inverts a history-dependent response that was learned from structural data alone, which answers the last question of the introduction.

\paragraph{Most of the remaining errors reflect the consistency and the information content of the data rather than the discovery.}
Three observations indicate that the experiments, and not the method, limit the accuracy.
First, the content $c = \SI{2.6}{\%}$ is fitted worst by all models and contributes the largest share of the loss, and one of its cyclic specimens is about $1.5$ times stiffer than the other two.
Second, the cyclic gel with $c = \SI{9.2}{\%}$ is stiffer than the incremental amplitude gel with $c = \SI{10.3}{\%}$, and no model that interpolates between the training contents can predict it.
Third, the identified contents deviate with the same sign for both conditionings at all six contents, which points to the gels rather than to the architectures.
Note that these limitations concern the experiments and not the discovery.
The agarose content follows from the masses weighed at casting, and neither the solution remaining in the vessel nor the evaporation during gelation enters our analysis (\cref{sec:experimental_setup}).
Beyond the consistency of the data, the grip force contains only limited information.
Uniaxial tension probes the material along a single path in the meridian section, and quantities that this path hardly activates remain undetermined.
Poisson's ratio of the relaxed response is $0.23$ for FiLM and $0.31$ for MoE, and the dependence on the Lode angle differs in shape (\cref{fig:res_relaxed}).
Hydrogels are often assumed to be nearly incompressible, with a Poisson's ratio close to $0.5$.
For agarose, however, optical measurements in tension have yielded Poisson's ratios between $0.11$ and $0.42$ at contents of 6 to \SI{9}{\%} \citep{albro2010}, and compression tests show a compressible response at strain rates below \SI{0.7}{\%/s} \citep{eddaoui2021}, whereas our tests run at about \SI{0.4}{\%/s}.
The discovered values are thus plausible, but since the grip force constrains the lateral response only through the clamps, they are not a measurement of Poisson's ratio.
Moreover, the volumetric relaxation time of FiLM at $c = \SI{10.3}{\%}$, \SI{1.9}{ms}, lies far below the time step of about \SI{0.6}{s} and is thus not resolved by the data.
The variant of \cref{app:variant_sigma}, which reproduces the force equally well, makes this explicit.
With FiLM, it discovers volumetric relaxation times between \SI[exponent-product=\cdot]{4e4}{s} and \SI{1.1}{ms} over the range of contents and renders the two softest gels practically elastic (\cref{tab:variant_compare}).
In line with \citep{holthusen2026hyperreduction}, the discovered material is determined only along the deformation states that the experiment activates.
Similarly, several candidate models describe full-field data of natural rubber almost equally well once systematic deviations rather than noise dominate the misfit \citep{ghouli2026}.
At $c \leq \SI{2.6}{\%}$, in contrast, both models dissipate less than measured and underestimate the increase of the peak force over the cycles: FiLM predicts an increase of \SI{4}{\%} against \SI{8}{\%} and \SI{11}{\%} measured, and MoE none.
Since this deviation occurs at both soft contents, in both conditionings, and with both variants of the dual dissipation potential, it presumably stems from the model class rather than from the data.

\paragraph{Limitations.}
Although the approach discovers and inverts a conditioned inelastic model from structural forces, it has been demonstrated under restrictive conditions.
First, the model class excludes a yield threshold, and the dual dissipation potential is convex in the invariants but not necessarily in the driving force.
For dilatational states, the two slower modes then do not relax, although the dissipation remains non-negative (\cref{fig:res_times}).
The variant of \cref{app:variant_sigma} is convex in the driving force and reproduces the force equally well, but the force alone cannot decide between both variants, and a follow-up study should compare them on data that probe more than one path.
Second, the data consist of uniaxial tension at a single displacement rate, without holds and with three specimens per content.
Relaxation tests and tests at several rates would determine the relaxation times directly, and full-field measurements would constrain the lateral response, which the clamps alone hardly determine.
Third, we trained each model from a single initialization and did not quantify the uncertainty of the network parameters or of the identified content.
For physics-augmented networks of hyperelasticity, the accuracy has been shown to vary across random initializations \citep{holthusen2026benchmarking}, and the discovered inelastic potentials may depend on the initialization as well, in particular in how they distribute the flow over the states of the driving force.
An ensemble of initializations or a Bayesian formulation would turn the design loss into a distribution of contents.
A hierarchical Bayesian formulation, in which every specimen is drawn from a population of constitutive laws \citep{scholz2026hierarchical}, would moreover account for the scatter between the three specimens per content.
Finally, a training took between 2.8 and \SI{3.6}{h} for a mesh of 48 elements, since every epoch integrates the evolution equations over all load steps and contents.
For specimens with heterogeneous deformation and full-field data, the combination with hyperreduction \citep{holthusen2026hyperreduction} offers a route to keep this cost affordable.
Further conditions, such as the temperature or additives, enter as additional entries of $\bar{\mathbf{c}}$, and since the forward sensitivities of the design require only one linear solve per condition and time step (\cref{app:design}), the inverse design remains affordable for a few conditions.
Anisotropic gels and tissues would additionally require structural tensors in the energetic potential, as in \citep{holthusen2026complement}.

\section{Conclusion}
\label{sec:conclusion}

This study shows that Finite Element Model Updating discovers a conditioned inelastic neural material at finite strains from the grip force of a tension test alone.
The approach represents the energetic and the dual dissipation potential by Input Convex Neural Networks, solves the local evolution equation implicitly by an exponential update, and obtains the gradient with respect to all network parameters from an adjoint method through the coupled global and local problems.
Feature-wise Linear Modulation or a Mixture of Experts lets the composition enter both potentials, such that convexity and monotonicity hold for every composition by construction.

The investigations on agarose gels with contents between 1.9 and \SI{10.3}{\%} demonstrate that a single set of network parameters describes all six gels and predicts a cyclic protocol that never entered the training, including the softening from cycle to cycle at intermediate contents.
Both conditionings reproduce the force equally well, yet they discover different stiffnesses and relaxation times between and beyond the trained contents.
Moreover, the discovered model can be inverted for the content of a gel it has not seen.
With Feature-wise Linear Modulation, the identified contents deviate by less than 0.66 percentage points, whereas the Mixture of Experts misses the two stiffest gels, the stiffest one because it saturates beyond the trained range.

In this work, we have prototyped this approach for hydrogels with a single design parameter, the agarose content.
Our approach has the potential to design hydrogels with multiple design parameters and desired mechanical functions across a wide range of applications, from drug delivery systems to soft robotic actuators to biological implants.

\section*{Acknowledgements}
Hagen Holthusen gratefully acknowledges financial support by the Deutsche Forschungsgemeinschaft (DFG, German Research Foundation) through the projects 495926269 and 417002380.
Kevin Linka gratefully acknowledges financial support by the Deutsche Forschungsgemeinschaft (DFG, German Research Foundation) through the Emmy Noether project 533187597.
Ellen Kuhl acknowledges support from the European Research Council (ERC) under the Horizon Europe program (Grant No.\ 101141626, project DISCOVER).
Funded by the European Union. Views and opinions expressed are however those of the author(s) only and do not necessarily reflect those of the European Union or the European Research Council Executive Agency. Neither the European Union nor the granting authority can be held responsible for them.

\section*{Declaration of generative AI and AI-assisted technologies in the writing process}
During the preparation of this work, the authors used Claude (Anthropic) to draft and revise text passages, to improve language and readability, and to assist in the implementation and documentation of the source code. All generated text and code were reviewed, verified, and edited by the authors, including all statements, numerical values, and references, such that the manuscript reflects the authors' own analysis and conclusions. The authors take full responsibility for the content of the published article.

\section*{Data availability}
The data generated in this study will be made publicly available upon publication.

\FloatBarrier

\appendix
\crefalias{section}{appendix}
\renewcommand\appendixname{Appendix}
\makeatletter
\@addtoreset{table}{section}
\@addtoreset{figure}{section}
\makeatother

\section{Notation}
\label{app:notation}

Scalars are set in italic, e.g., $J$ and $c$, and first- and second-order tensors in $\mathbb{R}^3$ in bold italic, e.g., the loading direction $\bm{e}$, the deformation gradient $\bm{F}$, and the driving force $\bm{\Sigma}$.
Algebraic arrays, i.e., vectors in $\mathbb{R}^n$ and matrices in $\mathbb{R}^{m \times n}$, appear in bold upright letters, e.g., the nodal displacements $\mathbf{d}_n$, the network input $\mathbf{x}$, and the tangent $\mathbf{K}_n$.
Since bold upright Greek letters are uncommon, arrays named by Greek letters are set in bold Greek type, e.g., the network parameters $\bm{\theta}$, the adjoint variables $\bm{\lambda}_n$ and $\bm{\eta}_n$, and the fluidity matrix $\bm{\Phi}$.
An underline, as in $\cv{\delta\bm{\varepsilon}} \in \mathbb{R}^3$, collects the coordinates of a tensor in the basis of \cref{eq:hencky}.
Where a letter occurs both in bold and in plain type, the typeface fixes its meaning, e.g., the adjoint variable $\bm{\lambda}_n$ and the stretch $\lambda$, or the Kirchhoff stress $\bm{\tau}$ and the relaxation times $\tau_k$.

For second-order tensors, $\operatorname{tr}$, $\det$, $\operatorname{sym}$, and $\operatorname{dev}$ denote the trace, the determinant, the symmetric part, and the deviator, $\operatorname{cof}\bm{X} = [\det\bm{X}]\,\bm{X}^{-T}$ is the cofactor, and $\bm{I}$ the identity, while $\exp$ and $\ln$ of a symmetric tensor act on its eigenvalues.
Single and double contractions are written as $\cdot$ and $:$, with $\bm{X} : \bm{Y} = \operatorname{tr}(\bm{X}^T\bm{Y})$ and the Frobenius norm $\|\bm{X}\| = \sqrt{\bm{X} : \bm{X}}$, and $\otimes$ and $\odot$ denote the dyadic and the component-wise product.
Inequalities between arrays hold component-wise, a semicolon within square brackets stacks arrays, as in $[\bm{\lambda}_n; \bm{\eta}_n]$, and $\mathsf{A}$ is the finite element assembly operator.
Italic indices count, i.e., $n$ the time steps, $k$ the experiments, $\ell$ the layers, $m$ the experts, and the superscripts $e$ and $i$ the elements and nodes, whereas upright indices are labels, e.g., $\mathrm{f}$ and $\mathrm{D}$ for free and prescribed degrees of freedom and $\mathrm{i}$ and $\mathrm{e}$ for the inelastic and the elastic part.
An asterisk marks the solution of an optimization problem, and an overbar marks prescribed values, normalized conditions, and force scales.

Partial derivatives $\partial f/\partial X$ keep all other arguments fixed, whereas total derivatives $\mathrm{d}(\bullet)/\mathrm{d}\bm{\theta}$ include the dependence of the equilibrium state and of the history on $\bm{\theta}$.
The derivative of a scalar with respect to an array is a row vector, e.g., $\partial\mathcal{L}_n/\partial\mathbf{d}_{\mathrm{f},n} \in \mathbb{R}^{1 \times N_{\mathrm{f}}}$, and $\mathrm{Grad}$ is the gradient on the reference configuration $\mathcal{B}$, with the Dirichlet boundary $\partial\mathcal{B}_{\bm{u}}$.
Neural networks are denoted by $\mathcal{N}$, and a semicolon separates the arguments of a function from its parameters, as in $\psi(\bm{C}, \bm{C}_{\mathrm{i}}; \bm{\theta}, \bar{\mathbf{c}})$.
Finally, a function keeps its symbol when only its arguments change, e.g., $\psi(\bm{\varepsilon}, \bm{\varepsilon}_{\mathrm{i}})$ in \cref{eq:coaxial_stresses}.

\FloatBarrier

\section{Experimental data sets}
\label{app:data}

\cref{tab:specimens} lists the dimensions of all 36 specimens and the factors $L_0/L$ and $A_0/A$, by which their grip displacement and grip force are mapped onto the nominal specimen of \cref{sec:experimental_setup}.
The nominal specimen is the mean of the 18 specimens of the incremental amplitude protocol, such that the factors of the training data scatter around one, whereas the mean dimensions of the test specimens correspond to factors of $0.998$ for the displacement and $1.012$ for the force.

\begin{table}[tbp]
    \centering
    \caption{\textbf{Specimen dimensions and mapping onto the nominal specimen.} Width $b$, thickness $h$, and free length $L$, i.e., the measured total length minus two clamped lengths of \SI{14}{mm}, of every specimen, and the factors $L_0/L$ and $A_0/A$, with $A = b\,h$, by which its grip displacement and grip force are multiplied, see \cref{sec:experimental_setup}. The nominal specimen is the mean of the 18 specimens of the incremental amplitude protocol (bold), $L_0 = \SI{39.68}{mm}$ and $A_0 = \SI{13.76}{mm} \times \SI{7.01}{mm} = \SI{96.37}{mm^2}$, i.e., $\SI{39.7}{mm} \times \SI{13.8}{mm} \times \SI{7.0}{mm}$ as in \cref{fig:res_setup}(b). For the cyclic protocol, the last row gives the factors of its mean dimensions. Over all 36 specimens, the mean dimensions are $b = \SI{13.74}{mm}$, $h = \SI{6.97}{mm}$, and $L = \SI{39.73}{mm}$.}
    \label{tab:specimens}
    \footnotesize
    \setlength{\tabcolsep}{3pt}
    \begin{tabular}{@{}l rrr rr @{\hspace{12pt}} l rrr rr@{}}
\toprule
\multicolumn{6}{@{}c}{incremental amplitude (training)} & \multicolumn{6}{c@{}}{cyclic (test)} \\
\cmidrule(r{8pt}){1-6}\cmidrule(l){7-12}
$c$ [\%] & $b$ [mm] & $h$ [mm] & $L$ [mm] & $L_0/L$ & $A_0/A$ & $c$ [\%] & $b$ [mm] & $h$ [mm] & $L$ [mm] & $L_0/L$ & $A_0/A$ \\
\midrule
1.9 & 13.8 & 7.2 & 39.9 & 0.995 & 0.970 & 1.9 & 13.6 & 7.0 & 39.7 & 1.000 & 1.012 \\
 & 13.5 & 6.6 & 39.5 & 1.005 & 1.082 &  & 13.8 & 7.2 & 39.5 & 1.005 & 0.970 \\
 & 13.6 & 7.4 & 39.4 & 1.007 & 0.958 &  & 13.5 & 6.7 & 39.8 & 0.997 & 1.065 \\
\addlinespace[2pt]
2.6 & 13.5 & 7.6 & 39.5 & 1.005 & 0.939 & 2.6 & 13.5 & 7.0 & 39.5 & 1.005 & 1.020 \\
 & 13.2 & 7.6 & 39.0 & 1.018 & 0.961 &  & 13.3 & 7.6 & 39.0 & 1.018 & 0.953 \\
 & 13.2 & 7.3 & 39.2 & 1.012 & 1.000 &  & 13.6 & 6.8 & 39.5 & 1.005 & 1.042 \\
\addlinespace[2pt]
4.8 & 14.0 & 7.2 & 40.2 & 0.987 & 0.956 & 4.8 & 14.0 & 7.2 & 40.2 & 0.987 & 0.956 \\
 & 14.0 & 6.7 & 40.3 & 0.985 & 1.027 &  & 14.0 & 6.7 & 40.3 & 0.985 & 1.027 \\
 & 14.0 & 7.1 & 40.0 & 0.992 & 0.969 &  & 14.0 & 7.2 & 40.0 & 0.992 & 0.956 \\
\addlinespace[2pt]
5.7 & 13.8 & 7.3 & 39.8 & 0.997 & 0.957 & 5.7 & 13.7 & 6.0 & 40.0 & 0.992 & 1.172 \\
 & 14.0 & 7.0 & 39.8 & 0.997 & 0.983 &  & 14.0 & 7.3 & 39.8 & 0.997 & 0.943 \\
 & 13.8 & 7.3 & 39.8 & 0.997 & 0.957 &  & 13.7 & 6.3 & 39.9 & 0.995 & 1.117 \\
\addlinespace[2pt]
7.6 & 14.0 & 6.7 & 39.7 & 1.000 & 1.027 & 7.6 & 13.7 & 6.6 & 39.7 & 1.000 & 1.066 \\
 & 14.1 & 6.6 & 40.0 & 0.992 & 1.036 &  & 14.0 & 6.9 & 40.1 & 0.990 & 0.998 \\
 & 13.9 & 6.5 & 39.9 & 0.995 & 1.067 &  & 13.7 & 7.0 & 39.7 & 1.000 & 1.005 \\
\addlinespace[2pt]
10.3 & 13.7 & 6.6 & 39.3 & 1.010 & 1.066 & 9.2 & 13.7 & 7.0 & 39.8 & 0.997 & 1.005 \\
 & 13.8 & 6.5 & 39.4 & 1.007 & 1.074 &  & 13.6 & 7.4 & 39.3 & 1.010 & 0.958 \\
 & 13.7 & 6.9 & 39.6 & 1.002 & 1.019 &  & 13.6 & 7.0 & 40.0 & 0.992 & 1.012 \\
\midrule
\textbf{mean} & \textbf{13.76} & \textbf{7.01} & \textbf{39.68} & 1 & 1 & mean & 13.72 & 6.94 & 39.77 & 0.998 & 1.012 \\
\bottomrule
\end{tabular}

\end{table}

\cref{tab:data_incramp,tab:data_cyclic} list the mean grip force of the three specimens per content at selected instants of both protocols, mapped onto the nominal specimen of \cref{sec:experimental_setup}.
For every cycle, they contain the start of the loading, the instant at about half the amplitude on loading, the peak, the instant at about half the amplitude on unloading, and the return to zero displacement.
Between these instants, the grip moves at a constant rate of \SI{10}{mm/min}, such that a linear interpolation of the displacement over time reproduces the protocols of \cref{fig:res_setup}(a), and the forces outline the measured curves of \cref{fig:res_data}, including their hysteresis.
The grip displacement differs slightly between the contents, by up to \SI{0.047}{mm} at the largest peak, since every record is mapped onto the nominal specimen with its own free length. The tables therefore list it per content, while the time, measured from the start of the test, is averaged over the contents and deviates by at most \SI{0.007}{s} from that of the individual contents.
Three further specimens of the cyclic protocol are excluded, since their agarose content is unknown.
The complete records will be made publicly available upon publication.

\begin{table}[tbp]
    \centering
    \caption{\textbf{Incremental amplitude protocol (training), mean grip force at selected instants.} Time $t$ from the start of the test, averaged over the contents, and, per agarose content $c$, grip displacement $u$ and mean grip force $F$ of three specimens, both on the nominal specimen. Bold: largest displacement and force per content and the time $t_{\max}$ at which they are reached. These values enter \cref{eq:scaling} and, as peak forces $\bar{f}_k$, \cref{eq:loss_discovery}.}
    \label{tab:data_incramp}
    \footnotesize
    \setlength{\tabcolsep}{3pt}
    \begin{tabular}{@{}r *{6}{rr}@{}}
        \toprule
        & \multicolumn{2}{c}{$c = \SI{1.9}{\%}$} & \multicolumn{2}{c}{$c = \SI{2.6}{\%}$} & \multicolumn{2}{c}{$c = \SI{4.8}{\%}$} & \multicolumn{2}{c}{$c = \SI{5.7}{\%}$} & \multicolumn{2}{c}{$c = \SI{7.6}{\%}$} & \multicolumn{2}{c}{$c = \SI{10.3}{\%}$} \\
        \cmidrule(l){2-3} \cmidrule(l){4-5} \cmidrule(l){6-7} \cmidrule(l){8-9} \cmidrule(l){10-11} \cmidrule(l){12-13} 
        $t$ [s] & $u$ [mm] & $F$ [N] & $u$ [mm] & $F$ [N] & $u$ [mm] & $F$ [N] & $u$ [mm] & $F$ [N] & $u$ [mm] & $F$ [N] & $u$ [mm] & $F$ [N] \\
        \midrule
        0.0 & 0.000 & 0.000 & 0.000 & 0.000 & 0.000 & 0.000 & 0.000 & 0.000 & 0.000 & 0.000 & 0.000 & 0.000 \\
        1.7 & 0.265 & 0.075 & 0.266 & 0.147 & 0.261 & 0.338 & 0.263 & 0.417 & 0.262 & 0.488 & 0.265 & 0.726 \\
        3.1 & 0.501 & 0.140 & 0.506 & 0.253 & 0.494 & 0.627 & 0.499 & 0.744 & 0.498 & 0.904 & 0.503 & 1.359 \\
        4.7 & 0.238 & 0.058 & 0.239 & 0.145 & 0.235 & 0.243 & 0.235 & 0.283 & 0.236 & 0.341 & 0.240 & 0.566 \\
        6.2 & 0.000 & $-$0.009 & 0.000 & 0.063 & 0.000 & $-$0.063 & 0.000 & $-$0.078 & 0.000 & $-$0.098 & 0.000 & $-$0.070 \\
        9.0 & 0.466 & 0.130 & 0.470 & 0.284 & 0.459 & 0.565 & 0.463 & 0.686 & 0.463 & 0.817 & 0.469 & 1.256 \\
        12.2 & 1.002 & 0.275 & 1.012 & 0.476 & 0.988 & 1.226 & 0.997 & 1.408 & 0.996 & 1.740 & 1.007 & 2.646 \\
        15.0 & 0.536 & 0.120 & 0.542 & 0.278 & 0.528 & 0.508 & 0.535 & 0.610 & 0.532 & 0.693 & 0.538 & 1.180 \\
        18.3 & 0.000 & $-$0.026 & 0.000 & 0.092 & 0.000 & $-$0.159 & 0.000 & $-$0.173 & 0.000 & $-$0.268 & 0.000 & $-$0.192 \\
        22.8 & 0.765 & 0.208 & 0.772 & 0.423 & 0.754 & 0.877 & 0.762 & 1.047 & 0.760 & 1.244 & 0.767 & 1.959 \\
        27.3 & 1.503 & 0.419 & 1.517 & 0.662 & 1.482 & 1.804 & 1.496 & 1.994 & 1.493 & 2.429 & 1.510 & 3.800 \\
        31.9 & 0.738 & 0.164 & 0.747 & 0.334 & 0.727 & 0.592 & 0.734 & 0.709 & 0.733 & 0.692 & 0.741 & 1.393 \\
        36.3 & 0.000 & $-$0.025 & 0.000 & 0.089 & 0.000 & $-$0.295 & 0.000 & $-$0.229 & 0.000 & $-$0.557 & 0.000 & $-$0.381 \\
        42.1 & 0.966 & 0.273 & 0.975 & 0.490 & 0.952 & 1.029 & 0.961 & 1.279 & 0.960 & 1.339 & 0.970 & 2.302 \\
        \textbf{48.4} & \textbf{2.004} & \textbf{0.585} & \textbf{2.023} & \textbf{0.791} & \textbf{1.976} & \textbf{2.325} & \textbf{1.994} & \textbf{2.528} & \textbf{1.991} & \textbf{3.152} & \textbf{2.013} & \textbf{4.858} \\
        54.2 & 1.038 & 0.235 & 1.048 & 0.382 & 1.024 & 0.727 & 1.032 & 1.053 & 1.031 & 0.882 & 1.043 & 1.761 \\
        60.6 & 0.000 & $-$0.032 & 0.000 & 0.064 & 0.000 & $-$0.486 & 0.000 & $-$0.118 & 0.000 & $-$0.812 & 0.000 & $-$0.580 \\
        \bottomrule
    \end{tabular}
\end{table}

\begin{table}[tbp]
    \centering
    \caption{\textbf{Cyclic protocol (test), mean grip force at selected instants.} Time $t$ from the start of the test, averaged over the contents, and, per agarose content $c$, grip displacement $u$ and mean grip force $F$ of three specimens, both on the nominal specimen. Bold: largest force per content.}
    \label{tab:data_cyclic}
    \footnotesize
    \setlength{\tabcolsep}{3pt}
    \begin{tabular}{@{}r *{6}{rr}@{}}
        \toprule
        & \multicolumn{2}{c}{$c = \SI{1.9}{\%}$} & \multicolumn{2}{c}{$c = \SI{2.6}{\%}$} & \multicolumn{2}{c}{$c = \SI{4.8}{\%}$} & \multicolumn{2}{c}{$c = \SI{5.7}{\%}$} & \multicolumn{2}{c}{$c = \SI{7.6}{\%}$} & \multicolumn{2}{c}{$c = \SI{9.2}{\%}$} \\
        \cmidrule(l){2-3} \cmidrule(l){4-5} \cmidrule(l){6-7} \cmidrule(l){8-9} \cmidrule(l){10-11} \cmidrule(l){12-13} 
        $t$ [s] & $u$ [mm] & $F$ [N] & $u$ [mm] & $F$ [N] & $u$ [mm] & $F$ [N] & $u$ [mm] & $F$ [N] & $u$ [mm] & $F$ [N] & $u$ [mm] & $F$ [N] \\
        \midrule
        0.0 & 0.000 & 0.000 & 0.000 & 0.000 & 0.000 & 0.000 & 0.000 & 0.000 & 0.000 & 0.000 & 0.000 & 0.000 \\
        5.5 & 0.889 & 0.253 & 0.897 & 0.481 & 0.878 & 1.131 & 0.884 & 1.377 & 0.886 & 1.554 & 0.889 & 2.712 \\
        10.7 & 1.751 & 0.512 & 1.766 & 0.843 & 1.729 & \textbf{2.151} & 1.741 & \textbf{2.644} & 1.744 & \textbf{2.850} & 1.749 & \textbf{5.014} \\
        16.0 & 0.861 & 0.192 & 0.869 & 0.397 & 0.850 & 0.702 & 0.856 & 0.863 & 0.858 & 0.863 & 0.861 & 1.756 \\
        21.2 & 0.000 & $-$0.031 & 0.000 & 0.055 & 0.000 & $-$0.326 & 0.000 & $-$0.408 & 0.000 & $-$0.530 & 0.000 & $-$0.616 \\
        26.6 & 0.889 & 0.255 & 0.897 & 0.528 & 0.878 & 0.895 & 0.884 & 1.074 & 0.886 & 1.157 & 0.889 & 2.277 \\
        31.8 & 1.751 & 0.534 & 1.766 & 0.892 & 1.729 & 2.088 & 1.741 & 2.315 & 1.744 & 2.772 & 1.749 & 4.913 \\
        37.1 & 0.861 & 0.207 & 0.869 & 0.433 & 0.851 & 0.634 & 0.856 & 0.715 & 0.858 & 0.791 & 0.861 & 1.680 \\
        42.3 & 0.000 & $-$0.023 & 0.000 & 0.082 & 0.000 & $-$0.404 & 0.000 & $-$0.436 & 0.000 & $-$0.613 & 0.000 & $-$0.690 \\
        47.7 & 0.889 & 0.265 & 0.897 & 0.552 & 0.878 & 0.831 & 0.884 & 1.058 & 0.886 & 1.087 & 0.889 & 2.196 \\
        52.9 & 1.751 & 0.548 & 1.766 & 0.921 & 1.729 & 2.058 & 1.741 & 2.329 & 1.744 & 2.734 & 1.749 & 4.873 \\
        58.2 & 0.861 & 0.215 & 0.869 & 0.448 & 0.851 & 0.584 & 0.856 & 0.760 & 0.858 & 0.743 & 0.861 & 1.650 \\
        63.4 & 0.000 & $-$0.021 & 0.000 & 0.086 & 0.000 & $-$0.470 & 0.000 & $-$0.394 & 0.000 & $-$0.674 & 0.000 & $-$0.721 \\
        68.8 & 0.889 & 0.269 & 0.897 & 0.561 & 0.878 & 0.783 & 0.885 & 1.097 & 0.886 & 1.040 & 0.889 & 2.160 \\
        74.0 & 1.751 & \textbf{0.553} & 1.766 & \textbf{0.936} & 1.729 & 2.028 & 1.741 & 2.317 & 1.744 & 2.707 & 1.749 & 4.851 \\
        79.3 & 0.861 & 0.217 & 0.869 & 0.455 & 0.851 & 0.540 & 0.856 & 0.768 & 0.858 & 0.707 & 0.861 & 1.634 \\
        84.7 & 0.000 & $-$0.020 & 0.000 & 0.091 & 0.000 & $-$0.512 & 0.000 & $-$0.373 & 0.000 & $-$0.707 & 0.000 & $-$0.714 \\
        \bottomrule
    \end{tabular}
\end{table}

\section{Settings of the discovery and the inverse design}
\label{app:settings}

\cref{tab:settings} collects the settings of all trainings and inverse designs of \cref{sec:results}, together with the code and the hardware.
FiLM and MoE differ only in the conditioning of \cref{sec:networks} and in the constant scale $\zeta$, which follows from the initial network by \cref{eq:scaling}.
The six models of the inverse design use the same settings, each without one content; only $\zeta$ differs slightly, since \cref{eq:scaling} is evaluated on their training data.
Without $c = \SI{10.3}{\%}$, the force scale is the peak force at $c = \SI{7.6}{\%}$, \SI{3.15}{N}, such that $\sigma_{\mathrm{r}}$ corresponds to \SI{3.27}{kPa} instead of \SI{5.04}{kPa}.

The numbers of parameters in \cref{tab:settings} follow from the architectures of \cref{sec:networks}.
An ICNN of the form \cref{eq:icnn} with $n$ inputs and two hidden layers of width four comprises the input weights $\mathbf{S}_1 \in \mathbb{R}^{4 \times n}$ and the bias $\mathbf{b}_1 \in \mathbb{R}^{4}$ of the first layer, the weights $\mathbf{W}_2 \in \mathbb{R}^{4 \times 4}$ and $\mathbf{S}_2 \in \mathbb{R}^{4 \times n}$ and the bias $\mathbf{b}_2 \in \mathbb{R}^{4}$ of the second layer, and the row vectors $\mathbf{W}_{\mathrm{o}} \in \mathbb{R}^{1 \times 4}$ and $\mathbf{S}_{\mathrm{o}} \in \mathbb{R}^{1 \times n}$ of the output, i.e., $[4n + 4] + [16 + 4n + 4] + [4 + n] = 9n + 28$ parameters.
Since $\mathbf{h}_0 = \mathbf{0}$, the first layer carries no weights $\mathbf{W}_1$, and the output carries no bias.
With the ten invariants of \cref{eq:energy_inputs}, i.e., $n = 10$, the backbone of $\mathcal{N}_\psi$ has $118$ parameters, and with the four entries of $\mathbf{y} = [\mathbf{s}; -\mathbf{s}]$, i.e., $n = 4$, the backbone of $\mathcal{N}_\phi$ has $64$.
For FiLM, every component of $\bm{\gamma}_\ell$ and $\bm{\delta}_\ell$ is an affine function of the single condition $\bar{c}$ with one weight and one bias, cf.\ \cref{eq:film}.
Each of the two hidden layers requires eight such functions, four for $\bm{\gamma}_\ell$ and four for $\bm{\delta}_\ell$, which adds $2 \times 8 \times 2 = 32$ parameters to each network.
At the output, $\gamma_{\mathrm{o}}$ and $\delta_{\mathrm{o}}$ add four parameters to $\mathcal{N}_\psi$, whereas $\gamma_{\mathrm{o}}$ alone adds two to $\mathcal{N}_\phi$.
Hence, the FiLM-conditioned potentials comprise $118 + 32 + 4 = 154$ and $64 + 32 + 2 = 98$ parameters.
For MoE, each potential consists of $N_{\mathrm{m}} = 3$ experts of the form \cref{eq:icnn} and its own gate \cref{eq:moe} with $\mathbf{W}_{\mathrm{g}} \in \mathbb{R}^{3 \times 1}$ and $\mathbf{b}_{\mathrm{g}} \in \mathbb{R}^{3}$, which yields $3 \times 118 + 6 = 360$ and $3 \times 64 + 6 = 198$ parameters.

\begin{table}[tbp]
    \centering
    \caption{\textbf{Settings of the discovery and the inverse design.} Shared by both conditionings unless two values are given (FiLM / MoE). Stresses and times in the units of the model, i.e., \SI{50.4}{kPa} and \SI{100}{s}.}
    \label{tab:settings}
    \footnotesize
    \begin{tabularx}{\textwidth}{@{}l X l@{}}
        \toprule
        Category & Parameter & Value \\
        \midrule
        Data
            & training: protocol, contents & incremental amplitude, $1.9$--\SI{10.3}{\%} (six) \\
            & test: protocol, contents & cyclic, $1.9$--\SI{9.2}{\%} (six) \\
            & target & mean of three specimens on the nominal specimen \\
            & normalization of the content, \cref{eq:content_normalization} & $c_{\min} = \SI{1.9}{\%}$, $c_{\max} = \SI{10.3}{\%}$, fixed \\
        \midrule
        Discretization
            & mesh (one eighth of the strip) & $3 \times 2 \times 8$ trilinear hexahedra \\
            & grip displacement per step, stage 1 / stage 2 and evaluation & at most \SI{0.2}{mm} / \SI{0.1}{mm}, last step onto each load peak halved \\
            & time steps per content, stage 1 / stage 2 & $62$ / $112$ \\
        \midrule
        Networks
            & hidden layers, activation & $[4, 4]$, softplus; output: softplus ($\mathcal{N}_\psi$), identity ($\mathcal{N}_\phi$) \\
            & experts per potential (MoE) & $3$ \\
            & parameters of $\psi$ / $\phi$ & $154$ / $98$ (FiLM), $360$ / $198$ (MoE) \\
            & growth parameter $\epsilon$, \cref{eq:growth} & $10^{-4}$ \\
            & regularization stress $\sigma_{\mathrm{r}}$, \cref{eq:stress_invariants} & $0.1$ (\SI{5.04}{kPa}) \\
            & free length $L_0$, \cref{eq:scaling} & \SI{39.68}{mm} \\
            & largest grip displacement $u_{\max}(c)$, time $t_{\max}(c)$, \cref{eq:scaling,tab:data_incramp} & $1.976$--\SI{2.023}{mm} (median \SI{1.999}{mm}), \SI{48.4}{s} \\
            & peak stretch $\lambda_{\max}$, \cref{eq:scaling} & $1.051$ \\
            & nominal strain rate $\dot{\varepsilon}_{\mathrm{exp}}$, \cref{eq:scaling} & $0.104$ ($1.04 \cdot 10^{-3}$~s$^{-1}$) \\
            & initial $\|\bm{D}_{\mathrm{i}}\|$ for $\zeta = 1$, \cref{eq:dual_potential} & $1.27 \cdot 10^{-4}$ / $2.08 \cdot 10^{-4}$ \\
            & constant scale $\zeta$, \cref{eq:dual_potential} & $819$ / $501$ (leave-one-out: $816$--$825$ / $500$--$505$) \\
            & constant scale $\zeta$, \cref{eq:dual_potential_sigma} (\cref{app:variant_sigma}) & $0.504$ / $0.915$ \\
        \midrule
        Optimization
            & optimizer, learning rate & Adam \citep{kingma2015}, $0.03$ \\
            & epochs: stage 1 (only $\psi$) + stage 2 (all) & $100 + 100$ \\
            & weight constraint & projection onto $\Theta$ after every update \\
        \midrule
        Solver
            & global Newton--Raphson: abs.\ / rel.\ tolerance, max.\ iterations & $10^{-9}$ / $10^{-8}$, $20$ \\
            & local Newton--Raphson: abs.\ / rel.\ tolerance, max.\ iterations, line search & $10^{-9}$ / $10^{-9}$, $60$, $30$ \\
            & linear solver & BiCGSTAB \citep{vandervorst1992} \\
            & matrix exponential & Taylor series of degree eight, four squarings \\
        \midrule
        Inverse design
            & grid of the design loss & $27$ points, $\bar{c} \in [-1.3, 1.3]$ \\
            & quasi-Newton: tolerance in $\bar{c}$, in the gradient & $10^{-5}$, $10^{-7}$ \\
        \midrule
        Implementation
            & code, precision & in-house code ASIMOV based on JAX \citep{bradbury2018}, double precision \\
            & hardware (all wall-clock times) & MacBook Pro, Apple M4 CPU, ten cores, \SI{24}{GB} memory \\
        \bottomrule
    \end{tabularx}
\end{table}

\section{Derivation of the adjoint equations}
\label{app:adjoint}

This appendix derives the adjoint equations \cref{eq:adjoint} and the gradient \cref{eq:gradient_discovery} from the implicit function theorem.
The derivation follows the direct differentiation and adjoint formulations in \citep{michaleris1994} for transient, history-dependent finite element problems, see also \citep{cao2003} for differential-algebraic systems and \citep{plessix2006} for a review of the adjoint-state method.
As in \cref{sec:discovery}, we consider a single experiment and drop the index $k$.
We state the derivation for the network parameters $\bm{\theta} \in \mathbb{R}^{N_{\theta}}$, where $N_{\theta}$ denotes their number.
For the design, it holds verbatim with $\bar{\mathbf{c}}$ in place of $\bm{\theta}$ and $\mathcal{L}^{\mathrm{des}}$ in place of $\mathcal{L}$, see \cref{app:design}.
In the following, we first compute the sensitivities of the states forward in time, then collect all time steps in one linear system, and finally regroup the gradient, which leads to the adjoint equations.

\paragraph{Notation.}
We collect the unknowns of time step $t_n$ and both residuals in
\begin{equation}
\mathbf{v}_n := \begin{bmatrix} \mathbf{d}_{\mathrm{f},n} \\ \mathbf{q}_n \end{bmatrix},
\qquad
\hat{\mathbf{r}}_n := \begin{bmatrix} \mathbf{r}_{\mathrm{f},n} \\ \mathbf{r}_{\mathrm{i},n} \end{bmatrix} = \mathbf{0},
\label{eq:app_stacked}
\end{equation}
with the residuals $\mathbf{r}_{\mathrm{f},n}$ and $\mathbf{r}_{\mathrm{i},n}$ of \cref{eq:equilibrium,eq:local_residual}.
Here, $\mathbf{d}_{\mathrm{f},n} \in \mathbb{R}^{N_{\mathrm{f}}}$ contains the $N_{\mathrm{f}}$ free degrees of freedom, and $\mathbf{q}_n \in \mathbb{R}^{N_{\mathrm{q}}}$ the six independent components of $\bm{U}_{\mathrm{i}}$ at all $n_{\mathrm{qp}}$ quadrature points, i.e., $N_{\mathrm{q}} = 6\, n_{\mathrm{qp}}$.
The residuals $\mathbf{r}_{\mathrm{f},n}$ and $\mathbf{r}_{\mathrm{i},n}$ have the same lengths, such that $\mathbf{v}_n$ and $\hat{\mathbf{r}}_n$ both have $N_{\mathrm{v}} := N_{\mathrm{f}} + N_{\mathrm{q}}$ entries.
The vector $\mathbf{v}_0$ contains the undeformed initial state, which does not depend on $\bm{\theta}$.
The residual of step $t_n$ depends on the current unknowns $\mathbf{v}_n$ and, through the local residual alone, on the internal variables of the previous step.
We denote the two corresponding derivatives by
\begin{equation}
\mathbf{A}_n := \frac{\partial \hat{\mathbf{r}}_n}{\partial \mathbf{v}_n} =
\begin{bmatrix}
\partial \mathbf{r}_{\mathrm{f},n} / \partial \mathbf{d}_{\mathrm{f},n} & \partial \mathbf{r}_{\mathrm{f},n} / \partial \mathbf{q}_n \\[2pt]
\partial \mathbf{r}_{\mathrm{i},n} / \partial \mathbf{d}_{\mathrm{f},n} & \partial \mathbf{r}_{\mathrm{i},n} / \partial \mathbf{q}_n
\end{bmatrix},
\qquad
\mathbf{B}_n := \frac{\partial \hat{\mathbf{r}}_n}{\partial \mathbf{v}_{n-1}} =
\begin{bmatrix}
\mathbf{0} & \mathbf{0} \\[2pt]
\mathbf{0} & \partial \mathbf{r}_{\mathrm{i},n} / \partial \mathbf{q}_{n-1}
\end{bmatrix},
\label{eq:app_blocks}
\end{equation}
where all derivatives are evaluated at the converged state of $t_n$.
Both matrices lie in $\mathbb{R}^{N_{\mathrm{v}} \times N_{\mathrm{v}}}$.
The four blocks of $\mathbf{A}_n$ have the sizes $N_{\mathrm{f}} \times N_{\mathrm{f}}$, $N_{\mathrm{f}} \times N_{\mathrm{q}}$, $N_{\mathrm{q}} \times N_{\mathrm{f}}$, and $N_{\mathrm{q}} \times N_{\mathrm{q}}$, where the last one is block diagonal with one $6 \times 6$ block per quadrature point.
The matrix $\mathbf{A}_n$ is the Jacobian of the nested Newton--Raphson scheme of \cref{sec:discovery}, and its Schur complement with respect to the local block is the consistent tangent $\mathbf{K}_n \in \mathbb{R}^{N_{\mathrm{f}} \times N_{\mathrm{f}}}$ of \cref{eq:consistent_tangent}.
The matrix $\mathbf{B}_n$ couples step $t_n$ to its history.
It vanishes except for its lower right block, since only the local residual depends on $\mathbf{q}_{n-1}$.
Finally, we write the derivative of the summand $\mathcal{L}_n$ of \cref{eq:loss_discovery} with respect to the unknowns as the column vector of length $N_{\mathrm{v}}$,
\begin{equation}
\mathbf{a}_n := \left[\frac{\partial \mathcal{L}_n}{\partial \mathbf{v}_n}\right]^T =
\begin{bmatrix}
\big[\partial \mathcal{L}_n / \partial \mathbf{d}_{\mathrm{f},n}\big]^T \\[2pt]
\big[\partial \mathcal{L}_n / \partial \mathbf{q}_n\big]^T
\end{bmatrix}.
\label{eq:app_loss_derivative}
\end{equation}

\paragraph{Sensitivities forward in time.}
The stacked residual \cref{eq:app_stacked} vanishes for every $\bm{\theta}$.
Hence, its total derivative vanishes as well, which is the statement of the implicit function theorem,
\begin{equation}
\mathbf{A}_n\, \bm{\Xi}_n + \mathbf{B}_n\, \bm{\Xi}_{n-1} = -\frac{\partial \hat{\mathbf{r}}_n}{\partial \bm{\theta}},
\qquad
\bm{\Xi}_n := \frac{\mathrm{d}\mathbf{v}_n}{\mathrm{d}\bm{\theta}},
\qquad
\bm{\Xi}_0 = \mathbf{0}.
\label{eq:app_forward}
\end{equation}
Here, $\bm{\Xi}_n \in \mathbb{R}^{N_{\mathrm{v}} \times N_{\theta}}$ denotes the sensitivity of the unknowns of step $t_n$ with respect to the network parameters, and the right-hand side $\partial \hat{\mathbf{r}}_n / \partial \bm{\theta}$ has the same size.
The sensitivity vanishes initially, since the undeformed state does not depend on $\bm{\theta}$.
\Cref{eq:app_forward} is a recursion forward in time, since $\bm{\Xi}_n$ requires $\bm{\Xi}_{n-1}$.
This reflects causality, as a change of the parameters at $t_{n-1}$ alters the history of $t_n$.
With the sensitivities at hand, the chain rule yields the gradient of the loss,
\begin{equation}
\frac{\mathrm{d}\mathcal{L}}{\mathrm{d}\bm{\theta}} = \sum_{n=1}^{N_{\mathrm{t}}} \left[ \frac{\partial \mathcal{L}_n}{\partial \bm{\theta}} + \mathbf{a}_n^T\, \bm{\Xi}_n \right].
\label{eq:app_gradient_forward}
\end{equation}
Here, $\partial \mathcal{L}_n / \partial \bm{\theta}$ and $\mathrm{d}\mathcal{L} / \mathrm{d}\bm{\theta}$ are row vectors in $\mathbb{R}^{1 \times N_{\theta}}$.
This route is known as direct differentiation \citep{michaleris1994} and corresponds to the forward mode of algorithmic differentiation \citep{griewank2008}.
It is exact but expensive.
Since $\bm{\Xi}_n$ has one column per network parameter, \cref{eq:app_forward} requires $N_{\theta}$ linear solves with $\mathbf{A}_n$ per time step.

\paragraph{All time steps in one system.}
To see the structure of the recursion, we stack the sensitivities of all time steps, $\bm{\Xi} := [\bm{\Xi}_1; \dots; \bm{\Xi}_{N_{\mathrm{t}}}] \in \mathbb{R}^{N_{\mathrm{t}} N_{\mathrm{v}} \times N_{\theta}}$, and write \cref{eq:app_forward} for $n = 1, \dots, N_{\mathrm{t}}$ as one linear system,
\begin{equation}
\underbrace{
\begin{bmatrix}
\mathbf{A}_1 & & & \\
\mathbf{B}_2 & \mathbf{A}_2 & & \\
 & \ddots & \ddots & \\
 & & \mathbf{B}_{N_{\mathrm{t}}} & \mathbf{A}_{N_{\mathrm{t}}}
\end{bmatrix}
}_{=:\, \mathbf{M}}
\begin{bmatrix}
\bm{\Xi}_1 \\ \bm{\Xi}_2 \\ \vdots \\ \bm{\Xi}_{N_{\mathrm{t}}}
\end{bmatrix}
= -
\begin{bmatrix}
\partial \hat{\mathbf{r}}_1 / \partial \bm{\theta} \\ \partial \hat{\mathbf{r}}_2 / \partial \bm{\theta} \\ \vdots \\ \partial \hat{\mathbf{r}}_{N_{\mathrm{t}}} / \partial \bm{\theta}
\end{bmatrix}.
\label{eq:app_system}
\end{equation}
The matrix $\mathbf{M} \in \mathbb{R}^{N_{\mathrm{t}} N_{\mathrm{v}} \times N_{\mathrm{t}} N_{\mathrm{v}}}$ is block lower bidiagonal.
Its diagonal holds the Jacobians of the individual steps, and its subdiagonal the coupling of each step to its history.
Solving \cref{eq:app_system} by forward substitution reproduces the recursion \cref{eq:app_forward}.
With $\mathbf{a} := [\mathbf{a}_1; \dots; \mathbf{a}_{N_{\mathrm{t}}}] \in \mathbb{R}^{N_{\mathrm{t}} N_{\mathrm{v}}}$ and the stacked right-hand side $\partial\hat{\mathbf{r}}/\partial\bm{\theta} \in \mathbb{R}^{N_{\mathrm{t}} N_{\mathrm{v}} \times N_{\theta}}$, the gradient \cref{eq:app_gradient_forward} becomes
\begin{equation}
\frac{\mathrm{d}\mathcal{L}}{\mathrm{d}\bm{\theta}}
= \sum_{n=1}^{N_{\mathrm{t}}} \frac{\partial \mathcal{L}_n}{\partial \bm{\theta}} + \mathbf{a}^T \bm{\Xi}
= \sum_{n=1}^{N_{\mathrm{t}}} \frac{\partial \mathcal{L}_n}{\partial \bm{\theta}} - \mathbf{a}^T\, \mathbf{M}^{-1}\, \frac{\partial \hat{\mathbf{r}}}{\partial \bm{\theta}}.
\label{eq:app_gradient_system}
\end{equation}

\paragraph{Regrouping the product.}
The product $\mathbf{a}^T \mathbf{M}^{-1} \partial\hat{\mathbf{r}}/\partial\bm{\theta}$ can be evaluated in two orders.
The forward route computes $\mathbf{M}^{-1} \partial\hat{\mathbf{r}}/\partial\bm{\theta}$ first, i.e., one column per parameter.
The adjoint route computes the row vector $\mathbf{a}^T \mathbf{M}^{-1}$ first, i.e., a single column of the transposed system, which corresponds to the reverse mode of algorithmic differentiation \citep{griewank2008}.
To this end, we introduce the adjoint variables $\bm{\Lambda} := [\bm{\Lambda}_1; \dots; \bm{\Lambda}_{N_{\mathrm{t}}}] \in \mathbb{R}^{N_{\mathrm{t}} N_{\mathrm{v}}}$ by $\bm{\Lambda}^T := \mathbf{a}^T \mathbf{M}^{-1}$, which is equivalent to
\begin{equation}
\mathbf{M}^T \bm{\Lambda} =
\begin{bmatrix}
\mathbf{A}_1^T & \mathbf{B}_2^T & & \\
 & \mathbf{A}_2^T & \ddots & \\
 & & \ddots & \mathbf{B}_{N_{\mathrm{t}}}^T \\
 & & & \mathbf{A}_{N_{\mathrm{t}}}^T
\end{bmatrix}
\begin{bmatrix}
\bm{\Lambda}_1 \\ \bm{\Lambda}_2 \\ \vdots \\ \bm{\Lambda}_{N_{\mathrm{t}}}
\end{bmatrix}
=
\begin{bmatrix}
\mathbf{a}_1 \\ \mathbf{a}_2 \\ \vdots \\ \mathbf{a}_{N_{\mathrm{t}}}
\end{bmatrix}.
\label{eq:app_adjoint_system}
\end{equation}
The gradient \cref{eq:app_gradient_system} then reads
\begin{equation}
\frac{\mathrm{d}\mathcal{L}}{\mathrm{d}\bm{\theta}} = \sum_{n=1}^{N_{\mathrm{t}}} \left[ \frac{\partial \mathcal{L}_n}{\partial \bm{\theta}} - \bm{\Lambda}_n^T \frac{\partial \hat{\mathbf{r}}_n}{\partial \bm{\theta}} \right],
\label{eq:app_gradient_adjoint}
\end{equation}
and its cost no longer grows with the number of parameters.

\paragraph{Adjoint variables backward in time.}
Although \cref{eq:app_adjoint_system} couples all time steps, its $N_{\mathrm{t}} N_{\mathrm{v}}$ unknowns need not be computed at once.
Its block structure allows us to solve one system of size $N_{\mathrm{v}}$ per time step instead, from the last step to the first.
Transposition turns the block lower bidiagonal matrix into a block upper bidiagonal one.
The coupling now runs from each step to its predecessor, and \cref{eq:app_adjoint_system} is solved by backward substitution, starting from the last row.
In this row, no block stands to the right of $\mathbf{A}_{N_{\mathrm{t}}}^T$, since no later step uses $\mathbf{q}_{N_{\mathrm{t}}}$ as its history.
Row $n$ therefore reads
\begin{equation}
\mathbf{A}_n^T \bm{\Lambda}_n = \mathbf{a}_n - \mathbf{B}_{n+1}^T \bm{\Lambda}_{n+1},
\qquad n = N_{\mathrm{t}}, \dots, 1,
\qquad \bm{\Lambda}_{N_{\mathrm{t}}+1} := \mathbf{0},
\label{eq:app_backward}
\end{equation}
where the last definition merely lets one formula cover the last row as well.
It is a terminal condition rather than an initial guess.
This backward sweep is the recursion of backpropagation through time \citep{werbos1990} and of the costate equations in optimal control \citep{bryson1975}.
We now split the adjoint variables according to the two residuals, $\bm{\Lambda}_n = [\bm{\lambda}_n; \bm{\eta}_n]$ with $\bm{\lambda}_n \in \mathbb{R}^{N_{\mathrm{f}}}$ and $\bm{\eta}_n \in \mathbb{R}^{N_{\mathrm{q}}}$.
Since $\mathbf{B}_{n+1}$ vanishes except for its lower right block, the coupling term acts on the local row only,
\begin{equation}
\mathbf{B}_{n+1}^T \bm{\Lambda}_{n+1} =
\begin{bmatrix}
\mathbf{0} \\[2pt]
\big[\partial \mathbf{r}_{\mathrm{i},n+1} / \partial \mathbf{q}_n\big]^T \bm{\eta}_{n+1}
\end{bmatrix}.
\label{eq:app_coupling}
\end{equation}
Inserting \cref{eq:app_blocks,eq:app_loss_derivative,eq:app_coupling} into \cref{eq:app_backward} yields the adjoint equations \cref{eq:adjoint} with $\bm{\eta}_{N_{\mathrm{t}}+1} = \mathbf{0}$.
Likewise, splitting $\partial\hat{\mathbf{r}}_n/\partial\bm{\theta}$ in \cref{eq:app_gradient_adjoint} yields the gradient \cref{eq:gradient_discovery}.

\paragraph{Elimination of the local adjoint variables.}
The lower row of \cref{eq:adjoint} involves the block diagonal matrix $\partial \mathbf{r}_{\mathrm{i},n}/\partial\mathbf{q}_n$, such that it can be solved for $\bm{\eta}_n$ at every quadrature point,
\begin{equation}
\bm{\eta}_n = \left[\frac{\partial \mathbf{r}_{\mathrm{i},n}}{\partial \mathbf{q}_n}\right]^{-T} \left( \mathbf{w}_n - \left[\frac{\partial \mathbf{r}_{\mathrm{f},n}}{\partial \mathbf{q}_n}\right]^T \bm{\lambda}_n \right),
\qquad
\mathbf{w}_n := \left[\frac{\partial \mathcal{L}_n}{\partial \mathbf{q}_n}\right]^T - \left[\frac{\partial \mathbf{r}_{\mathrm{i},n+1}}{\partial \mathbf{q}_n}\right]^T \bm{\eta}_{n+1},
\label{eq:app_mu}
\end{equation}
where $\mathbf{w}_n \in \mathbb{R}^{N_{\mathrm{q}}}$ collects the known terms of the lower row.
Inserting $\bm{\eta}_n$ into the upper row and using the consistent tangent \cref{eq:consistent_tangent} leaves one global system of size $N_{\mathrm{f}}$ for $\bm{\lambda}_n$,
\begin{equation}
\mathbf{K}_n^T \bm{\lambda}_n = \left[\frac{\partial \mathcal{L}_n}{\partial \mathbf{d}_{\mathrm{f},n}}\right]^T - \left[\frac{\partial \mathbf{r}_{\mathrm{i},n}}{\partial \mathbf{d}_{\mathrm{f},n}}\right]^T \left[\frac{\partial \mathbf{r}_{\mathrm{i},n}}{\partial \mathbf{q}_n}\right]^{-T} \mathbf{w}_n.
\label{eq:app_lambda}
\end{equation}
Every backward step thus solves one global system with the transposed consistent tangent, followed by local updates of $\bm{\eta}_n$ at the quadrature points.
These are the same matrices that the nested Newton--Raphson scheme factorizes in the forward solve, evaluated at the converged states, which the forward solve therefore stores for all time steps.

\FloatBarrier

\section{Gradient of the inverse design}
\label{app:design}

This appendix complements the inverse design of \cref{sec:discovery} by its gradient.
The design problem \cref{eq:design} has the same structure as the discovery problem \cref{eq:discovery}.
In the following, we first state what carries over, then the gradient, and conclude with a remark on its cost.

\paragraph{Inner problem.}
The inner problem, its discretization, and its solution are those of \cref{sec:discovery} with $\bm{\theta} = \bm{\theta}^\ast$.
In contrast to the discovery, a single experiment enters, namely the one whose response serves as the target.
The design loss \cref{eq:design} has the same form as a single summand of \cref{eq:loss_discovery}, with the target force $f^{\mathrm{tar}}_n$ in place of the measured force of a training experiment.

\paragraph{Gradient.}
Let $\mathcal{L}^{\mathrm{des}}_n$ denote the summand of time step $t_n$ in \cref{eq:design}.
The adjoint variables follow from \cref{eq:adjoint} with $\mathcal{L}^{\mathrm{des}}_n$ in place of $\mathcal{L}_n$ on the right-hand side.
The gradient then reads
\begin{equation}
\frac{\mathrm{d}\mathcal{L}^{\mathrm{des}}}{\mathrm{d}\bar{\mathbf{c}}} = \sum_{n=1}^{N_{\mathrm{t}}} \left[ \frac{\partial \mathcal{L}^{\mathrm{des}}_n}{\partial \bar{\mathbf{c}}} - \bm{\lambda}_n^T \frac{\partial \mathbf{r}_{\mathrm{f},n}}{\partial \bar{\mathbf{c}}} - \bm{\eta}_n^T \frac{\partial \mathbf{r}_{\mathrm{i},n}}{\partial \bar{\mathbf{c}}} \right].
\label{eq:gradient_design}
\end{equation}
Only the explicit derivatives differ from \cref{eq:gradient_discovery}.
They pass through the FiLM maps or the gates of \cref{sec:networks}, since the conditions enter the material model nowhere else.
The derivation of \cref{app:adjoint} holds verbatim with $\bar{\mathbf{c}}$ in place of $\bm{\theta}$ and $\mathcal{L}^{\mathrm{des}}$ in place of $\mathcal{L}$.

\paragraph{Cost.}
The adjoint route requires one backward sweep, independent of the number of conditions.
Since $\bar{\mathbf{c}}$ has only $N_{\mathrm{c}}$ entries, the forward sensitivities of \cref{app:adjoint} are affordable as well.
They require $N_{\mathrm{c}}$ linear solves per time step, i.e., a single one in the present work, and yield the same gradient.

\FloatBarrier

\section{Dual dissipation potential convex in the driving force}
\label{app:variant_sigma}

The dual dissipation potential of \cref{eq:dual_potential} is convex in the invariants $\mathbf{s}$, but not necessarily in the driving force, and it satisfies the dissipation inequality only up to the defect caused by the regularization stress, see \cref{sec:neural_inelasticity}.
This appendix presents a variant that is convex in $\bm{\Sigma}$ and compares the materials discovered with both variants.

\begin{table}[tbp]
    \caption{\textbf{Variants of the dual dissipation potential, comparison.} Variant of the main text, convex in the invariants, \cref{eq:dual_potential}, and variant convex in the driving force, \cref{eq:dual_potential_sigma}. Rows: mean coefficient of determination on the training protocol and on the cyclic protocol (without $c = \SI{2.6}{\%}$ and $\SI{9.2}{\%}$); ratio of the instantaneous Young's modulus at $c = \SI{10.3}{\%}$ and $\SI{1.9}{\%}$; range of the ratio of the relaxed to the instantaneous Young's modulus; range of $\tau_{\mathrm{V}}$ and $\tau_{\mathrm{D}}$, defined as in \cref{tab:res_moduli}, over the training contents; mean absolute error of the inverse design in percentage points.}
    \label{tab:variant_compare}
    \footnotesize
    \centering
    \begin{tabular}{@{}lrrrr@{}}
        \toprule
        & \multicolumn{2}{c}{convex in $\mathbf{s}$} & \multicolumn{2}{c}{convex in $\bm{\Sigma}$} \\
        \cmidrule(lr){2-3} \cmidrule(l){4-5}
        & FiLM & MoE & FiLM & MoE \\
        \midrule
        $R^2$, training & 0.959 & 0.968 & 0.960 & 0.968 \\
        $R^2$, test & 0.968 & 0.979 & 0.969 & 0.977 \\
        $E_0(\SI{10.3}{\%})/E_0(\SI{1.9}{\%})$ & 17.7 & 8.9 & 25.7 & 9.4 \\
        $E_\infty/E_0$ & 0.35--0.38 & 0.43--0.44 & 0.31--0.41 & 0.47--0.94 \\
        $\tau_{\mathrm{V}}$ [s] & $1.9 \cdot 10^{-3}$--$0.82$ & 0.20--1.48 & $1.1 \cdot 10^{-3}$--$4 \cdot 10^{4}$ & 1.06--23.2 \\
        $\tau_{\mathrm{D}}$ [s] & 0.086--111 & 1.17--190 & $2.63$--$2.6 \cdot 10^{6}$ & 6.76--142 \\
        mean $|\Delta c|$ & 0.44 & 0.77 & 0.80 & 0.58 \\
        \bottomrule
    \end{tabular}
\end{table}

\begin{figure}[tbp]
    \centering
    \begin{subfigure}{\textwidth}
        \centering
        \includegraphics[width=0.8\textwidth]{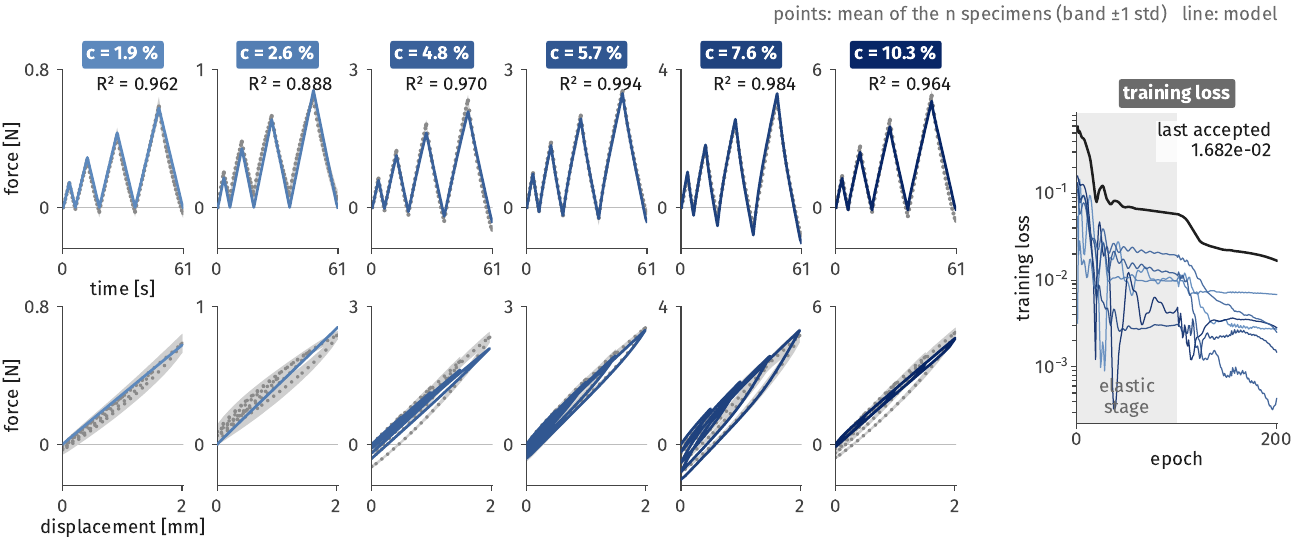}
        \caption{FiLM}
    \end{subfigure}
    \begin{subfigure}{\textwidth}
        \centering
        \includegraphics[width=0.8\textwidth]{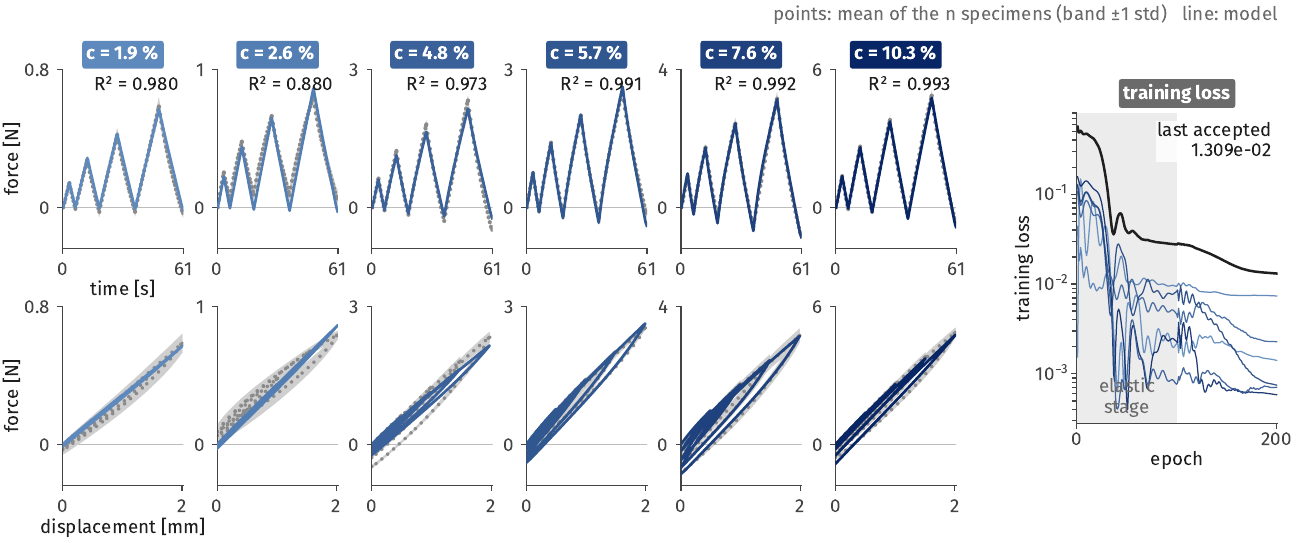}
        \caption{MoE}
    \end{subfigure}
    \caption{\textbf{Variant convex in the driving force, discovery on the incremental amplitude protocol.} Arrangement as in \cref{fig:res_fit}. (a) FiLM reaches $R^2$ between $0.962$ and $0.994$ for all contents but $c = \SI{2.6}{\%}$ ($R^2 = 0.888$). At $c \leq \SI{2.6}{\%}$, it responds practically elastically. (b) MoE reaches $R^2$ between $0.973$ and $0.993$ for all contents but $c = \SI{2.6}{\%}$ ($R^2 = 0.880$).}
    \label{fig:variant_fit}
\end{figure}

\paragraph{Inputs and tangent plane in the driving force.}
For fixed $J$, both invariants of \cref{eq:stress_invariants} are convex in $\bm{\Sigma}$, since the first is linear and the second is a convex, non-decreasing function of the norm $\sqrt{J_2}$ of the deviator.
The negative $-s_2$, in contrast, is concave.
We therefore feed the network with the linear invariant with both signs and with the convex invariant with a positive sign only, and subtract the tangent plane in the driving force instead of in the input,
\begin{equation}
\mathbf{y} := \begin{bmatrix} s_1 \\ -s_1 \\ s_2 \end{bmatrix}, \qquad
\phi(\bm{\Sigma}, J; \bm{\theta}, \bar{\mathbf{c}}) := \zeta \left[ \mathcal{N}_\phi\big(\mathbf{y}(\bm{\Sigma}, J); \bm{\theta}, \bar{\mathbf{c}}\big) - \frac{\partial \mathcal{N}_\phi\big(\mathbf{y}(\bm{\Sigma}, J); \bm{\theta}, \bar{\mathbf{c}}\big)}{\partial \bm{\Sigma}}\bigg|_{\bm{\Sigma} = \bm{0}} : \bm{\Sigma} \right],
\label{eq:dual_potential_sigma}
\end{equation}
with the same network, requirements (R1)--(R3), and constant scaling as in the main text.
Since a convex, non-decreasing function of convex arguments is convex \citep{Rockafellar1970}, a network that satisfies (R2) is convex in $\bm{\Sigma}$.
In contrast to the main text, monotonicity in $\mathbf{y}$ is thus essential.
After the subtraction, $\phi$ is convex in $\bm{\Sigma}$, vanishes at $\bm{\Sigma} = \bm{0}$, and has a vanishing slope there, such that
\begin{equation}
\mathcal{D} = \frac{\partial \phi}{\partial \bm{\Sigma}} : \bm{\Sigma} \geq \phi(\bm{\Sigma}) - \phi(\bm{0}) \geq 0
\label{eq:dissipation_convex}
\end{equation}
holds without any homogeneity of the invariants.
Moreover, the fluidity matrix of \cref{eq:fluidity} is positive semi-definite, such that a non-positive relaxation rate can only stem from the energetic potential.
Since $\partial s_2/\partial\bm{\Sigma}$ vanishes at $\bm{\Sigma} = \bm{0}$, the subtracted plane removes only the slope with respect to $s_1$, and the term $\big[\partial\mathcal{N}_\phi/\partial s_2\big]_{\mathbf{y} = \mathbf{0}}\, s_2 \approx \big[\partial\mathcal{N}_\phi/\partial s_2\big]_{\mathbf{y} = \mathbf{0}}\, J_2/(2\sigma_{\mathrm{r}})$ remains.
Hence, the deviatoric response is linearly viscous near the stress-free state, and the deviatoric relaxation times remain finite there.
For the same reason, the constant scaling of \cref{eq:scaling} yields values of $\zeta$ about three orders of magnitude smaller than in the main text, $\zeta = 0.504$ for FiLM and $0.915$ for MoE (\cref{tab:settings}).

\paragraph{Discovered response.}
We discover both conditioned models with this variant, with all other settings as in \cref{sec:res_discovery}.
\cref{tab:variant_compare} compares the results with those of the main text.
Both variants reproduce the training data equally well (\cref{fig:variant_fit}), and they predict the cyclic protocol with the same accuracy.
The epochs of the trainings took \SI{3.1}{h} (FiLM) and \SI{3.3}{h} (MoE) and ended at losses of $1.68 \cdot 10^{-2}$ and $1.31 \cdot 10^{-2}$.
The grip force alone thus does not distinguish between both variants.

\begin{figure}[tbp]
    \centering
    \begin{subfigure}{\textwidth}
        \centering
        \includegraphics[width=0.75\textwidth]{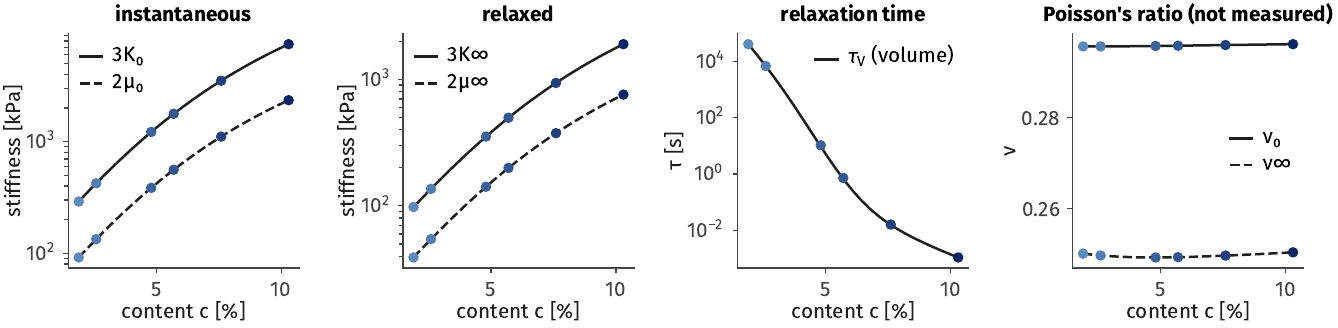}
        \caption{FiLM}
    \end{subfigure}
    \begin{subfigure}{\textwidth}
        \centering
        \includegraphics[width=0.75\textwidth]{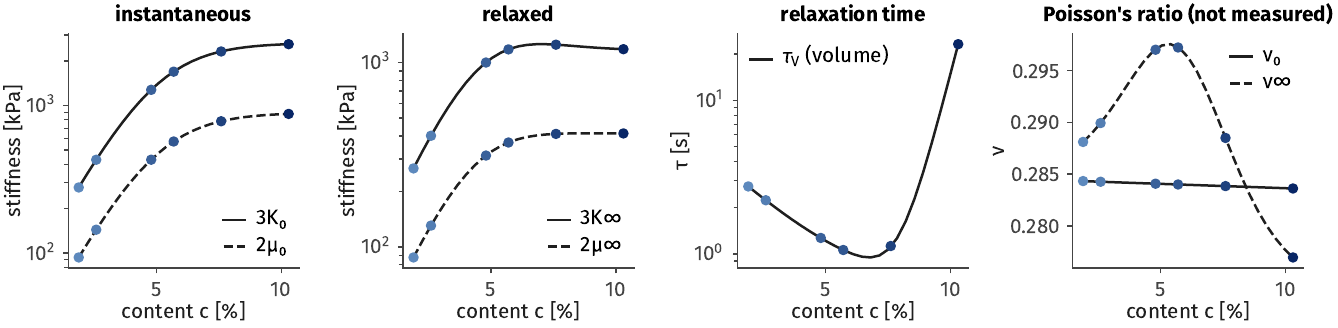}
        \caption{MoE}
    \end{subfigure}
    \caption{\textbf{Variant convex in the driving force, stress-free state over the agarose content.} Arrangement as in \cref{fig:res_free}. (a) The instantaneous Young's modulus of FiLM grows by a factor of $26$, and $\tau_{\mathrm{V}}$ falls by more than seven orders of magnitude, from about \SI[exponent-product=\cdot]{4e4}{s} to \SI{1.1}{ms}. (b) MoE saturates above $c = \SI{7.6}{\%}$, its relaxed stiffness is nearly constant there, and $\tau_{\mathrm{V}}$ has a minimum of about \SI{1}{s} at $c \approx \SI{6.8}{\%}$.}
    \label{fig:variant_free}
\end{figure}

\begin{figure}[H]
    \centering
    \begin{subfigure}{\textwidth}
        \centering
        \includegraphics[width=0.72\textwidth]{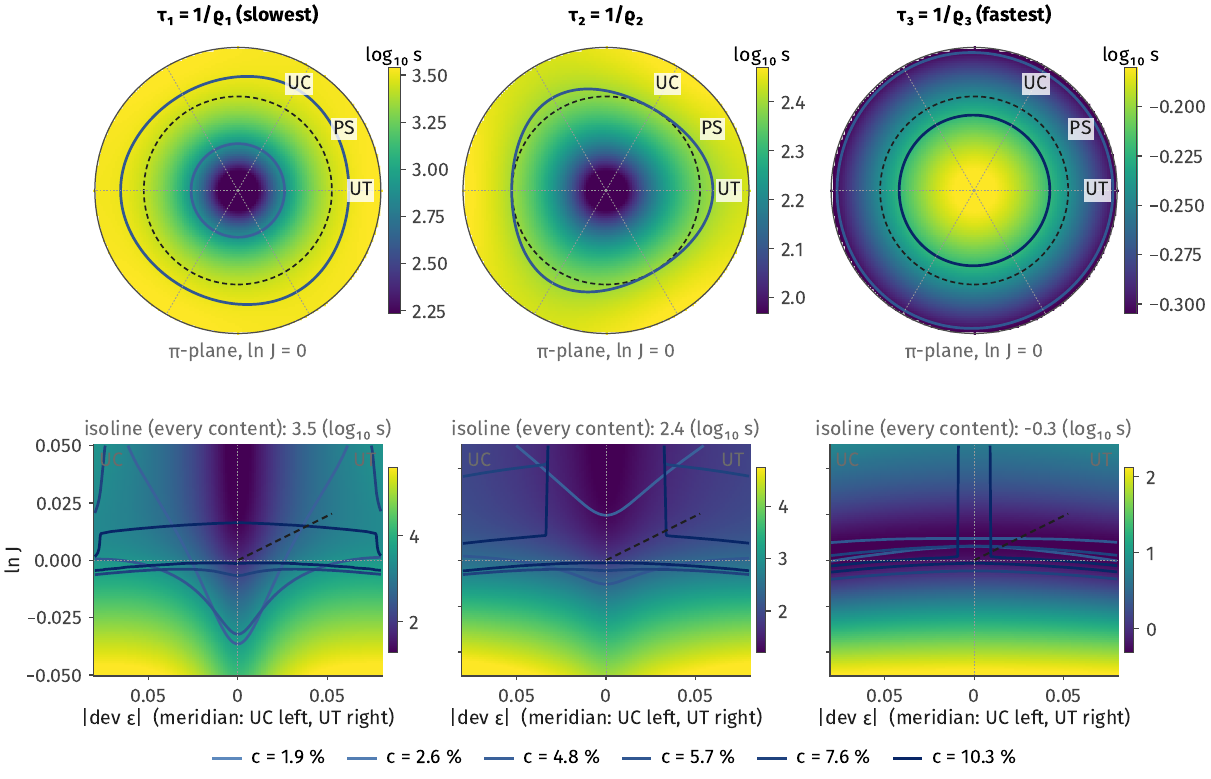}
        \caption{FiLM}
    \end{subfigure}\\[6pt]
    \begin{subfigure}{\textwidth}
        \centering
        \includegraphics[width=0.72\textwidth]{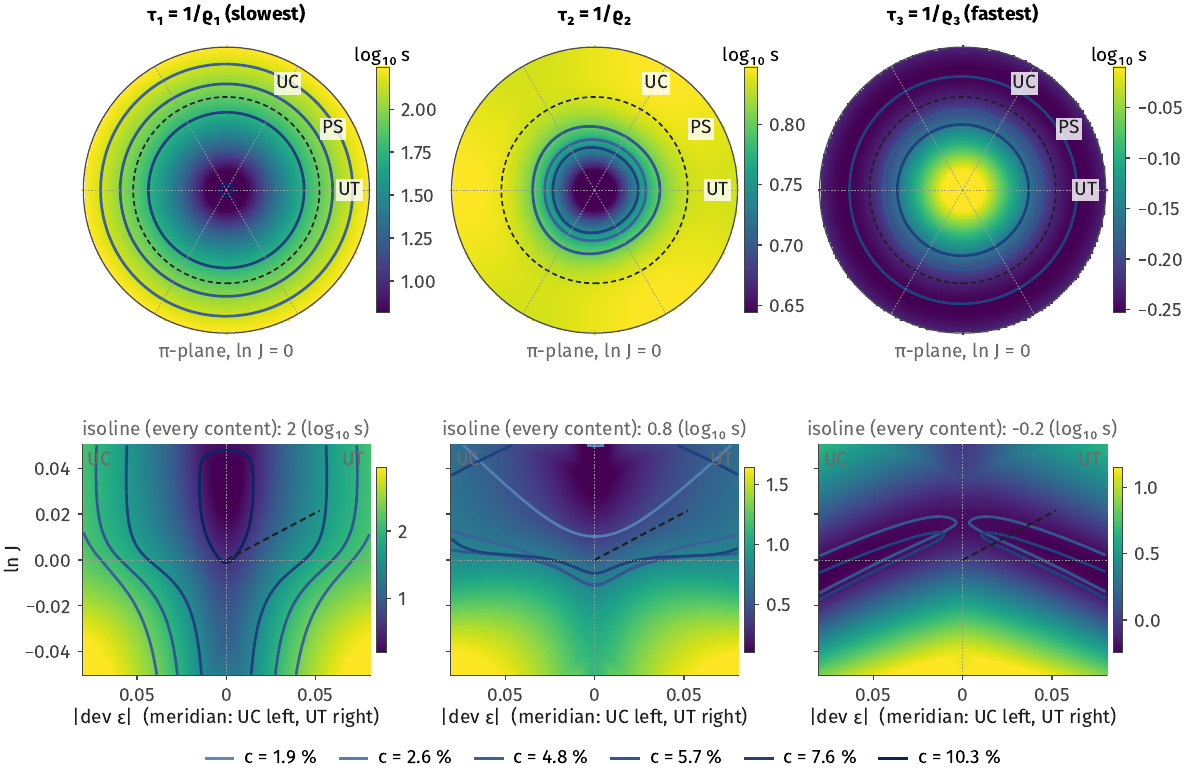}
        \caption{MoE}
    \end{subfigure}
    \caption{\textbf{Variant convex in the driving force, relaxation times after a sudden deformation from rest.} Arrangement as in \cref{fig:res_times}, heat map for $c = \SI{5.7}{\%}$. In contrast to \cref{fig:res_times}, all three relaxation times remain finite towards the stress-free state, and no region with a non-positive relaxation rate appears for this content. On the grids of all contents, the slowest mode fails to relax only for FiLM at $c = \SI{10.3}{\%}$ and $\ln J \geq 0.047$.}
    \label{fig:variant_times}
\end{figure}

\paragraph{Discovered material.}
The discovered materials, in contrast, differ (\cref{fig:variant_free}).
The FiLM model stiffens by a factor of $26$ in the instantaneous Young's modulus over the range of contents, against $17.7$ for the variant of the main text (\cref{tab:variant_compare}), and its volumetric relaxation time falls from about \SI[exponent-product=\cdot]{4e4}{s} at $c = \SI{1.9}{\%}$ to \SI{1.1}{ms} at $c = \SI{10.3}{\%}$.
Hence, the two softest gels respond practically elastically, and their modeled loop area in the last cycle vanishes, against \SI{0.089}{N\,mm} and \SI{0.202}{N\,mm} measured.
The MoE model saturates above $c = \SI{7.6}{\%}$, as in the main text, and its relaxed Young's modulus decreases from \SIrange{94}{47}{\%} of the instantaneous one with increasing content, whereas this ratio lies between $0.31$ and $0.44$ for the other three models.
In contrast to the main text, all relaxation times remain finite in the stress-free state (\cref{fig:variant_times}).
On the grids of the figure, the slowest mode fails to relax only for FiLM at $c = \SI{10.3}{\%}$ and $\ln J \geq 0.047$, i.e., far beyond the edge of the data at $\ln J = 0.020$.

\paragraph{Inverse design.}
In the leave-one-out study of \cref{sec:res_design}, the mean absolute error of the identified content is $0.80$ percentage points for FiLM and $0.58$ for MoE, compared with $0.44$ and $0.77$ in the main text (\cref{tab:variant_compare}).
For MoE, the largest errors occur again at $c = \SI{7.6}{\%}$ and $\SI{10.3}{\%}$, where the content is underestimated, whereas FiLM additionally overestimates $c = \SI{4.8}{\%}$ by $1.21$ percentage points.
In summary, both variants describe the grip force equally well, while the relaxation behavior and the inverse design depend on the variant, which indicates that the force constrains the response of each gel, but not the distribution of the inelastic flow over the states of the driving force.

\FloatBarrier

\FloatBarrier

\bibliographystyle{unsrtnat}  
\bibliography{references}
\end{document}